\documentclass[fleqn,11pt]{wlscirep}
\usepackage{wrapfig}
\usepackage{graphicx}
\usepackage{amsmath}
\usepackage{textcomp}
\usepackage{siunitx}
\usepackage{sidecap}
\usepackage{float} 
\usepackage{cite}
\usepackage{caption}
\usepackage{multirow}
\usepackage[table,xcdraw]{xcolor}
\usepackage[symbol]{footmisc}
\usepackage{subcaption}
\usepackage[percent]{overpic}
\usepackage{pdfpages}
\DeclareSIUnit{\rad}{rad}
\usepackage{svg}
\usepackage{pdflscape}
\usepackage{makecell}

\title{LISA beam alignment mechanism: design, analysis, calibration and next steps} 
\author[1,+]{Nils Frederik Hasselmann}
\author[1]{Carla Lebreton}
\author[1]{Thomas Aubrun}
\author[2]{Jolan Gauthier}
\author[1]{Thomas Ernst}
\author[1]{Valentin Kübler}
\author[1,4]{Tim Sander}
\author[1]{Kilian Blair-Fassl}
\author[1]{Eva Gomez Fenes}
\author[1]{Michael Schneider}
\author[2]{François Barillot}
\author[2]{Olivier Sosnicki}
\author[2]{Nicolas Janel}
\author[2]{Mathieu Castruccio}
\author[2]{Cécile Pernin}
\author[2]{Clément Cote}
\author[2]{Quentin Geffard}
\author[2]{Frank Claeyssen}
\author[3]{Adam Tvaruzka}
\author[3]{Asier Martinez Carou}
\author[3]{Charlotte Emilie Pachot}
\author[1]{Charlotte Morrison}
\author[1]{Diana Scarpitta}

\affil[1]{OHB System AG, Oberpfaffenhofen, Germany}
\affil[2]{Cedrat Technologies (CTEC), Meylan, France}
\affil[3]{ESA, ESTEC, Nordwijk, Netherlands}
\affil[4]{TU Delft, Delft, Netherlands}

\affil[+]{nilsfrederik.hasselmann@gmail.com}


\begin{abstract}
The active compensation of linear tilt-to-pathlength coupling terms can prevent angular jitter from degrading the science signal in (space-based) gravitational wave detectors, using laser interferometric measurements. Linear coupling of angular to pathlength jitter may arise from imperfections in alignment and manufacturing of the instrument optics. In conjunction with residual noise in interferometric angle measurement, linear coupling may not be fully removable in post-processing, necessitating active compensation. The design, analysis, and calibration of a mechanism, which laterally shifts the beam to this end by rotating two plane-parallel plates inclined with respect to the nominal optical axis, is presented in this publication.
\end{abstract}

\begin{document}

\flushbottom
\maketitle
\thispagestyle{empty}
\section*{Introduction}
The Laser Interferometer Space Antenna (LISA) sets out to be the first space-based gravitational wave detector. Scheduled for launch in 2035, LISA will allow scientists to access the low-frequency measurement band from \SI{0.1}{\milli\hertz} to \SI{1}{\hertz}, which is currently not possible by employing ground-based detectors due to seismic activity and lack of real estate.\cite{koehlenbeck_study_2023} One of the key noise sources in LISA is the coupling of angular jitter to (apparent) pathlength noise (dubbed 'tilt-to-length coupling' or 'TTL').\cite{amaro-seoane_laser_2017, ewan_fitzsimmons_lisa-ukob-inst-tn-004_nodate, FTR_1998, ujlt,hasselmann_infield_2026} To remove excessive noise due to residual linear TTL, the laser beam can be shifted laterally wrt phase fiducial situated in a pupil plane.\cite{wanner_methods_2012,chwalla_design_2016,chwalla_optical_2020,hasselmann_validation_2025, hasselmann_siderostat_2025,Qiu_2025}

To this end, a mechanism rotating two plane-parallel plates, which are inclined with respect to the nominal beam propagation direction, may be used: this concept is similar to that of a Risley beam scanner, which uses prisms in transmission, but acts nearly exclusively on lateral beam positioning rather than beam tilt.\cite{opicalbench,Qiu_2025}

The ‘Beam Alignment Mechanism’ (BAM) is currently going through the implementation phase (B2CD) at OHB System AG, following a pre-development. The rather challenging requirements imposed on optical path length difference (OPD) \footnote{ $\delta OPD\leq\SI{0.5}{\pico\meter\per\sqrt{\hertz}}\cdot u_{oms}(f)$ with $u_{oms}(f)=\sqrt{1+\frac{\SI{2.8}{\milli\hertz}}{f^4}}$ being the LISA optical metrology noise shape function} and angular jitter ($\delta\varphi$) \footnote{$\delta\varphi\leq\SI{0.2}{\nano\radian\per\sqrt{\hertz}}\cdot u_{oms}(f)$} added by the BAM in addition to minuscule long-term drifts requested and a beam positioning knowledge of $\leq\SI{2}{\micro\meter}$ over a range of \SI{225}{\micro\meter} on optical bench level, demand that also higher-order effects and normally not relevant effects are investigated. Such effects include, but are not limited to, parasitic rigid body motions driven by thermoelasticity, laser heating, and variations thereof due to relative intensity noise (RIN). This necessitates a sophisticated structural-thermal-optical-performance (STOP) analysis chain using ANSYS structural and thermal analyses in conjunction with subsequent optical analysis using the ZEMAX STAR module, in addition to more traditional approaches using a sensitivity matrix. Paired with high mesh granularity, the former approach enables investigation of the impact of temperature and stress fields on the optics. Within the scope of this publication, the optical design and analysis, performance, and calibration of the mechanism, as well as next steps to be taken, will be discussed.
\section*{Beam alignment mechanism design}
\begin{figure}[hbt!]
     \centering
       \begin{subfigure}{0.44\textwidth}
    \includegraphics[width=\textwidth]{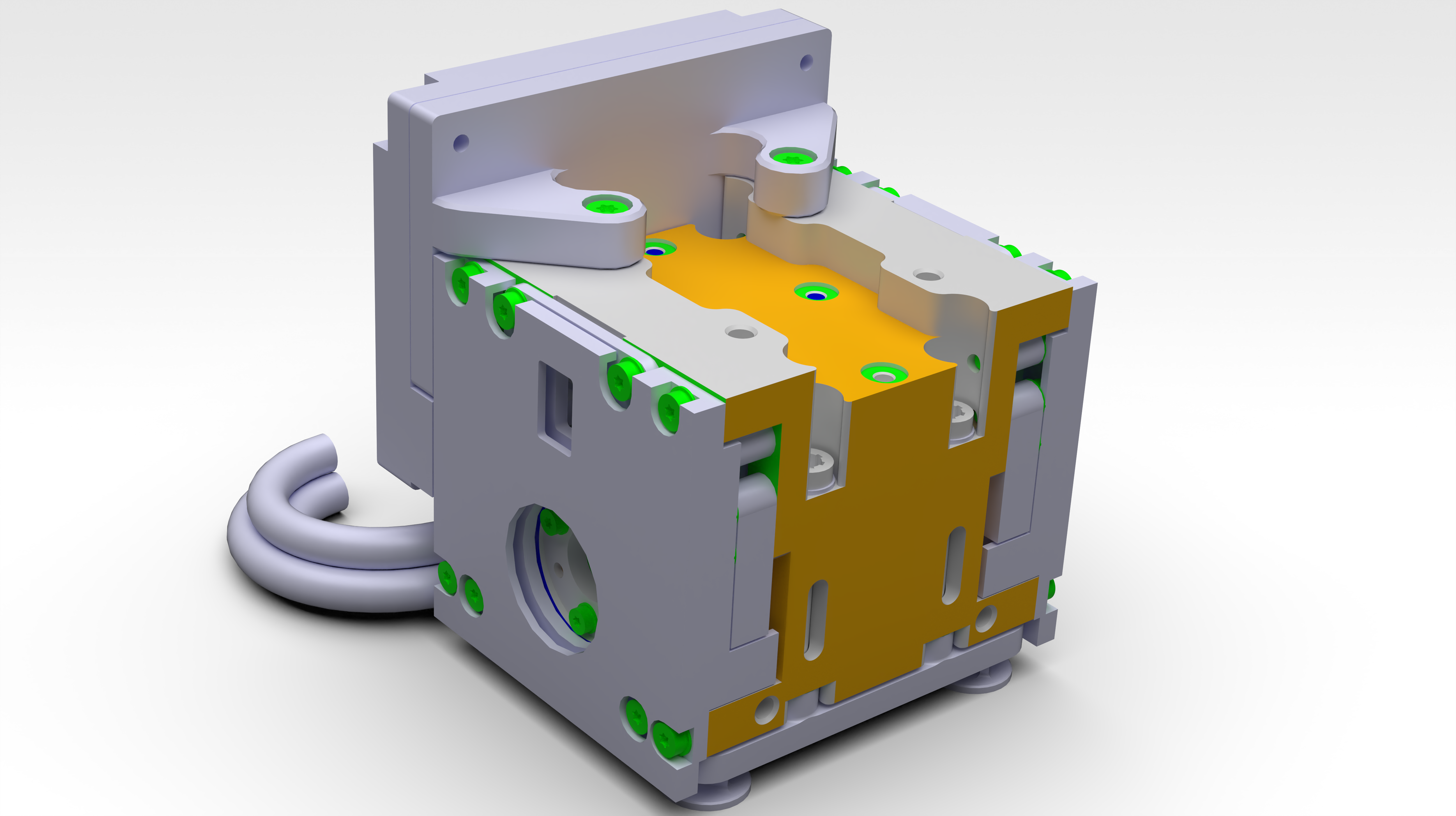}
    \caption{ }
        \label{fig:1a}
    \end{subfigure}
    \begin{subfigure}{0.55\textwidth}
 \begin{overpic}[scale=0.07,,tics=10]
 {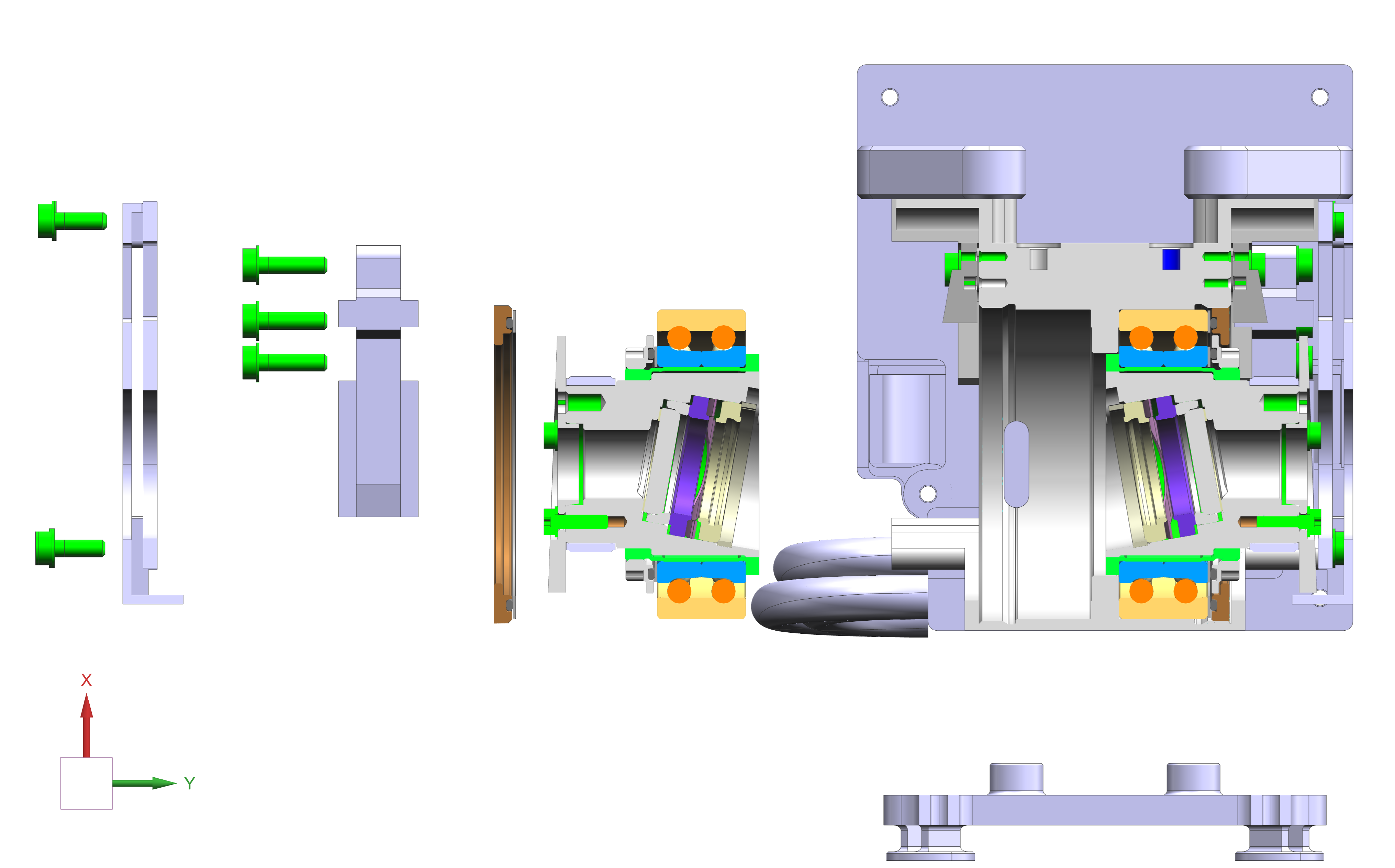}
 \put(9,14.5){\small $1$}
 \put(26.00,20.5){\small $2$}
 \put(35,13.5){\small $3$}
 \put(60,1){\small $4$}
 \put(78,13){\small $5$}
\put(48.75,41){\small $6$}
 \put(41.5,37.5){\small $7$}
\end{overpic}
    \caption{ }
        \label{fig:1b}
        \end{subfigure}
         \begin{subfigure}{0.45\textwidth}
 \begin{overpic}[scale=0.7,,tics=10]
 {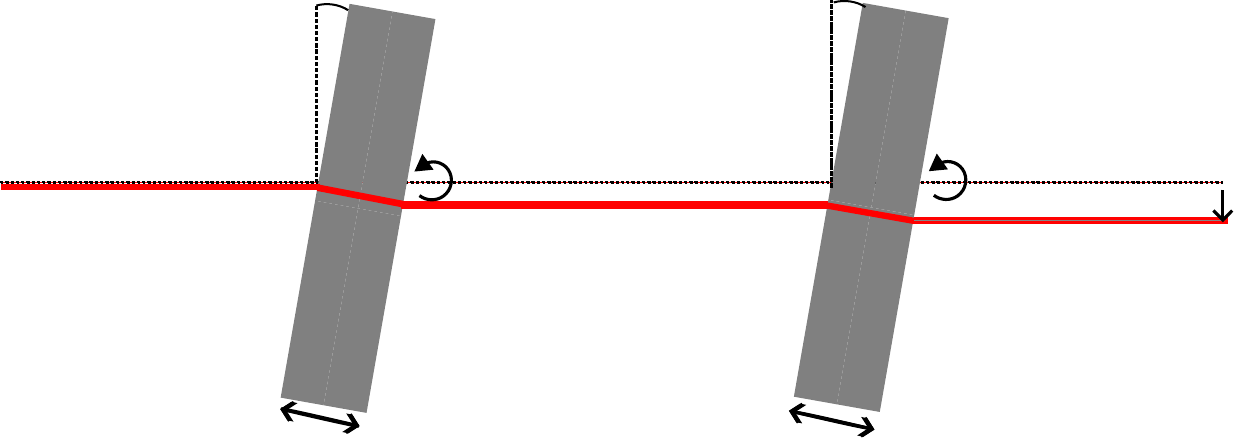}
 \put(25,-3){\small $t$}
 \put(66.5,-3){\small $t$}
 \put(26,37){\small $\varphi$}
 \put(67.5,37){\small $\varphi$}
 \put(101,17.5){\small $d$}
 \put(78,22.5){\small $\Theta_1$}
 \put(36,22.5){\small $\Theta_2$}
\end{overpic}
    \caption{ }
        \label{fig:1c}
        \end{subfigure}
        \caption{a) BAM mechanism part with proximity electronics and cable harness mounted (left). b) BAM-M side view (explosion) of the preliminary design for the flight models. 1: ECS coil PCB, 2: actuator group, 3: Ball bearing retainer, 4: CIP, 5: housing with proximity electronics on the backside, 6: ball bearing, 7: opt. assembly. c) Physical principle sketch: rotation of two inclined plane-parallel plates(with thickness $t$ and inclination $\varphi$)  about the nominal optical axis (black) allows introducing a lateral beam shift ($d$).}
        \label{fig:1}
\end{figure}

As outlined in the introduction, the BAM is a mechanism rotating two plane-parallel plates, which are inclined wrt to the nominal beam propagation direction to laterally shift an incident laser beam (see Fig.\ref{fig:1} a+c). OHB is responsible for the design and assembly of the opto-mechanical parts (housing, shaft, optics, bearings) and performs the overall mechanism testing as well as the supervision of the BAM electronics development by TAS-CH. OHB finally performs the overall end-to-end testing. Cedrat Technologies is responsible for the design, assembly, and testing of the actuator groups and ECS sensors. 
The two optical plates are mounted in superdublex ball bearings in a compliant shaft, which allows for rotating the bearing with minimum friction torque while at the same time allowing for a well-centered shaft and running surface serving as interface for a piezo inchworm drive. The rotation angle of each of the optical plates can be read out using an Eddy current sensor, which uses a beveled target mounted on the rotating shaft supporting the optical plate. The mounting of the optical plate uses a spring element and force spreader plates featuring form-fits (see Fig.\ref{fig:1}b) for centering of the optical element and reduction of clamping forces, which is fashioned from a relatively soft material to allow for minimal mounting-induced stresses as both wavefront error and polarization fidelity are major concerns. The BAM-M is mounted to the optical bench (OB) via bolting to an interface pedestal, which in turn is glued to the OB (layout of the OB is expected to be known and can be found in Ref.\cite{opicalbench}).
\section*{Optical Analysis}
For the analysis of the optical performance, ZEMAX is used. For standard analysis, a traditional approach consisting of ray tracing combined with Monte-Carlo simulations for tolerancing considerations and robustness checks is employed. For the STOP analysis, ANSYS is used for simulations of combined thermal and structural loads by means of multi-physics finite element analysis (FEM). The temperature, stress, and displacement fields are transferred to ZEMAX via the new STAR module. This allows for computation of higher-order effects such as temporal variations in stress fields due to thermoelastic expansion of the mounting interfaces and the resulting impact on pathlength stability as well as wavefront error (WFE) stability.  
 
\subsection*{Model and sensitivity matrix}
The optical model of the BAM is rather minimalistic, as the BAM merely consists of two inclined plane-parallel plates (of a thickness of \SI{2.2}{\milli\meter} and an inclination of \SI{10}{\degree}) that can be rotated against each other. An entrance pupil at the approximate position of the TX aperture is defined, about which the BAM-incident beam is tilted. 
The sensitivity matrix is computed by varying the relevant parameters and recording the response in terms of lateral beam position, angle of the transmitted beam, and optical path length. The derivative around the nominal working point, the respective local slope, is computed, thus allowing for obtaining the means for calculation of the response of the system for minute variations around the working points probed. To obtain values that are conservative, the sensitivity or coupling matrix consists of values that represent the worst cases when rotating the optical beam displacer plates arbitrarily around their nominal axis and probing the response for a large subset of possible angular settings. 
\begin{table}[hbt!]
\centering
\begin{tabular}{|
>{\columncolor[HTML]{FFFFFF}}l |
>{\columncolor[HTML]{FFFFFF}}l 
>{\columncolor[HTML]{FFFFFF}}l 
>{\columncolor[HTML]{FFFFFF}}l 
>{\columncolor[HTML]{FFFFFF}}l 
>{\columncolor[HTML]{FFFFFF}}l 
>{\columncolor[HTML]{FFFFFF}}l |}
\hline
\cellcolor[HTML]{3E9BB4}{\color[HTML]{222222} }                                                                               & \multicolumn{6}{l|}{\cellcolor[HTML]{3E9BB4}{\color[HTML]{222222} \textbf{Coupling coefficients}}}                                                                                                                                                                                                                                                                                                                                  \\ \cline{2-7} 
\multirow{-2}{*}{\cellcolor[HTML]{3E9BB4}{\color[HTML]{222222} \textbf{\begin{tabular}[c]{@{}l@{}}Mech.\\ DOF\end{tabular}}}} & \multicolumn{2}{l|}{\cellcolor[HTML]{3E9BB4}{\color[HTML]{222222} \textbf{beam position}}}                                                               & \multicolumn{2}{l|}{\cellcolor[HTML]{3E9BB4}{\color[HTML]{222222} \textbf{beam angle}}}                                                                    & \multicolumn{2}{l|}{\cellcolor[HTML]{3E9BB4}{\color[HTML]{222222} \textbf{pathlength}}}                     \\ \hline
{\color[HTML]{222222} $\Delta T_x$}                                                                                                    & \multicolumn{1}{l|}{\cellcolor[HTML]{FFFFFF}{\color[HTML]{222222} 1.12E-07}} & \multicolumn{1}{l|}{\cellcolor[HTML]{FFFFFF}{\color[HTML]{222222} m/m}}   & \multicolumn{1}{l|}{\cellcolor[HTML]{FFFFFF}{\color[HTML]{222222} 0}}        & \multicolumn{1}{l|}{\cellcolor[HTML]{FFFFFF}{\color[HTML]{222222} rad/m}}   & \multicolumn{1}{l|}{\cellcolor[HTML]{FFFFFF}{\color[HTML]{222222} 3.55E-11}} & {\color[HTML]{222222} m/m}   \\ \hline
{\color[HTML]{222222} $\Delta T_y$, $\Delta T_z$}                                                                                               & \multicolumn{1}{l|}{\cellcolor[HTML]{FFFFFF}{\color[HTML]{222222} 3.32E-08}} & \multicolumn{1}{l|}{\cellcolor[HTML]{FFFFFF}{\color[HTML]{222222} m/m}}   & \multicolumn{1}{l|}{\cellcolor[HTML]{FFFFFF}{\color[HTML]{222222} 0}}        & \multicolumn{1}{l|}{\cellcolor[HTML]{FFFFFF}{\color[HTML]{222222} rad/m}}   & \multicolumn{1}{l|}{\cellcolor[HTML]{FFFFFF}{\color[HTML]{222222} 1.12E-07}} & {\color[HTML]{222222} m/m}   \\ \hline
{\color[HTML]{222222} $\Delta R_x$}                                                                                                    & \multicolumn{1}{l|}{\cellcolor[HTML]{FFFFFF}{\color[HTML]{222222} 1.21E-04}} & \multicolumn{1}{l|}{\cellcolor[HTML]{FFFFFF}{\color[HTML]{222222} m/rad}} & \multicolumn{1}{l|}{\cellcolor[HTML]{FFFFFF}{\color[HTML]{222222} 1.03E-07}} & \multicolumn{1}{l|}{\cellcolor[HTML]{FFFFFF}{\color[HTML]{222222} rad/rad}} & \multicolumn{1}{l|}{\cellcolor[HTML]{FFFFFF}{\color[HTML]{222222} 1.42E-10}} & {\color[HTML]{222222} m/rad} \\ \hline
{\color[HTML]{222222} $\Delta R_y$, $\Delta R_z$}                                                                                               & \multicolumn{1}{l|}{\cellcolor[HTML]{FFFFFF}{\color[HTML]{222222} 7.09E-04}} & \multicolumn{1}{l|}{\cellcolor[HTML]{FFFFFF}{\color[HTML]{222222} m/rad}} & \multicolumn{1}{l|}{\cellcolor[HTML]{FFFFFF}{\color[HTML]{222222} 3.37E-08}} & \multicolumn{1}{l|}{\cellcolor[HTML]{FFFFFF}{\color[HTML]{222222} rad/rad}} & \multicolumn{1}{l|}{\cellcolor[HTML]{FFFFFF}{\color[HTML]{222222} 1.21E-04}} & {\color[HTML]{222222} m/rad} \\ \hline
{\color[HTML]{222222} Wedge}                                                                                                  & \multicolumn{1}{l|}{\cellcolor[HTML]{FFFFFF}{\color[HTML]{222222} 1.46E-02}} & \multicolumn{1}{l|}{\cellcolor[HTML]{FFFFFF}{\color[HTML]{222222} m/rad}} & \multicolumn{1}{l|}{\cellcolor[HTML]{FFFFFF}{\color[HTML]{222222} 0.461}}    & \multicolumn{1}{l|}{\cellcolor[HTML]{FFFFFF}{\color[HTML]{222222} rad/rad}} & \multicolumn{1}{l|}{\cellcolor[HTML]{FFFFFF}{\color[HTML]{222222} 2.32E-04}} & {\color[HTML]{222222} m/rad} \\ \hline
{\color[HTML]{222222} $\Delta T (K)$}                                                                                                 & \multicolumn{1}{l|}{\cellcolor[HTML]{FFFFFF}{\color[HTML]{222222} 3.17E-09}} & \multicolumn{1}{l|}{\cellcolor[HTML]{FFFFFF}{\color[HTML]{222222} m/K}}   & \multicolumn{1}{l|}{\cellcolor[HTML]{FFFFFF}{\color[HTML]{222222} 4.12E-12}} & \multicolumn{1}{l|}{\cellcolor[HTML]{FFFFFF}{\color[HTML]{222222} rad/K}}   & \multicolumn{1}{l|}{\cellcolor[HTML]{FFFFFF}{\color[HTML]{222222} 3.79E-08}} & {\color[HTML]{222222} m/K}   \\ \hline
\end{tabular}
\caption{Sensitivity or coupling matrix for the LISA BAM mechanism.}
\end{table}
\subsection*{Tolerancing}
\begin{figure}[hbt!]
    \centering
\begin{overpic}[scale=0.35,,tics=10]
 {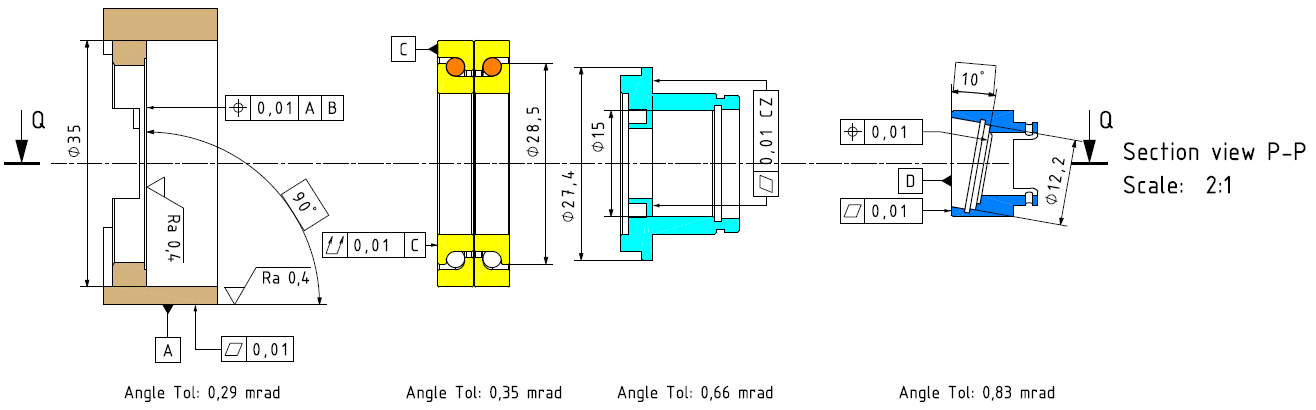}
 \put(12,-2.5){\small $a)$}
 \put(35,-2.5){\small $b)$}
 \put(52,-2.5){\small $c)$}
 \put(74,-2.5){\small $d)$}
\end{overpic}
\newline
    \caption{Mechanical tolerance chain of the assembly. The labels reference the surfaces to which the assembly tolerance applies. a) Housing-Bearing, b) Bearing-Outer Inset, c) Outer Inset-Plate Holder, d) Plate Holder-Plate. }
    \label{fig:2}
\end{figure}
The tolerances are included in the nominal model to generate 1000 Monte-Carlo (MC) files, according to the tolerance chain and the tolerances of the pedestal mounting defined in the table below. On top of the mechanical tolerances (also see Fig.\ref{fig:2}), the surfaceform error (SFE) from the manufacturing of the plates is considered.
The tolerances considered are summarized in the following table:
\begin{table}[hbt!]
\centering
\begin{tabular}{|l|l|l|}
\hline
\rowcolor[HTML]{3E9BB4} 
{\color[HTML]{222222} \textbf{Tolerances}}                         & {\color[HTML]{222222} \textbf{Value (unit)}}                                                                                                               & {\color[HTML]{222222} \textbf{Prob. distribution (type)}} \\ \hline
\rowcolor[HTML]{FFFFFF} 
{\color[HTML]{222222} Position of the plates X, Y, Z}              & {\color[HTML]{222222} $\pm\SI{100}{\micro\meter}$}                                                                                                                            & {\color[HTML]{222222} Uniform}                                    \\ \hline
\rowcolor[HTML]{FFFFFF} 
{\color[HTML]{222222} Tilt of the plates X, Y}                     & {\color[HTML]{222222} $\pm\SI{3}{\milli\radian}$}                                                                                                                            & {\color[HTML]{222222} Uniform}                                    \\ \hline
\rowcolor[HTML]{FFFFFF} 
{\color[HTML]{222222} Thickness of the plates}                     & {\color[HTML]{222222} $\pm\SI{50}{\micro\meter}$}                                                                                                                             & {\color[HTML]{222222} Uniform}                                    \\ \hline
\rowcolor[HTML]{FFFFFF} 
{\color[HTML]{222222} Rel. thickness difference of the plates} & {\color[HTML]{222222} $\pm$\SI{100}{\nano\meter}}                                                                                                                            & {\color[HTML]{222222} Uniform}                                    \\ \hline
\rowcolor[HTML]{FFFFFF} 
{\color[HTML]{222222} Wedge}                                       & {\color[HTML]{222222} $\pm$\SI{0.05}{"}}                                                                                                                       & {\color[HTML]{222222} Uniform}                                    \\ \hline
\rowcolor[HTML]{FFFFFF} 
{\color[HTML]{222222} Wedge orientation}                           & {\color[HTML]{222222} \SI{360}{\degree}}                                                                                                                             & {\color[HTML]{222222} Uniform}                                    \\ \hline
\rowcolor[HTML]{FFFFFF} 
{\color[HTML]{222222} SFE plates}                                  & {\color[HTML]{222222} \begin{tabular}[c]{@{}l@{}}\SI{1.5}{\nano\meter}$_{RMS}$ (std. Zernike 4-15, Noll)\\ delta SFE faces of one plate $\leq$ \SI{1}{\nano\meter}$_{RMS}$\end{tabular}} & {\color[HTML]{222222} Deterministic}                              \\ \hline
\end{tabular}
\caption{Tolerances considered for the BAM MC. The mounting angles of the interface pedestal to OB and housing to pedestal are covered by the tilt of the plates. The same is true for lateral offsets (covered by position tolerances).}
\end{table}

The initial deviation of the beam induced by the tolerances is smaller than \SI{4}{\micro\meter} (value at $2\sigma$). The beam is also deviated by a maximum value (at $2\sigma$) of \SI{110}{\nano\radian}. The beam angle deviation is mainly driven by the SFE of the plates.
\subsubsection*{Range sizing and circle of inaccessibility}
Mounting tolerances of the housing to the interface pedestal, which is glued to the optical bench (again with angular tolerances), can result in a lateral beam offset. Since the beam actuation range of the BAM is specified with respect to the nominal beam position entering the BAM mechanism, the added offset introduced by alignment imperfections must be covered by the range.

\begin{wrapfigure}[20]{r}{0.5\textwidth}\vspace{-8mm}
  \begin{center}
    \includegraphics[width=0.95\linewidth]{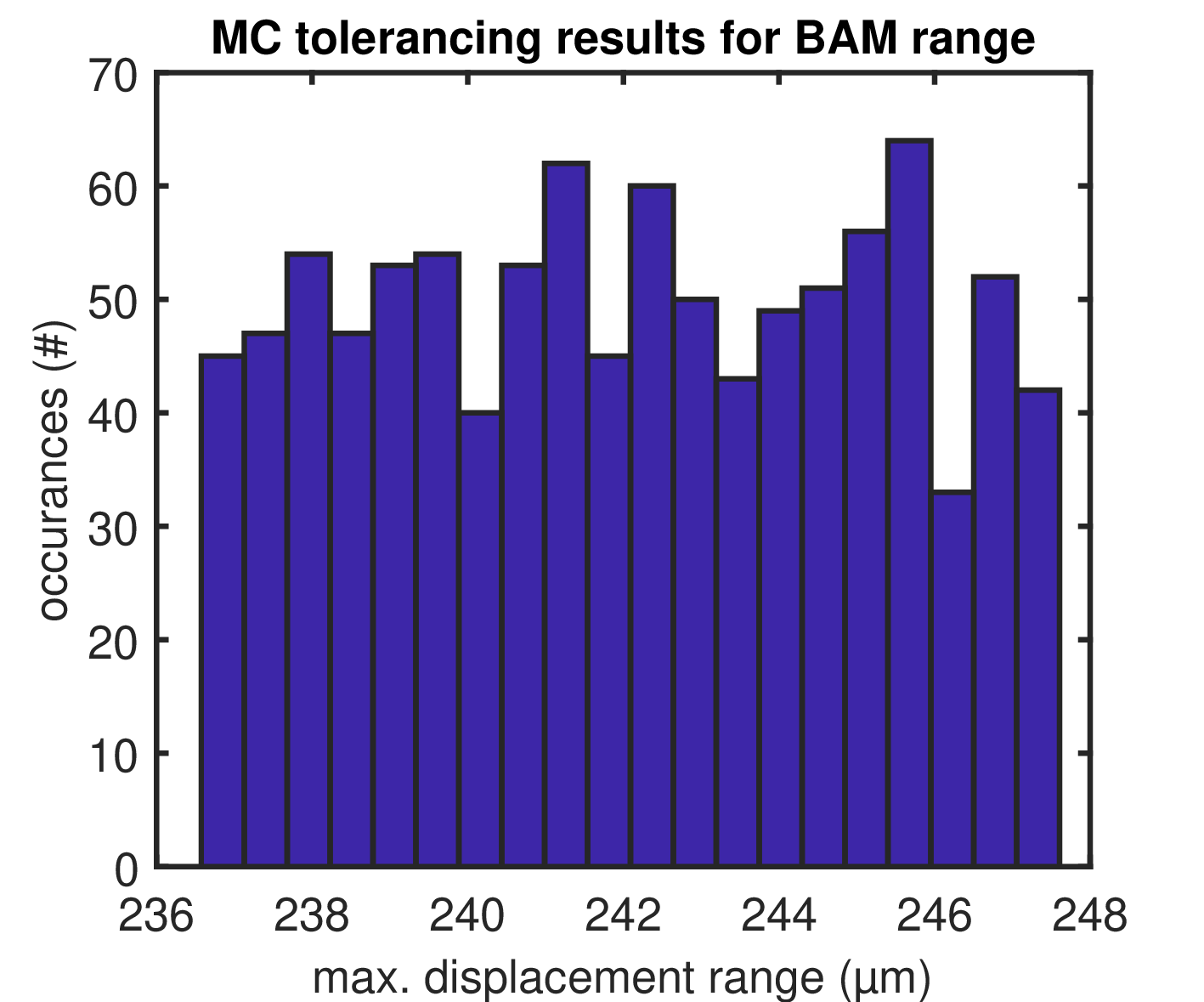}
  \end{center}
   \caption{Displacement range in microns for 1000 simulated toleranced systems}
    \label{fig:3}
\end{wrapfigure} More precisely, the range must be sized such that, despite all effects reducing the range (including the compensation of such offsets), the nominal range of \SI{225}{\micro\meter} can be guaranteed (also see Fig.\ref{fig:3}). The circle of inaccessibility (CIA) is driven by mounting angle tolerances, since the two optical plates used in one BAM are extremely well matched in thickness, down to single nanometers, as they are cut from the same wafer or mother etalon substrate: differences in the beam actuation range between the two optical plates result in a (central) area, which is not accessible, since the displacement introduced by the plate, which has a larger displacement can not be canceled out fully (also see Fig.\ref{fig:6}). Since the plates have a nominal inclination of \SI{10}{\degree} or about \SI{175}{\milli\radian} yielding a maximum displacement of \SI{240}{\micro\meter},
in linear approximation, it follows that the circle of inaccessibility has a radius $r\approx$\SI{240}{\micro\meter}$/$\SI{175}{\milli\radian}$\cdot$\SI{3}{\milli\radian}$=$\SI{4.11}{\micro\meter}, which is compatible with the \SI{4.5}{\micro\meter} allocated for the BAM.

\subsection*{Wavefront error}
For the computation of the expected wavefront distortion, in addition to manufacturing imperfections, laser heating, mounting-induced deformations and stress fields, and temperature gradients due to heat injected by the proximity electronic and piezo actuators are considered. The resulting worst-case WFE is well within the requirement. Manufacturing effects values were based on those obtained from parts manufactured for the breadboard and the EM. It is intended to verify the mounting-induced effects via a delta measurement. Here, it should be noted that the measurement precision of a typical quasi-phase-shift Fizeau-type interferometer like the Zygo Verifire is not sufficient to confirm the value, but only to check if the value obtained in practice is much larger than the one estimated from FEM. 
\begin{table}[hbt!]
\centering
\begin{tabular}{l|l|}
\cline{2-2}
\rowcolor[HTML]{FFFFFF} 
{\color[HTML]{222222} \textbf{}}                                                                           & \cellcolor[HTML]{3E9BB4}WFE over a clear aperture of 2.25mm diameter {[}nm RMS{]} \\ \hline
\rowcolor[HTML]{9CD5D4} 
\multicolumn{1}{|l|}{\cellcolor[HTML]{9CD5D4}{\color[HTML]{222222} \textbf{Requirement}}}                  & {\color[HTML]{222222} \textbf{6}}                                                 \\ \hline
\rowcolor[HTML]{FFFFFF} 
\multicolumn{1}{|l|}{\cellcolor[HTML]{FFFFFF}{\color[HTML]{222222} Manufacturing (polishing and coating)}} & {\color[HTML]{222222} 1.9}                                                        \\ \hline
\rowcolor[HTML]{FFFFFF} 
\multicolumn{1}{|l|}{\cellcolor[HTML]{FFFFFF}{\color[HTML]{222222} Laser heating induced deformation}}     & {\color[HTML]{222222} {$\approx 0$}}                                                   \\ \hline
\rowcolor[HTML]{FFFFFF} 
\multicolumn{1}{|l|}{\cellcolor[HTML]{FFFFFF}{\color[HTML]{222222} Mounting induced deformation}}          & {\color[HTML]{222222} 0.06}                                                       \\ \hline
\rowcolor[HTML]{FFFFFF} 
\multicolumn{1}{|l|}{\cellcolor[HTML]{FFFFFF}{\color[HTML]{222222} WFE induced by temperature variations}} & {\color[HTML]{222222} 0.39}                                                       \\ \hline
\rowcolor[HTML]{9CD5D4} 
\multicolumn{1}{|l|}{\cellcolor[HTML]{9CD5D4}{\color[HTML]{222222} \textbf{Total (RSS summation)}}}        & {\color[HTML]{222222} \textbf{2.4}}                                               \\ \hline
\end{tabular}
\caption{Wavefront error budget for the BAM. Piston and tilt are excluded as those are covered by line-of-sight or pathlength stability requirements.}
\end{table}
\subsection*{Stabilities}
For computation of the optical path length and beam angular jitter, the temperature variations on the optical plate are computed for the lower-end frequencies, where the coupling is expected to be largest, since the system's thermal low-pass filtering is the least (or even no longer) effective.
The first-order jitter is computed analytically and numerically, taking into account both thermal expansion and dn/dT effects.
Higher-order effects such as the thermo-elastically induced motion of the optical plates (the mounting under an angle results in non-differential effective coefficient of thermal expansion (CTE) and thus a coupling of temperature to mounting angle, laser heating variations from relative intensity noise (RIN\footnote{laser power \SI{2.5}{\watt}, RIN level @ $1\cdot10^{-4}\cdot u_{oms}(f)$})), are computed by applying worst-case (e.g., low-frequency) load cases and transferring the resulting rigid-body motions, deformations as well as temperature and stress fields to Zemax's OpticStudio using the STAR module. The optical path length and beam-pointing stabilities are well within the allocated values (stabilities are computed from the coupling determined as part of the structural-thermal analysis that follows and assuming a thermal noise of the radiation bath and ambient of $\delta T\leq\SI{5}{\micro\kelvin\per\sqrt{\hertz}}\cdot u_{oms}(f)$). 
\begin{table}[hbt!]
\centering
\begin{tabular}{l|l|l|}
\cline{2-3}
\rowcolor[HTML]{3E9BB4} 
\cellcolor[HTML]{FFFFFF}{\color[HTML]{222222} \textbf{}}                                                           & {\color[HTML]{222222} \textbf{\begin{tabular}[c]{@{}l@{}}Angular jitter\\ amp. {(}\si{\nano\radian\per\sqrt{\hertz}}{)}\end{tabular}}} & {\color[HTML]{222222} \textbf{Opt. pathlength jitter amp. {(}\si{\pico\meter\per\sqrt{\hertz}}{)}}} \\ \hline

\rowcolor[HTML]{9CD5D4} 
\multicolumn{1}{|l|}{\cellcolor[HTML]{9CD5D4}{\color[HTML]{222222} \textbf{Requirement}}}                          & {\color[HTML]{222222} \textbf{0.2}}                                                                            & {\color[HTML]{222222} \textbf{0.5}}                                           \\ \hline
\rowcolor[HTML]{D9D9D9} 
\multicolumn{1}{|l|}{\cellcolor[HTML]{D9D9D9}{\color[HTML]{222222} Thermo-elastic effects (linear sum)}}           & {\color[HTML]{222222} \textbf{2.43E-05}}                                                                       & {\color[HTML]{222222} \textbf{0.116}}                                         \\ \hline
\rowcolor[HTML]{FFFFFF} 
\multicolumn{1}{|l|}{\cellcolor[HTML]{FFFFFF}{\color[HTML]{222222} First order effects (CTE + dn/dT)}}             & {\color[HTML]{222222} 2.43E-05}                                                                                & {\color[HTML]{222222}  0.114}                                                  \\ \hline
\rowcolor[HTML]{FFFFFF} 
\multicolumn{1}{|l|}{\cellcolor[HTML]{FFFFFF}{\color[HTML]{222222} Thermo-elastic motion of the plates}}           & {\color[HTML]{222222} 4.95E-10}                                                                                & {\color[HTML]{222222} 0.002}                                                  \\ \hline
\rowcolor[HTML]{FFFFFF} 
\multicolumn{1}{|l|}{\cellcolor[HTML]{FFFFFF}{\color[HTML]{222222} Induced wedge}}                                 & {\color[HTML]{222222} 1.24E-08}                                                                                & {\color[HTML]{222222} 0.000}                                               \\ \hline
\rowcolor[HTML]{D9D9D9} 
\multicolumn{1}{|l|}{\cellcolor[HTML]{D9D9D9}{\color[HTML]{222222} Higher order effects beam jitter (linear sum)}} & {\color[HTML]{222222} \textbf{7.43E-09}}                                                                       & {\color[HTML]{222222} \textbf{0.049}}                                         \\ \hline
\rowcolor[HTML]{FFFFFF} 
\multicolumn{1}{|l|}{\cellcolor[HTML]{FFFFFF}{\color[HTML]{222222} Laser RIN}}                                     & {\color[HTML]{222222} 2.72E-09}                                                                                & {\color[HTML]{222222} 0.025}                                               \\ \hline
\rowcolor[HTML]{FFFFFF} 
\multicolumn{1}{|l|}{\cellcolor[HTML]{FFFFFF}{\color[HTML]{222222} Interface pedestal stability}}                  & {\color[HTML]{222222} 4.71E-09}                                                                                & {\color[HTML]{222222} 0.024}                                            \\ \hline
\rowcolor[HTML]{9CD5D4} 
\multicolumn{1}{|l|}{\cellcolor[HTML]{9CD5D4}{\color[HTML]{222222} \textbf{Total Budget (RSS grey cells)}}}        & {\color[HTML]{222222} \textbf{2.43E-05}}                                                                       & {\color[HTML]{222222} \textbf{0.126}}                                         \\ \hline
\end{tabular}
\caption{Budget containing all contributors to angular jitter and path length jitter. Computed with values or data from the thermo-elastics analysis.}
\end{table}

\subsubsection*{Polarization fidelity}

To evaluate the impact that transmission through the BAM has on the initial polarization state, Mueller calculus is used to determine the polarization state after passing through the BAM. The effects of coatings and stress-induced birefringence are taken into account separately, using the polar decomposition of the Mueller matrices according to Lu and Chipman.\cite{Lu:96}
It was assumed that the stress is homogeneous in the center (conservative worst case). The stress was calculated to assume a value of $\leq $\SI{1}{\mega\pascal}. The other parameters are: a plate thickness of \SI{2.2}{\milli\meter}, a residual stress birefringence of \SI{5}{\nano\meter\per\centi\meter}, a stress optical coefficient of \SI{34}{\nano\meter\per\centi\meter\per\mega\pascal}, a wavelength of \SI{1064}{\nano\meter}, a coating reflectivity of $0.9995$ for s-polarized and $0.999$ for p-polarized light.

\begin{wrapfigure}[20]{r}{0.5\textwidth}\vspace{-7mm}
  \begin{center}
    \includegraphics[width=0.95\linewidth]{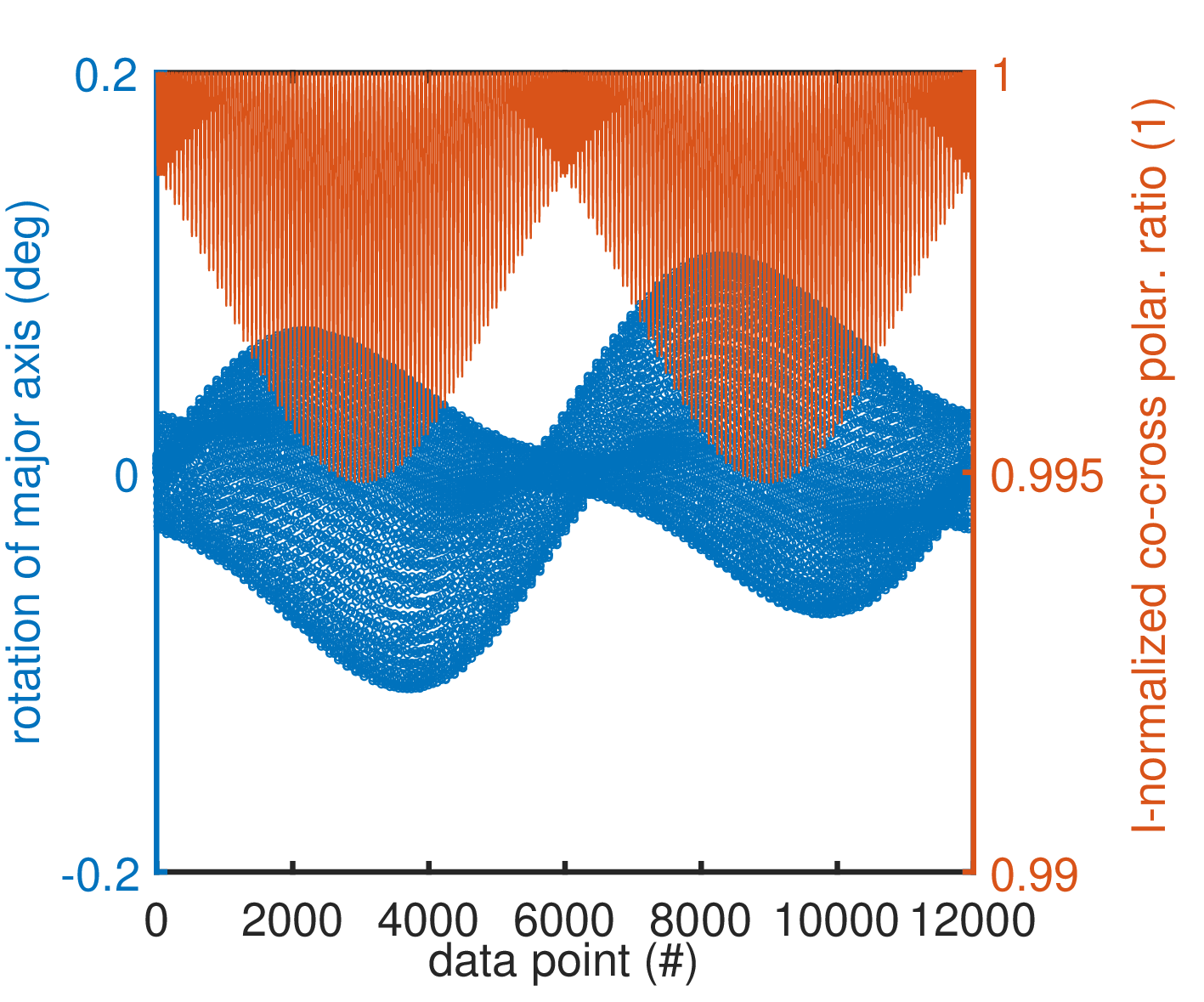}
  \end{center}
  \caption{Angle of rotation of the major axis of the polarization ellipse and co-crosspolarization ratio demonstrating a negligible impact on the output polarization state.}
   \label{fig:4}
\end{wrapfigure}
The resulting rotation of the major semi-axis of the polarization ellipse and the co-crosspolarization ratio $\left(\frac{I_y-I_x}{I_y+I_x}\right)$ are in line with the needs for the mission ($\leq \SI{0.5}{\degree}$ rotation of the initial polarization vector), see Fig.\ref{fig:4}.
It is assumed that the degree of polarization is not affected significantly due to the nature of the element (also see FRED parameters in the straylight section).

\subsubsection*{Lateral displacement and beam off-pointing knowledge}

To correct for the linear TTL coupling, the beam positional knowledge shall be good enough to be able to acquire a new position without relying on iterative corrections, while at the same time ensuring that the resulting TTL residual is kept to an acceptable level. This is to avoid residual TTL degrading the science signal and also to avoid transient gaps in the science data acquisition.
Therefore, an in-depth investigation of the beam positional and angular knowledge is undertaken. The results are given in the table below, and selected contributions are detailed in the appendix. From the budget (see Tab.\ref{tab:5}), it is clear that both parameters have a tight budget and are challenging to attain. The angular eddy current sensor (ECS) performance and calibration are both limiting the positional knowledge. 
\begin{table}[hbt!]
\centering
\begin{tabular}{
>{\columncolor[HTML]{FFFFFF}}l |
>{\columncolor[HTML]{FFFFFF}}l |
>{\columncolor[HTML]{FFFFFF}}l |l|}
\cline{2-4}
{\color[HTML]{222222} \textbf{}}                                                                                                 & {\cellcolor[HTML]{3E9BB4}\color[HTML]{222222} \textbf{\begin{tabular}[c]{@{}l@{}}Beam\\ Position {(}\si{\micro\meter}{)}\end{tabular}}} & {\cellcolor[HTML]{3E9BB4}\color[HTML]{222222} \textbf{\begin{tabular}[c]{@{}l@{}}Beam\\ angle {(}\si{\micro\radian}{)}\end{tabular}}} & \textbf{Comment} \\ \hline
\multicolumn{1}{|l|}{\cellcolor[HTML]{9CD5D4}{\color[HTML]{222222} \textbf{Accuracy requirement}}}                               & \cellcolor[HTML]{9CD5D4}{\color[HTML]{222222} \textbf{2}}                                        & \cellcolor[HTML]{9CD5D4}{\color[HTML]{222222} \textbf{1}}                                       &                  \\ \hline
\multicolumn{1}{|l|}{\cellcolor[HTML]{D9D9D9}{\color[HTML]{222222} Long-term stability (RSS sum)}}                         & \cellcolor[HTML]{D9D9D9}{\color[HTML]{222222} 0.12}                                              & \cellcolor[HTML]{D9D9D9}{\color[HTML]{222222} 0.72}                                             &                  \\ \hline
\multicolumn{1}{|l|}{\cellcolor[HTML]{FFFFFF}{\color[HTML]{222222} Bearing wobble}}                                              & {\color[HTML]{222222} 0.10}                                                                      & {\color[HTML]{222222} 4.77E-06}                                                                 & \SI{50}{\micro\radian}              \\ \hline
\multicolumn{1}{|l|}{\cellcolor[HTML]{FFFFFF}{\color[HTML]{222222} Mechanism actuation (Linear sum)}}                      & {\color[HTML]{222222} 0.06}                                                                      & {\color[HTML]{222222} 0.72}                                                                     & \SI{360}{\degree} both stages              \\ \hline
\multicolumn{1}{|l|}{\cellcolor[HTML]{D5DCE4}{\color[HTML]{222222} PAAM effect}}                                                 & \cellcolor[HTML]{D5DCE4}{\color[HTML]{222222} 0.051}                                             & \cellcolor[HTML]{D5DCE4}{\color[HTML]{222222} 0.017}                                            & \SI{\pm 600}{\micro\radian}              \\ \hline
\multicolumn{1}{|l|}{\cellcolor[HTML]{D5DCE4}{\color[HTML]{222222} BAM actuation}}                                               & \cellcolor[HTML]{D5DCE4}{\color[HTML]{222222} 0.0071}                                            & \cellcolor[HTML]{D5DCE4}{\color[HTML]{222222} 0.7}                                              & (wedge, SFE,...)              \\ \hline
\multicolumn{1}{|l|}{\cellcolor[HTML]{D9D9D9}{\color[HTML]{222222} Mounting effect}}                                             & \cellcolor[HTML]{D9D9D9}{\color[HTML]{222222} 0.016}                                             & \cellcolor[HTML]{D9D9D9}{\color[HTML]{222222} 0.042}                                            &               \\ \hline
\multicolumn{1}{|l|}{\cellcolor[HTML]{FFFFFF}{\color[HTML]{222222} Spring load}}                                                 & {\color[HTML]{222222} 0.016}                                                                     & {\color[HTML]{222222} 0.042}                                                                    &              \\ \hline
\multicolumn{1}{|l|}{\cellcolor[HTML]{D9D9D9}{\color[HTML]{222222} Thermoelastic effects (Linear sum)}}                    & \cellcolor[HTML]{D9D9D9}{\color[HTML]{222222} 0.062}                                             & \cellcolor[HTML]{D9D9D9}{\color[HTML]{222222} 0.073}                                            &               \\ \hline
\multicolumn{1}{|l|}{\cellcolor[HTML]{FFFFFF}{\color[HTML]{222222} rigid body motion (optical plates)}}                                                         & {\color[HTML]{222222} 0.03}                                                                      & {\color[HTML]{222222} 1.48E-06}                                                                 & FEA \& sens. matrix              \\ \hline
\multicolumn{1}{|l|}{\cellcolor[HTML]{FFFFFF}{\color[HTML]{222222} Induced wedge}}                                               & {\color[HTML]{222222} 2.31E-03}                                                                  & {\color[HTML]{222222} 0.073}                                                                    & s. above              \\ \hline
\multicolumn{1}{|l|}{\cellcolor[HTML]{FFFFFF}{\color[HTML]{222222} Thermal effect (CTE and dn/dT)}}                              & {\color[HTML]{222222} 0.03}                                                                      & {\color[HTML]{222222} 3.70E-05}                                                                 & s.above              \\ \hline
\multicolumn{1}{|l|}{\cellcolor[HTML]{D9D9D9}{\color[HTML]{222222} Optical plate angular position read-out (Linear sum)}}  & \cellcolor[HTML]{D9D9D9}{\color[HTML]{222222} 1.07}                                              & \cellcolor[HTML]{D9D9D9}{\color[HTML]{222222} 9.20E-04}                                         &               \\ \hline
\multicolumn{1}{|l|}{\cellcolor[HTML]{FFFFFF}{\color[HTML]{222222} ECS sensor}}                                             & {\color[HTML]{222222} 1.05}                                                                      & {\color[HTML]{222222} 9.02E-04}                                                                 & \SI{0.25}{\degree} tot. ang. error              \\ \hline
\multicolumn{1}{|l|}{\cellcolor[HTML]{FFFFFF}{\color[HTML]{222222} FEE/ digitization}}                                                  & {\color[HTML]{222222} 0.21}                                                                      & {\color[HTML]{222222} 1.80E-04}                                                                 & \SI{0.05}{\degree} tot. ang. error              \\ \hline
\multicolumn{1}{|l|}{\cellcolor[HTML]{D9D9D9}{\color[HTML]{222222} Calibration of as-built system (RSS sum)}}              & \cellcolor[HTML]{D9D9D9}{\color[HTML]{222222} 1.40}                                              & \cellcolor[HTML]{D9D9D9}{\color[HTML]{222222} not applicable}                                   &               \\ \hline
\multicolumn{1}{|l|}{\cellcolor[HTML]{FFFFFF}{\color[HTML]{222222} OGSE characterisation (systematic errors)}}                   & {\color[HTML]{222222} 1.26}                                                                      & {\color[HTML]{222222} { }}                                                                   & allocation              \\ \hline
\multicolumn{1}{|l|}{\cellcolor[HTML]{FFFFFF}{\color[HTML]{222222} Noise}}                                                       & {\color[HTML]{222222} 0.60}                                                                      & {\color[HTML]{222222} { }}                                                                   & allocation              \\ \hline
\multicolumn{1}{|l|}{\cellcolor[HTML]{D9D9D9}{\color[HTML]{222222} Settling (RSS sum)}}                                    & \cellcolor[HTML]{D9D9D9}{\color[HTML]{222222} 0.046}                                             & \cellcolor[HTML]{D9D9D9}{\color[HTML]{222222} 3.53E-04}                                         &              \\ \hline
\multicolumn{1}{|l|}{\cellcolor[HTML]{FFFFFF}{\color[HTML]{222222} Kapton shim shrinkage}}                                       & {\color[HTML]{222222} 0.046}                                                                     & {\color[HTML]{222222} 2.17E-06}                                                                 & diff. shrinkage              \\ \hline
\multicolumn{1}{|l|}{\cellcolor[HTML]{FFFFFF}{\color[HTML]{222222} Gravity release}}                                             & {\color[HTML]{222222} 7.00E-03}                                                                  & {\color[HTML]{222222} 3.53E-04}                                                                 & STOP FEA              \\ \hline
\multicolumn{1}{|l|}{\cellcolor[HTML]{FFFFFF}{\color[HTML]{222222} Ground-to-orbit effect}}                                      & {\color[HTML]{222222} 9.40E-07}                                                                  & {\color[HTML]{222222} { $\approx 0$}}                                                                & worst case CBE              \\ \hline
\multicolumn{1}{|l|}{\cellcolor[HTML]{D9D9D9}{\color[HTML]{222222} Margin (10\%)}}                                               & \cellcolor[HTML]{D9D9D9}{\color[HTML]{222222} 0.19}                                              & \cellcolor[HTML]{D9D9D9}{\color[HTML]{222222} 0.07}                                             &               \\ \hline
\multicolumn{1}{|l|}{\cellcolor[HTML]{9CD5D4}{\color[HTML]{222222} \textbf{Total Budget (RSS, linear sum of the margin)}}} & \cellcolor[HTML]{9CD5D4}{\color[HTML]{222222} \textbf{1.95}}                                     & \cellcolor[HTML]{9CD5D4}{\color[HTML]{222222} \textbf{0.79}}                                    &                  \\ \hline
\end{tabular}
\caption{Beam displacement knowledge and off-pointing budget; the contributors are detailed in the appendix.}
\label{tab:5}
\end{table}
\section*{Calibration}
\begin{figure}[hbt!]
    \centering
    \includegraphics[width=0.33\linewidth]{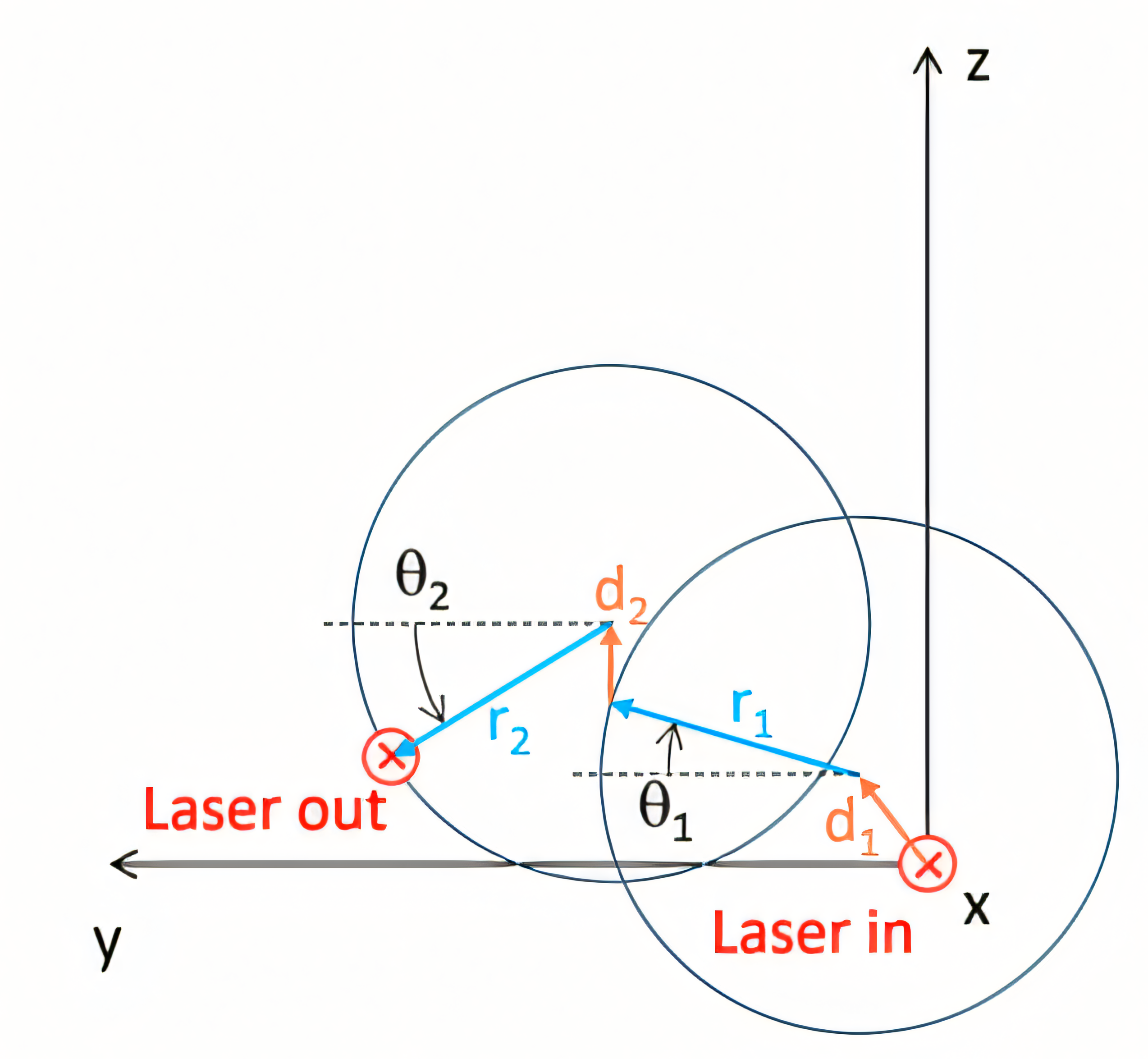}
    \caption{ Sketch of the laser beam displacement in the linear model for small alignment errors. $r_1$ and $r_2$ describe the displacement by the single stages. $\Theta_1$ and $\Theta_2$ show two representative actuation angles which set the direction of the actuated beam displacement for each stage. $d_1$ and $d_2$ indicate the additional constant beam displacement resulting from non-collinearity of the laser beam with each rotation axis (exaggerated).}
    \label{fig:5}
\end{figure}

Experimental measurements of several effects and parameters are required to ensure that the commanded position is sufficiently close to the desired target location (also see beam displacement knowledge budget, Tab.\ref{tab:5}). Below, the mathematical description of the beam displacement using a simple analytical model will be presented. This model relates a set of plate angles to a beam displacement in Cartesian coordinates (see Fig.\ref{fig:5}+\ref{fig:6}). This is followed by an elaboration of shortcomings and ways to address those. Effects not captured by the very simple model will be discussed, and how the systematic errors that result can be corrected for.

\subsubsection*{Beam displacement generalized model}

Accounting for both stages of the mechanism with actuation angles $\Theta_1$ and $\Theta_2$, the total lateral displacement with $\Delta y$ and $\Delta z$ of the transmitted beam can thus be written as:

\begin{align}
    \Delta z&=r_1\cdot\sin\left(\Theta_1+\Delta\varphi_1\right)+r_2\cdot\sin\left(\Theta_2+\Delta\varphi_2\right)+dz \label{sim_equ_1}\\
    \Delta y&=r_1\cdot\cos\left(\Theta_1+\Delta\varphi_1\right)+r_2\cdot\cos\left(\Theta_2+\Delta\varphi_2\right)+dy \label{sim_equ_2}
\end{align}

The mechanical tolerances are captured by the model parameters as follows:

\paragraph{$r_1,r_2$:} Effects such as variations in inter-plate thickness or deviations from nominal tip-tilt angle (mounting) could change the respective value of the displacement magnitude, resulting in a different displacement for two stages of a BAM.

\paragraph{$dx, dz$:} Nonzero values of these parameters occur if the angles between rotational axes and the propagation axis of the laser beam are not zero.

\paragraph{$\Theta_1, \Theta_2$:} Nominal actuation angles originating from limited positioning knowledge and positioning resolution.

\paragraph{$\Delta\varphi_1,\Delta\varphi_2$:} Inaccuracies in the actuation angles originating from limited positioning knowledge and positioning resolution as well as due to offsets in mounting. These variables may be functions of the nominal actuation angles.

\begin{figure}[hbt!]
     \centering
       \begin{subfigure}{0.29\textwidth}
    \includegraphics[width=\textwidth]{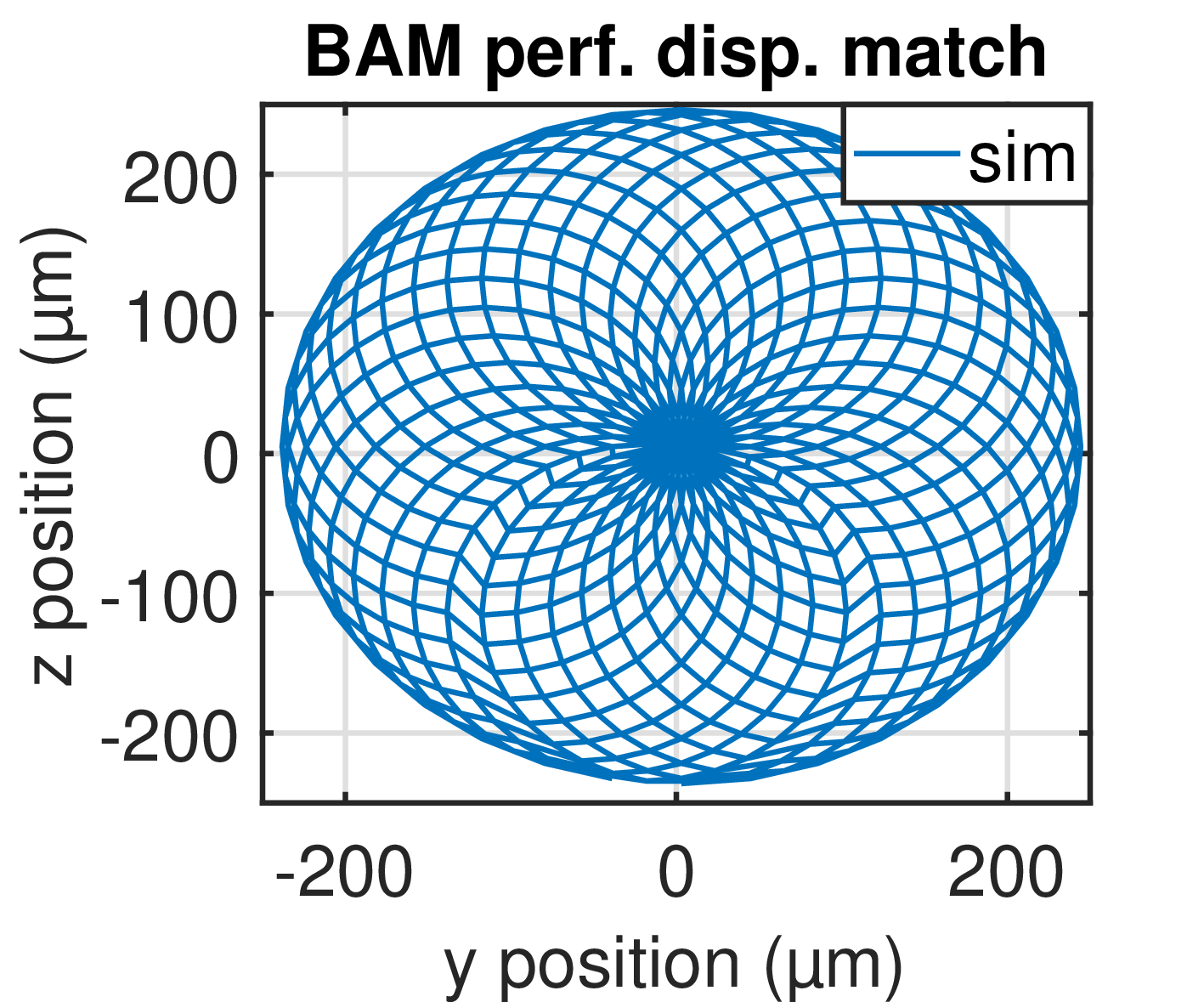}
    \caption{ }
        \label{fig:6a}
    \end{subfigure}
    \begin{subfigure}{0.29\textwidth}
    \includegraphics[width=\textwidth]{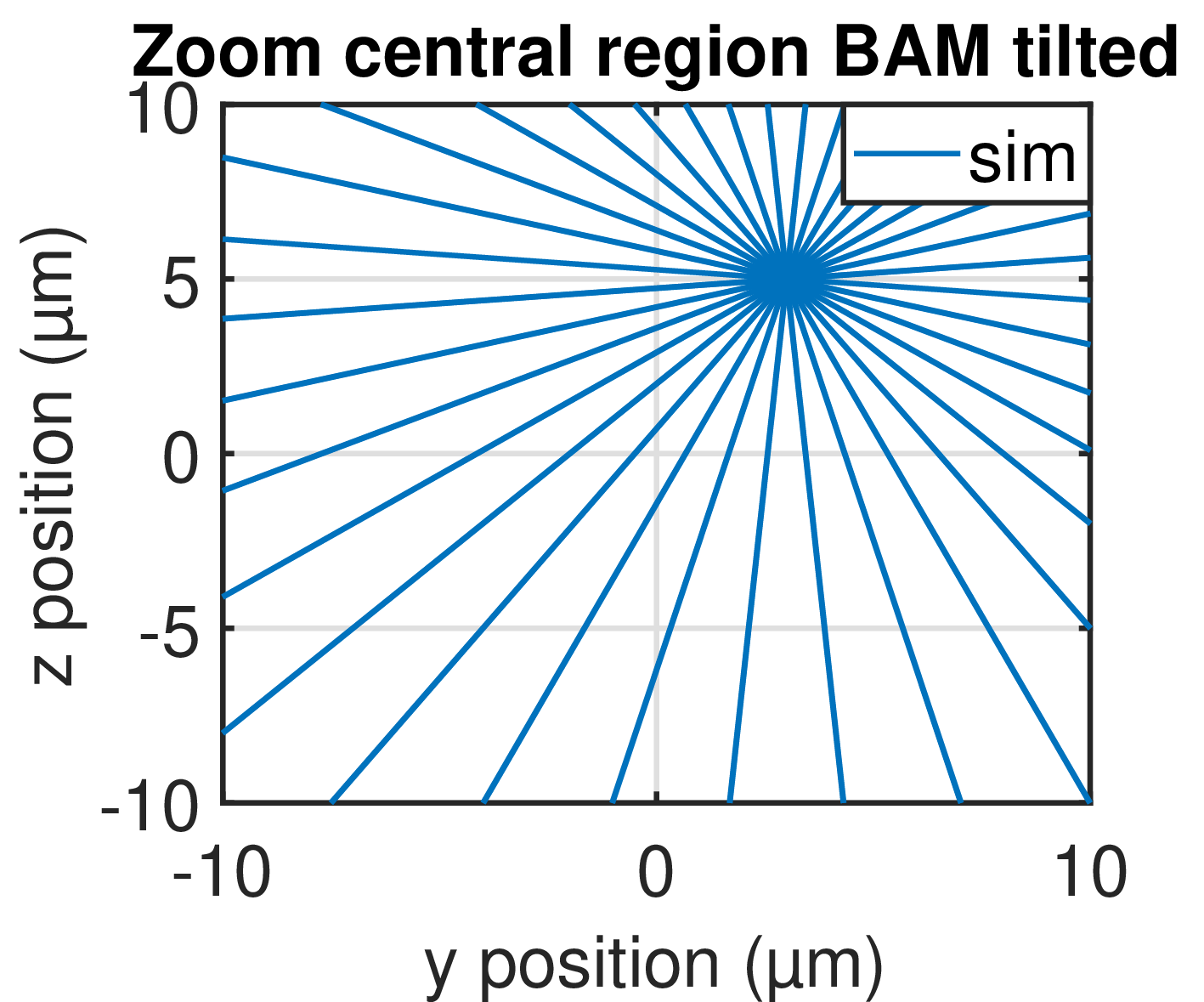}
    \caption{ }
        \label{fig:6b}
        \end{subfigure}
        \begin{subfigure}{0.29\textwidth}
    \includegraphics[width=\textwidth]{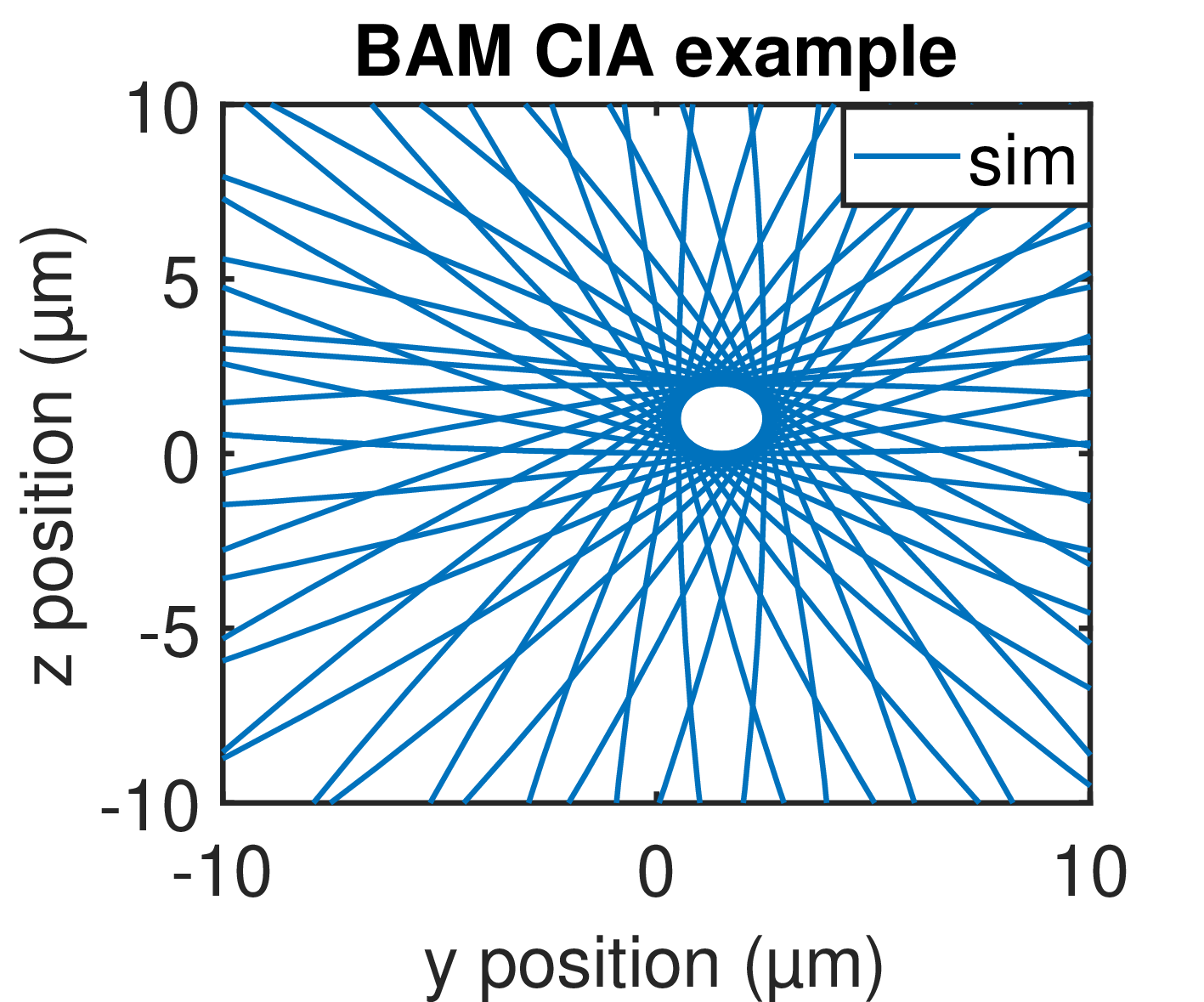}
    \caption{ }
        \label{fig:6c}
    \end{subfigure}
    \caption{Trajectory of the beam displacement when performing one rev with plate one, and per rev of plate one, a 10-degree step with plate 2. Middle: zoom into the left-hand figure central portion in case of perfectly matched thickness and mounting angles, but a common offset in tilt.}
    \label{fig:6}
\end{figure}

The only relevant combination of tolerances from manufacturing and assembly that cannot be compensated by mechanism calibration is the difference between the values of $r_1$ and $r_2$, also referred to as the radius of the circle of inaccessibility $r$, with $r=|r_1-r_2|$. The geometrical representation of the model is depicted in Fig.\ref{fig:5}, example trajectories are shown in Fig.\ref{fig:6}.

\subsection*{PAAM parasitic beam motion}
\begin{wrapfigure}[22]{r}{0.5\textwidth}\vspace{-13mm}
  \begin{center}
    \includegraphics[width=0.95\linewidth]{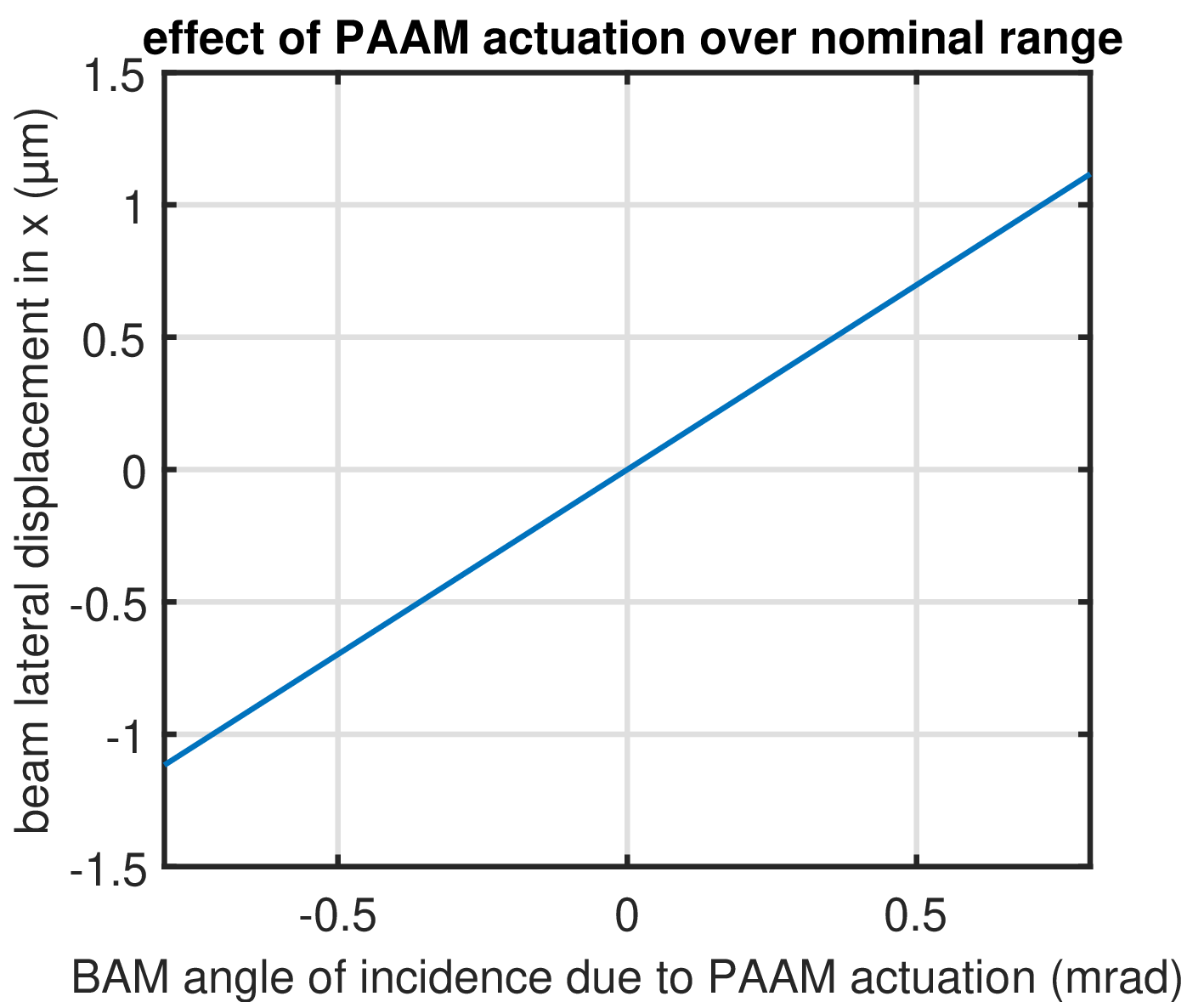}
  \end{center}
  \caption{Effect of the PAAM performing a scan over its nominal range. The parasitic beam displacement would dominate the beam positional knowledge budget if it is not removed following a calibration using a measurement of the PAAM angle.}
   \label{fig:7}
\end{wrapfigure}
The point-ahead angular mechanism (PAAM) introduces an angular offset of the TX-to-RX beam that varies over time, consequently altering the angle of incidence the light has with respect to the optical coordinate frame of the BAM. The result is a lesser beam displacement, similar to an angular misalignment of the BAM on the optical bench. Due to the time dependency, a correction in post-processing is required to prevent a limitation regarding the residual TTL from presenting itself. The TTL introduced (positional difference) versus the PAAM angle is shown in Fig.\ref{fig:7}. Correction in post-processing requires knowledge of the PAAM angle (for example, by knowing how a set voltage corresponds to a certain angle or usage of an encoder).
\section*{Straylight}
The straylight analysis was performed using FRED.
The assumptions and model parameters used are elaborated on in the following.
For all analyses, two sources were created. They are both collimated sources with a circular aperture of the same radius but have different powers.
To collect rays, a screen representing a dummy photodiode was implemented. The photodiode was oversized to neglect the effect of the beam compression by the relay stage in front of the science photodetectors on the LISA OB; oversizing also allowed capturing all nominal rays under shifts introduced by the BAM. Two distances of the photodiode to the BAM exit aperture were evaluated.
The roughness scattering was modelled according to the Wein formula with Dittman correction. 
The contamination scattering was modelled by the built-in Mie model (which has no analytical formula for the BSDF). Lastly, scattering from mechanical parts was described by a generic flat-black-paint model with $20\%$ diffuse reflectivity (which is a conservative assumption).

Tab.\ref{tab:12} in the supplemental material summarizes the assumptions included in the FRED model.

\begin{figure}[hbt!]
     \centering
       \begin{subfigure}{0.39\textwidth}
    \includegraphics[width=\textwidth]{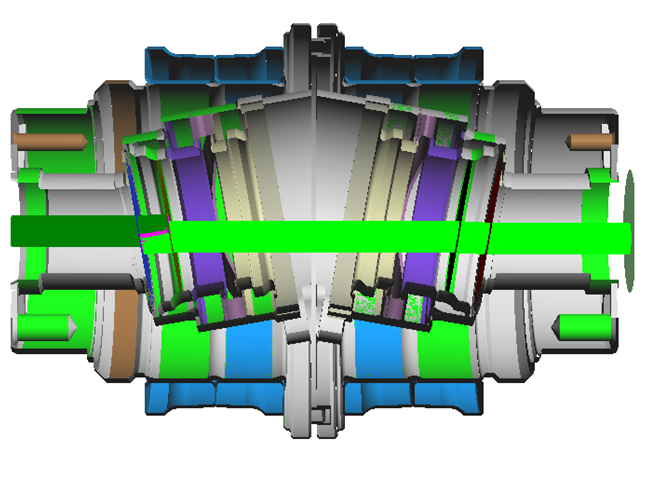}
    \caption{ }
        \label{fig:8a}
    \end{subfigure}
    \begin{subfigure}{0.39\textwidth}
    \includegraphics[width=\textwidth]{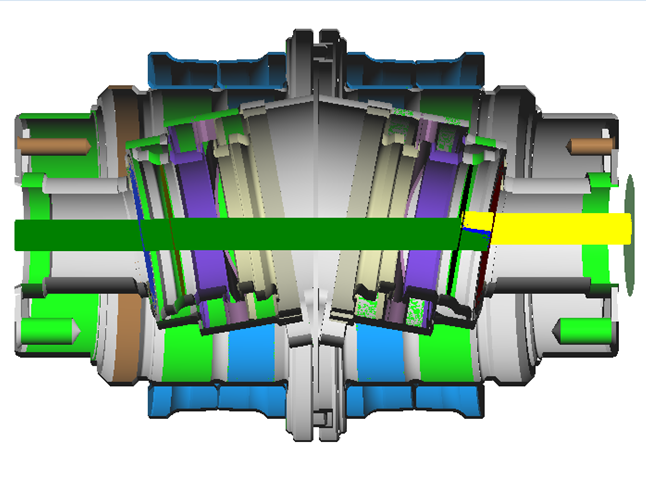}
    \caption{ }
        \label{fig:8b}
        \end{subfigure}
        \begin{subfigure}{0.39\textwidth}
    \includegraphics[width=\textwidth]{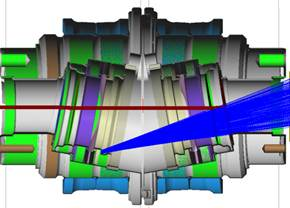}
    \caption{ }
        \label{fig:8c}
    \end{subfigure}
    \begin{subfigure}{0.39\textwidth}
    \includegraphics[width=\textwidth]{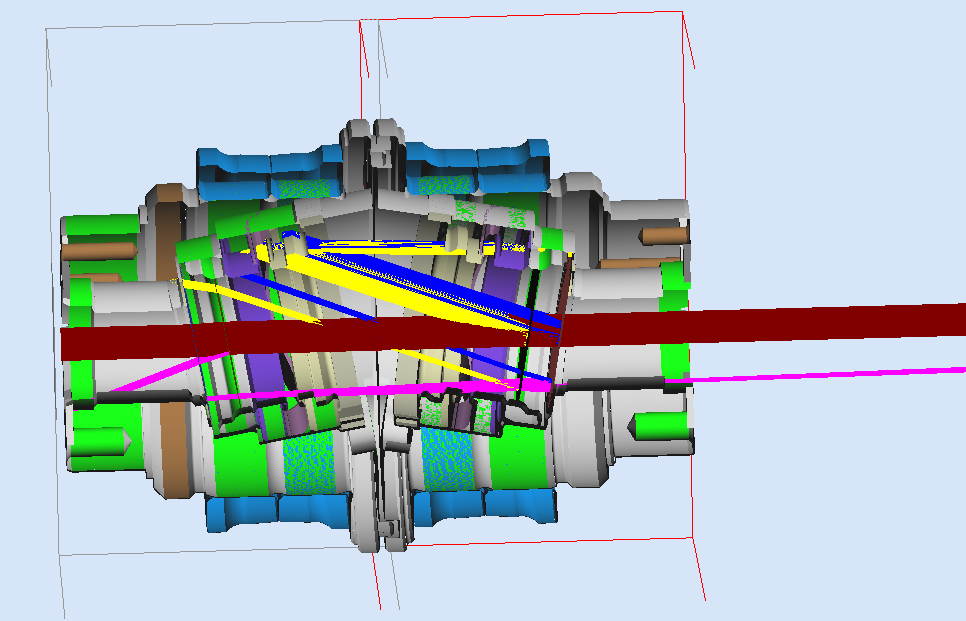}
    \caption{ }
        \label{fig:8d}
        \end{subfigure}
        \caption{a)+b) First-order ghost paths in the LISA BAM, examples.c+d) Scatter level 1 events occurring at LISA BAM mechanical and structural components.}
        \label{fig:8}
\end{figure}
\subsubsection*{Ghosts}
First-order ghosts were considered in the simulation, i.e., two reflections during propagation of rays through BAM were allowed. This results in two paths (reflection within plate 1 and reflection within plate 2, as shown in Fig.\ref{fig:8}a+b; rays reflected from plate 2 do not reach plate 1 but hit the mechanics) that were aggregated together. Table \ref{tab:6} shows the power of the ghosts as well as their separation from the nominal path at the exit aperture.
The simulations and calculations shown below of direct ghosts (which have an angle of $\SI{0.19}{\arcsecond}$ wrt to the nominal beam pointing direction) show that ghosts are only slightly laterally displaced ($\approx\SI{0.5}{\milli\meter}$) and have a relative power of less than 1ppm, resulting in negligible levels of added phase noise to the interferometric measurement; see further below.

\begin{table}[hbt!]
\centering
\begin{tabular}{l|ll|l|lll|}
\cline{2-7}
 & \multicolumn{2}{l|}{\cellcolor[HTML]{3E9BB4}Power (W)}                                & \cellcolor[HTML]{3E9BB4}                                 & \multicolumn{3}{l|}{\cellcolor[HTML]{3E9BB4}Separation (mm)}                                                                \\ \cline{2-3} \cline{5-7} 
                                                          & \multicolumn{1}{l|}{\cellcolor[HTML]{D9D9D9}Specular} & \cellcolor[HTML]{D9D9D9}Ghost & \multirow{-2}{*}{\cellcolor[HTML]{3E9BB4}Angle (arcsec)} & \multicolumn{1}{l|}{\cellcolor[HTML]{D9D9D9}X} & \multicolumn{1}{l|}{\cellcolor[HTML]{D9D9D9}Y} & \cellcolor[HTML]{D9D9D9}Z \\ \hline
\multicolumn{1}{|l|}{\cellcolor[HTML]{D9D9D9}\textbf{Rx}} & \multicolumn{1}{l|}{4.98E-11}                         & 4.98E-17                      & 0.19                                                     & \multicolumn{1}{l|}{0.522798}                  & \multicolumn{1}{l|}{0}                         & 0                         \\ \hline
\multicolumn{1}{|l|}{\cellcolor[HTML]{D9D9D9}\textbf{Tx}} & \multicolumn{1}{l|}{2.49E+00}                         & 2.49E-06                      & 0.19                                                     & \multicolumn{1}{l|}{0.522798}                  & \multicolumn{1}{l|}{0}                         & 0                         \\ \hline
\end{tabular}
\caption{Power of the BAM ghosts as well as spot separation from the nominal transmitted light.}
\label{tab:6}
\end{table}
The beam aperture of the BAM-M shall be sized such as to allow any ghost beam to exit the BAM considering the nominal alignment and beam position with a margin of one beam diameter.

This requirement is met as the displacement is 0.5 mm.

\subsubsection*{Scattering from Mechanics}

It has been observed that for a scatter level of 1, there are certain contributions that could interfere with the system; if necessary, baffles or clips may be added.

Rays are scattered from the mechanics after they have been reflected from the plates. Most of these rays exit the BAM at the angles that do not lead to the photodiode that is in a distance of 300-500 mm to the BAM. This is presented in Figure \ref{fig:8c} on, where rays are let scatter towards the BAM exit. However, a tiny fraction of scattered light exiting the BAM close to the aperture’s edge manages to reach the photodiode (see the right part of this figure, where rays are let scatter towards the photodiode).

Numerical results are provided together with the contributions of the optical scatter in the next section, but with the appropriate baffling, the scattered paths can be fully blocked inside the BAM.

\subsubsection*{Scattering from Optics}

The analysis of the scattering from optics comprises only first-order effects (scattering in transmission from each of the four optical surfaces; no reflections are considered) as they dominate the scattering.

The following table shows the absolute results on the photodiode from optical (and mechanical) scattering as well as relative to the sources and nominal path’s power, for the PD at a distance of 300 mm and the plates configuration so that they compensate the beam shift (named 0°; the configuration 180° describes parallel plates).

\begin{table}[hbt!]
\centering
\begin{tabular}{|
>{\columncolor[HTML]{D9D9D9}}l |ll|ll|ll|}
\hline
\cellcolor[HTML]{D9D9D9}{\color[HTML]{222222} }                                        & \multicolumn{2}{l|}{\cellcolor[HTML]{3E9BB4}\textbf{Power {[}W{]}}}          & \multicolumn{2}{l|}{\cellcolor[HTML]{3E9BB4}\textbf{Ratio to source power}}  & \multicolumn{2}{l|}{\cellcolor[HTML]{3E9BB4}\textbf{Ratio to direct light}}  \\ \cline{2-7} 
\multirow{-2}{*}{\cellcolor[HTML]{D9D9D9}{\color[HTML]{222222} \textbf{Contribution}}} & \multicolumn{1}{l|}{\cellcolor[HTML]{D9D9D9}Tx} & \cellcolor[HTML]{D9D9D9}Rx & \multicolumn{1}{l|}{\cellcolor[HTML]{D9D9D9}Tx} & \cellcolor[HTML]{D9D9D9}Rx & \multicolumn{1}{l|}{\cellcolor[HTML]{D9D9D9}Tx} & \cellcolor[HTML]{D9D9D9}Rx \\ \hline
\textbf{Light source}                                                                  & \multicolumn{1}{l|}{2.50E+00}                   & 5.00E-11                   & \multicolumn{1}{l|}{1.00E+00}                   & 1.00E+00                   & \multicolumn{1}{l|}{}                           &                            \\ \hline
\textbf{PD, direct light}                                                              & \multicolumn{1}{l|}{2.49E+00}                   & 4.98E-11                   & \multicolumn{1}{l|}{9.96E-01}                   & 9.96E-01                   & \multicolumn{1}{l|}{1.00E+00}                   & 1.00E+00                   \\ \hline
\textbf{PD, SL from roughness}                                                         & \multicolumn{1}{l|}{8.84E-08}                   & 1.77E-18                   & \multicolumn{1}{l|}{3.54E-08}                   & 3.54E-08                   & \multicolumn{1}{l|}{3.55E-08}                   & 3.55E-08                   \\ \hline
\textbf{PD, SL from contamination}                                                     & \multicolumn{1}{l|}{5.65E-05}                   & 1.13E-15                   & \multicolumn{1}{l|}{2.26E-05}                   & 2.26E-05                   & \multicolumn{1}{l|}{2.27E-05}                   & 2.27E-05                   \\ \hline
\textbf{PD, SL from mechanics}                                                         & \multicolumn{1}{l|}{2.56E-14}                   & 5.12E-25                   & \multicolumn{1}{l|}{1.02E-14}                   & 1.02E-14                   & \multicolumn{1}{l|}{1.03E-14}                   & 1.03E-14                   \\ \hline
\textbf{PD, Total SL}                                                                  & \multicolumn{1}{l|}{5.66E-05}                   & 1.13E-15                   & \multicolumn{1}{l|}{2.26E-05}                   & 2.26E-05                   & \multicolumn{1}{l|}{2.27E-05}                   & 2.27E-05                   \\ \hline
\end{tabular}
\caption{Numerical results of different scattering contributions for a configuration, where the photodiode is located 300mm behind the BAM and the two plates are rotated to compensate for the beam displacement (see Fig.\ref{fig:9}c).}
\end{table}

The following table shows the total scattered light results for four tested cases (two PD distances, two plate configurations).
\begin{table}[hbt!]
\centering
\begin{tabular}{|l|ll|ll|ll|}
\hline
\rowcolor[HTML]{3E9BB4} 
\cellcolor[HTML]{D9D9D9}{\color[HTML]{222222} }                                         & \multicolumn{2}{l|}{\cellcolor[HTML]{3E9BB4}\textbf{Power {[}W{]}}} & \multicolumn{2}{l|}{\cellcolor[HTML]{3E9BB4}\textbf{Ratio to source power}} & \multicolumn{2}{l|}{\cellcolor[HTML]{3E9BB4}\textbf{Ratio to direct light}} \\ \cline{2-7} 
\rowcolor[HTML]{D9D9D9} 
\multirow{-2}{*}{\cellcolor[HTML]{D9D9D9}{\color[HTML]{222222} \textbf{Configuration}}} & \multicolumn{1}{l|}{\cellcolor[HTML]{D9D9D9}Tx}      & Rx           & \multicolumn{1}{l|}{\cellcolor[HTML]{D9D9D9}Tx}          & Rx               & \multicolumn{1}{l|}{\cellcolor[HTML]{D9D9D9}Tx}          & Rx               \\ \hline
\cellcolor[HTML]{D9D9D9}\textbf{300 mm, 0°}                                             & \multicolumn{1}{l|}{5.66E-05}                        & 1.13E-15     & \multicolumn{1}{l|}{2.26E-05}                            & 2.26E-05         & \multicolumn{1}{l|}{2.27E-05}                            & 2.27E-05         \\ \hline
\cellcolor[HTML]{D9D9D9}\textbf{500 mm, 0°}                                             & \multicolumn{1}{l|}{2.73E-05}                        & 5.47E-16     & \multicolumn{1}{l|}{1.09E-05}                            & 1.09E-05         & \multicolumn{1}{l|}{1.10E-05}                            & 1.10E-05         \\ \hline
\cellcolor[HTML]{D9D9D9}\textbf{300 mm, 180°}                                           & \multicolumn{1}{l|}{5.71E-05}                        & 1.14E-15     & \multicolumn{1}{l|}{2.28E-05}                            & 2.28E-05         & \multicolumn{1}{l|}{2.29E-05}                            & 2.29E-05         \\ \hline
\cellcolor[HTML]{D9D9D9}\textbf{500 mm, 180°}                                           & \multicolumn{1}{l|}{2.74E-05}                        & 5.49E-16     & \multicolumn{1}{l|}{1.10E-05}                            & 1.10E-05         & \multicolumn{1}{l|}{1.10E-05}                            & 1.10E-05         \\ \hline
\end{tabular}
\caption{Total scattering level for different system configurations.}
\end{table}
\subsubsection*{Phase noise added by straylight}
The phase noise contribution of straylight in a balanced interferometer is given by (also see Ref.\cite{opicalbench}):
\begin{equation}
    \delta x_{SL}=\epsilon_{bal}\cdot\epsilon_{pol}\sqrt{\frac{\epsilon_{mode}\cdot P_{SL}}{P_{RX,TX}}}\cdot \delta x
\end{equation}

where $\epsilon_{bal},\epsilon_{pol}$ and $\epsilon_{mode}$ are factors that account for mode and polarization overlap, respectively, and the effectiveness of the balanced detection scheme. $\delta x_{SL}$ is the phase noise contribution to the measurement due to the presence of the stray light, $\delta x$ the phase noise of the stray light, $P_{SL}$ the power of the stray light, and $P_{TX,RX}$ the power of the overlaid nominal received or transmitted beams.
It follows that the noise contribution of direct ghosts in the TX direction (both for transmission to the distant spacecraft and backreflections from the telescope) is negligible thanks to the two reflections required off a surface that is AR-coated with very low reflectivity, yielding a suppression by a factor of more than three orders of magnitude in conjunction with the low pathlength variations over time the BAM is allowed to introduce to avoid direct effects in the first place.
To roughly estimate the added pathlength noise by the TX-BAM added in the RX path to the science signal due to backreflections of the telescope, it is assumed that $\epsilon_{bal}=0.15$, $\epsilon_{mode}=0.5$, $\epsilon_{pol}=0.1$ in case the polarization is not altered significantly, and accounting for the polarizing beamsplitter.The RX power is \SI{50}{\pico\watt}, the TX power \SI{2.5}{\watt} and the backscatter level $10^{-7}$ with a polarization suppression of $0.1$. Because thermal fluctuations on the OB in science mode are expected to be mostly common mode, the phase noise contribution from the backreflex (which is also coherent and has no phase scrambling due to speckle effects) is summed linearly. All assumptions are very much worst-case ones, to be conservative. 
\begin{equation}
    \delta x_{sci,RX}=\delta x_{SL}+\delta x=0.15\cdot \frac{1}{10}\sqrt{\frac{1}{2}}\sqrt{\frac{\SI{2.5}{\watt}\cdot 10^{-7}\cdot 0.1}{\SI{50}{\pico\watt}}}\cdot \SI{0.126}{\pico\meter\per\sqrt{\hertz}}+\SI{0.126}{\pico\meter\per\sqrt{\hertz}}\approx \SI{0.16}{\pico\meter\per\sqrt{\hertz}}
\end{equation}
\section*{Structural and thermal analysis}
 \begin{figure}[hbt!]
     \centering
       \begin{subfigure}{0.49\textwidth}
    \includegraphics[width=\textwidth]{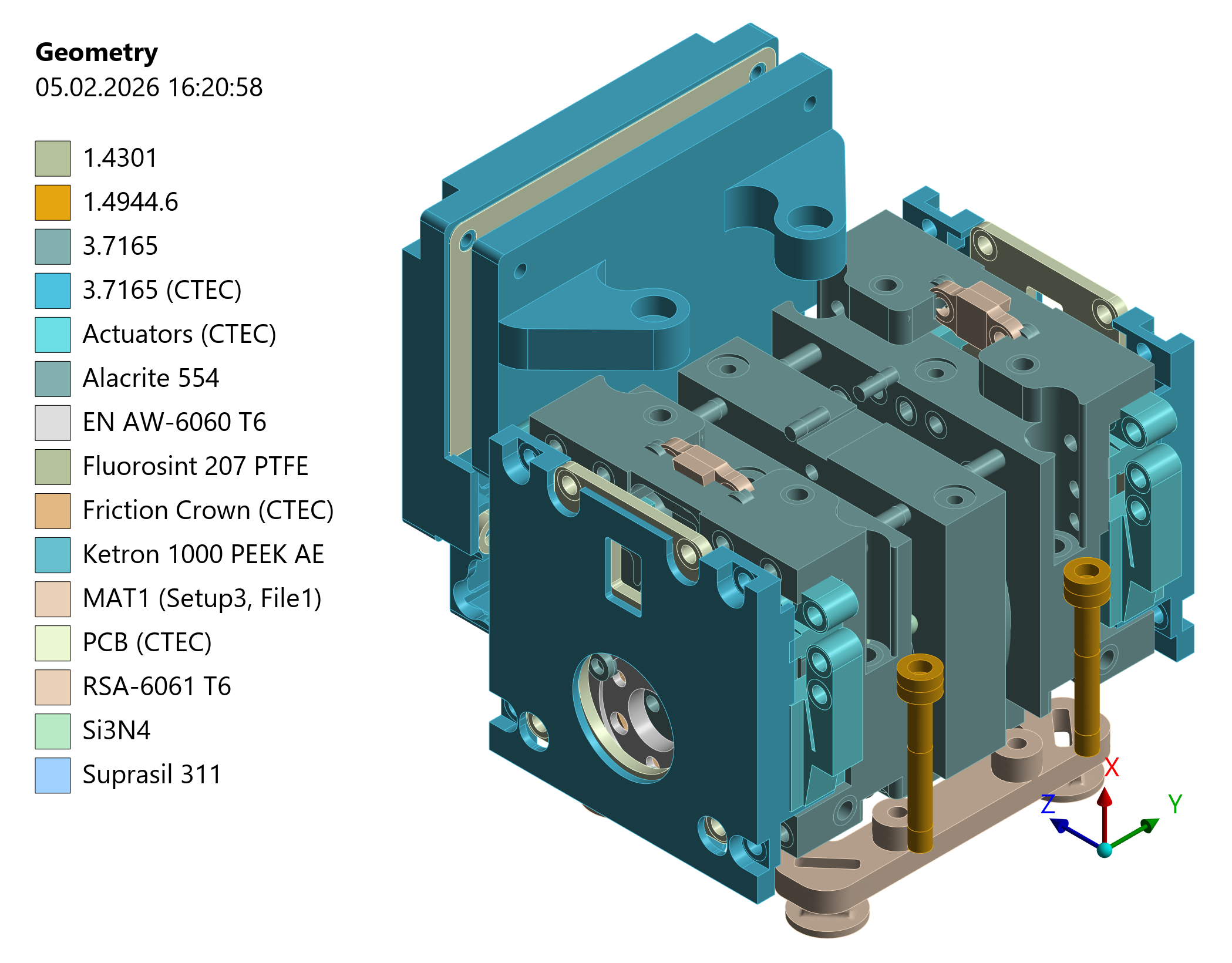}
    \caption{ }
        \label{fig:9a}
    \end{subfigure}
    \begin{subfigure}{0.49\textwidth}
    \includegraphics[width=\textwidth]{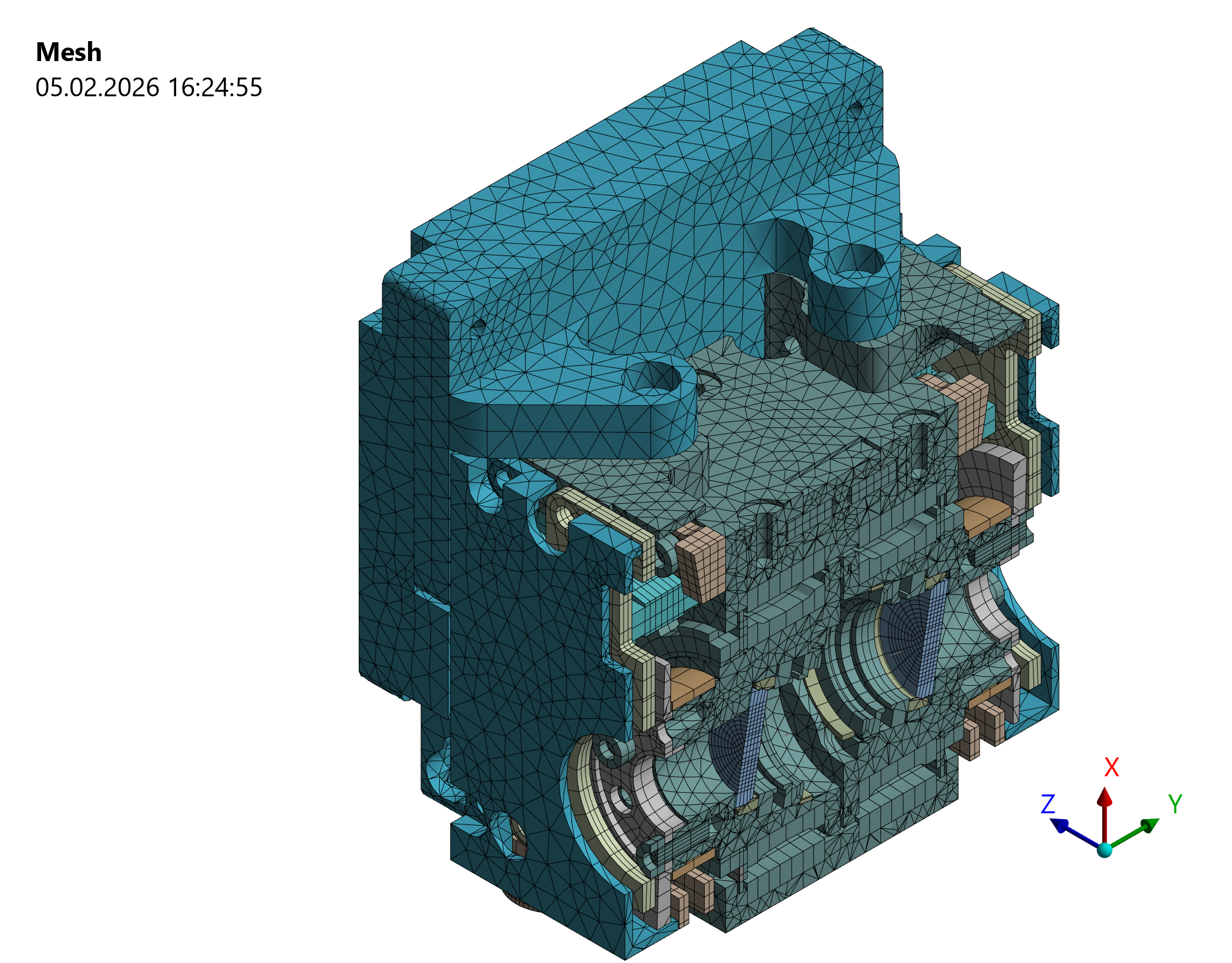}
    \caption{ }
        \label{fig:9b}
        \end{subfigure}
       
        \caption{a) CAD of the LISA BAM mechanism including material assignment. b) Cross-section showing the meshing used in the FEM structural and thermal analysis.}
        \label{fig:9}
\end{figure}
For the structural analysis, the model prepared using Siemens NX is imported to ANSYS and meshed with a granularity suited for the task and verified using standard rules of best practice (comparing element and nodal stresses).
The CAD model with materials assigned can be seen in Fig.\ref{fig:9a} and the meshing in a cross-sectional view in Fig.\ref{fig:9b}.
The quasi-static load specified is 56g, acting independently on each axis. Furthermore, compatibility with the thermal environment expected during launch, corresponding to a temperature range of $\left[\SI{5}{\celsius},\SI{35}{\celsius}\right]$ ($\Delta T=\pm$\SI{15}{\kelvin} with respect to assembly at \SI{20}{\celsius} RT) is required.

Therefore, a temperature of $\SI{35}{\celsius}$ has been combined with the QSL accelerations in three load cases (with accelerations in the three translational degrees of freedom). The fourth load case covers the maximum temperature load of 40°C, which is defined for the non-operational case in the orbit.
Common to all load cases, the stress levels are negligible (\SI{10}{\mega\pascal}). Peaks occur at the constrained I/F. For a summary of the maximum stresses occurring in each component of the assembly, see Tab.\ref{tab:9}.

\begin{table}[hbt!]
\centering
\begin{tabular}{|
>{\columncolor[HTML]{D9D9D9}}l |l|l|l|
>{\columncolor[HTML]{EDEDED}}l |}
\hline
\cellcolor[HTML]{3E9BB4}{\color[HTML]{000000} \textbf{Component}} & \cellcolor[HTML]{3E9BB4}\textbf{Material} & \cellcolor[HTML]{3E9BB4}\textbf{\begin{tabular}[c]{@{}l@{}} $\sigma_{max}$\\ (MPa)\end{tabular}} & \cellcolor[HTML]{3E9BB4}\textbf{\begin{tabular}[c]{@{}l@{}}$\sigma_{limit}$\\ (MPa)\end{tabular}} & \cellcolor[HTML]{3E9BB4}\textbf{MoS} \\ \hline
BAM-M                                                             & 3.7165                                    & 49.6                                                                                   & 612                                                                                        & \textgreater 10                      \\ \hline
opt.plates                                                            & Suprasil 311                              & 2.75                                                                                   & 11                                                                                         & 3.0                                  \\ \hline
misc                                                              & stainless steel                           & 59.5                                                                                   & 191                                                                                        & 2.2                                  \\ \hline
PCBs                                                              & polyimid                                  & 11.9                                                                                   & 50                                                                                         & 3.2                                  \\ \hline
opt. plate mount                                                        & PEEK                                      & 1.9                                                                                    & 87                                                                                         & \textgreater 10                      \\ \hline
opt. plate mount                                                        & PTFE                                      & 2.8                                                                                    & 23                                                                                         & 7.1                                  \\ \hline
Ref. mirror                                                       & RSA-6061 T6                               & 31.2                                                                                   & 207                                                                                        & 5.6                                  \\ \hline
CIP (ESA)                                                         & MAT1                                      & 208                                                                                    & N/A                                                                                        & N/A                                  \\ \hline
\end{tabular}
\caption{Maximum stresses in the various components due to the quasi-static load level of $56g$. Also shown is the elastic limit and the resulting MoS.}
\label{tab:9}
\end{table}

The random load levels requested to be sustained by the BAM mechanism part (the electronics are not located on the optical bench and are thus different and not further detailed here) are detailed in Tab.\ref{tab:10}.

\begin{table}[hbt!]
\centering
\begin{tabular}{|
>{\columncolor[HTML]{D9D9D9}}c 
>{\columncolor[HTML]{FFFFFF}}c 
>{\columncolor[HTML]{FFFFFF}}c |
>{\columncolor[HTML]{FFFFFF}}c 
>{\columncolor[HTML]{FFFFFF}}c 
>{\columncolor[HTML]{FFFFFF}}c |
>{\columncolor[HTML]{FFFFFF}}c |}
\cline{1-3} \cline{7-7}
\multicolumn{3}{|l|}{\cellcolor[HTML]{3E9BB4}{\color[HTML]{343434} \textbf{Qualification Load (IP = OOP)}}}                                      & \multicolumn{1}{l}{\cellcolor[HTML]{FFFFFF}{\color[HTML]{FFFFFF} }} & \cellcolor[HTML]{FFFFFF}{\color[HTML]{FFFFFF} \textbf{}}     & \multicolumn{1}{l|}{\cellcolor[HTML]{FFFFFF}{\color[HTML]{FFFFFF} }} & \cellcolor[HTML]{3E9BB4}{\color[HTML]{343434} \textbf{Acceleration}} \\ \hline
\multicolumn{1}{|c|}{\cellcolor[HTML]{D9D9D9}\textbf{frequency(Hz)}} & \multicolumn{1}{c|}{\cellcolor[HTML]{FFFFFF}\textbf{PSD $(\si{\g^2\per\hertz})$}} & \textbf{dB} & \multicolumn{1}{c|}{\cellcolor[HTML]{FFFFFF}\textbf{OCT}}           & \multicolumn{1}{c|}{\cellcolor[HTML]{FFFFFF}\textbf{dB/OCT}} & \textbf{AREA}                                                        & \textbf{$\si{\g}_{RMS}$}                                                        \\ \hline
\multicolumn{1}{|c|}{\cellcolor[HTML]{D9D9D9}\textbf{20}}       & \multicolumn{1}{c|}{\cellcolor[HTML]{FFFFFF}0.0282}              & *           & \multicolumn{1}{c|}{\cellcolor[HTML]{FFFFFF}*}                      & \multicolumn{1}{c|}{\cellcolor[HTML]{FFFFFF}*}               & *                                                                    & *                                                                    \\ \hline
\multicolumn{1}{|c|}{\cellcolor[HTML]{D9D9D9}\textbf{100}}      & \multicolumn{1}{c|}{\cellcolor[HTML]{FFFFFF}0.1400}              & 6.96        & \multicolumn{1}{c|}{\cellcolor[HTML]{FFFFFF}2.32}                   & \multicolumn{1}{c|}{\cellcolor[HTML]{FFFFFF}3.00}            & 6.73                                                                 & 2.59                                                                 \\ \hline
\multicolumn{1}{|c|}{\cellcolor[HTML]{D9D9D9}\textbf{500}}      & \multicolumn{1}{c|}{\cellcolor[HTML]{FFFFFF}0.1400}              & 0.00        & \multicolumn{1}{c|}{\cellcolor[HTML]{FFFFFF}2.32}                   & \multicolumn{1}{c|}{\cellcolor[HTML]{FFFFFF}0.00}            & 62.73                                                                & 7.92                                                                 \\ \hline
\multicolumn{1}{|c|}{\cellcolor[HTML]{D9D9D9}\textbf{2000}}     & \multicolumn{1}{c|}{\cellcolor[HTML]{FFFFFF}0.0035}              & -16.01      & \multicolumn{1}{c|}{\cellcolor[HTML]{FFFFFF}2.00}                   & \multicolumn{1}{c|}{\cellcolor[HTML]{FFFFFF}-8.00}           & 100.70                                                               & \textbf{10.03}                                                       \\ \hline
\end{tabular}
\caption{Random vibration qualification loads.}
\label{tab:10}
\end{table}

\begin{table}[hbt!]
\centering
\begin{tabular}{|
>{\columncolor[HTML]{D9D9D9}}l |
>{\columncolor[HTML]{FFFFFF}}l |
>{\columncolor[HTML]{FFFFFF}}l |
>{\columncolor[HTML]{FFFFFF}}l |
>{\columncolor[HTML]{FFFFFF}}l |
>{\columncolor[HTML]{FFFFFF}}l |
>{\columncolor[HTML]{FFFFFF}}l |}
\hline
\cellcolor[HTML]{3E9BB4}\textbf{Component} & \cellcolor[HTML]{3E9BB4}\textbf{Material} & \cellcolor[HTML]{3E9BB4}\textbf{\begin{tabular}[c]{@{}l@{}}$\sigma_{x}$\\ (MPa)\end{tabular}} & \cellcolor[HTML]{3E9BB4}\textbf{\begin{tabular}[c]{@{}l@{}}$\sigma_{y}$\\ (MPa)\end{tabular}} & \cellcolor[HTML]{3E9BB4}\textbf{\begin{tabular}[c]{@{}l@{}}$\sigma_{z}$\\ (MPa)\end{tabular}} & \cellcolor[HTML]{3E9BB4}\textbf{$\sigma_{limit}$(MPa)} & \cellcolor[HTML]{3E9BB4}\textbf{MoS} \\ \hline
\textbf{BAM-M}                             & \textbf{3.7165}                           & \textbf{23.6}                                                                                 & \textbf{53}                                                                                   & \textbf{47}                                                                                   & \textbf{612}                                           & \textbf{\textgreater 10}             \\ \hline
\textbf{misc}                              & \textbf{Stainless Steel}                  & \textbf{20.9}                                                                                 & \textbf{45}                                                                                   & \textbf{29}                                                                                   & \textbf{191}                                           & \textbf{5.6}                         \\ \hline
\textbf{Ref. mirror}                       & \textbf{RSA-6061 T6}                      & \textbf{0.5}                                                                                  & \textbf{1.1}                                                                                  & \textbf{0.6}                                                                                  & \textbf{207}                                           & \textbf{\textgreater 10}             \\ \hline
\textbf{opt. plates}                       & \textbf{Suprasil 311}                     & \textbf{0.2}                                                                                  & \textbf{0.3}                                                                                  & \textbf{0.2}                                                                                  & \textbf{11}                                            & \textbf{\textgreater 10}             \\ \hline
\textbf{opt. plate mount}                  & \textbf{PTFE}                             & \textbf{0.1}                                                                                  & \textbf{0.1}                                                                                  & \textbf{0.1}                                                                                  & \textbf{23}                                            & \textbf{\textgreater 10}             \\ \hline
\textbf{opt. plate mount}                  & \textbf{PEEK}                             & \textbf{0.2}                                                                                  & \textbf{0.3}                                                                                  & \textbf{0.2}                                                                                  & \textbf{87}                                            & \textbf{\textgreater 10}             \\ \hline
\textbf{PCBs}                              & \textbf{Polyimid}                         & \textbf{4}                                                                                    & \textbf{9.3}                                                                                  & \textbf{19}                                                                                   & \textbf{50}                                            & \textbf{1.6}                         \\ \hline
\textbf{CIP (ESA)}                         & \textbf{MAT1}                             & \textbf{127}                                                                                  & \textbf{198}                                                                                  & \textbf{204}                                                                                  & \textbf{N/A}                                           & \textbf{N/A}                         \\ \hline
\end{tabular}
\caption{Random load induced stresses ($3\sigma\textrm{-}RMS$, notched) and MoS}
\label{tab:11}
\end{table}
 
Primary notching is done to not exceed the defined unit quasi-static limit (QSL). According to the requirements, the notching limit specified is $QSL=\SI{56}{\g}$, corresponding to a \SI{259}{\newton} reaction force ($+5\%$ margin) towards the I/F of the hard-mounted interface pedestal provided by ESA. The loads applied to each of the three axes to not exceed the QSL can be found in the supplementary material (see Tab.\ref{notched} in the supplemental material).

\begin{figure}[hbt!]
     \centering
       \begin{subfigure}{0.45\textwidth}
    \includegraphics[width=\textwidth]{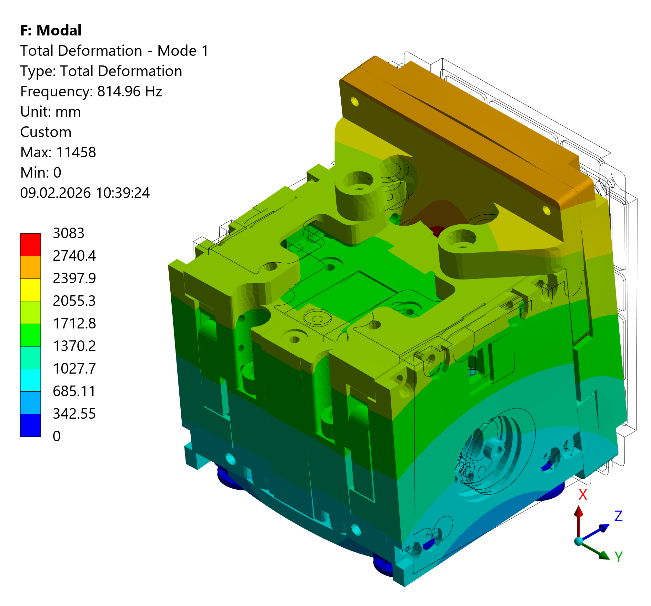}
    \caption{ }
        \label{fig:10a}
    \end{subfigure}
    \begin{subfigure}{0.45\textwidth}
    \includegraphics[width=\textwidth]{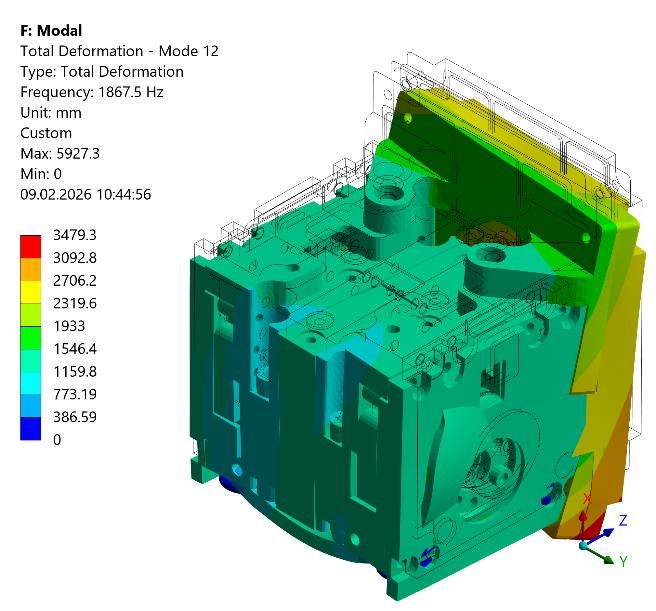}
    \caption{ }
        \label{fig:10b}
        \end{subfigure}
            \begin{subfigure}{0.45\textwidth}
    \includegraphics[width=\textwidth]{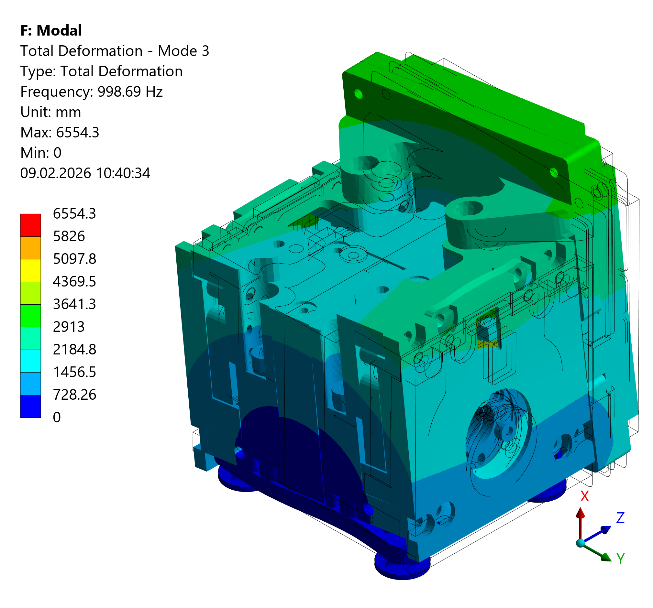}
    \caption{ }
        \label{fig:10c}
        \end{subfigure}
            \begin{subfigure}{0.45\textwidth}
    \includegraphics[width=\textwidth]{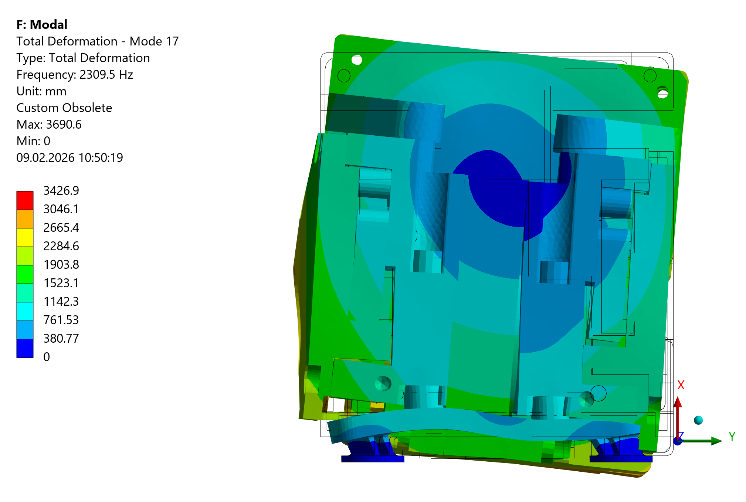}
    \caption{ }
        \label{fig:10d}
        \end{subfigure}
       
        \caption{Eigenmodes of the BAM mechanism a) Mode 1 ROT-Y @ 815 Hz b) Mode 12 TRANS-X @ 1867 Hz c) Mode 3 ROT-Z @ 999 Hz d) Mode 17 ROT-Z @ 2310 Hz.}
        \label{fig:10}
\end{figure}
 
Due to the absence of any resonance frequencies below $\SI{100}{\hertz}$, the specified sine load of \SI{25}{\g} will be covered by the QSL-Analysis.
The calculated force response at the constrained I/F up to \SI{2000}{\hertz} for a \SI{1}{\g} sine excitation in each direction (sine sweep) exceeds the QSL limits of \SI{259}{\newton}, which means a sine-search test with \SI{1}{\g} cannot be performed w/o jeopardizing the structure, while a sine load level between \SI{0.2}{\g} and \SI{0.5}{\g} will be feasible.

In Tab.\ref{tab:11}, the stresses due to random loads are listed for the various components or component groups and compared against the material limit. The MoS is always positive and compliant with ECSS standards. The BAM mechanism is thus expected to survive all structural and thermal loads in good working order.

Furthermore, the modal analysis shows that the first Eigenfrequency of the BAM-M assembly mounted on the CIP is above \SI{800}{\hertz}. The BAM-M design is compliant with the requested Eigenfrequency greater than \SI{750}{\hertz}. A selection of eigenmodes is shown in Fig.\ref{fig:10}.
\begin{figure}[hbt!]
     \centering
       \begin{subfigure}{0.32\textwidth}
    \includegraphics[width=\textwidth]{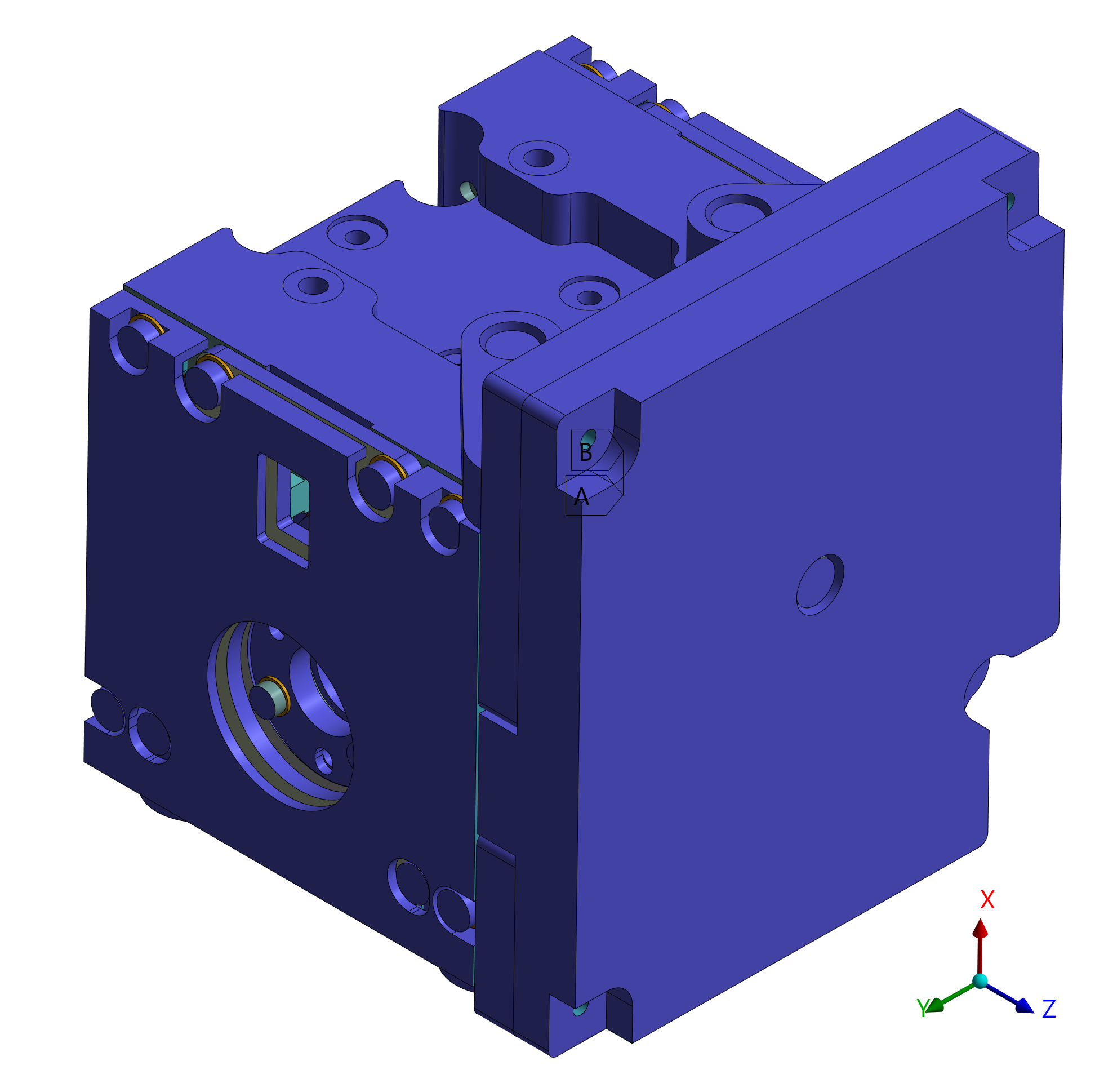}
    \caption{ }
        \label{fig:11a}
    \end{subfigure}
    \begin{subfigure}{0.32\textwidth}
    \includegraphics[width=\textwidth]{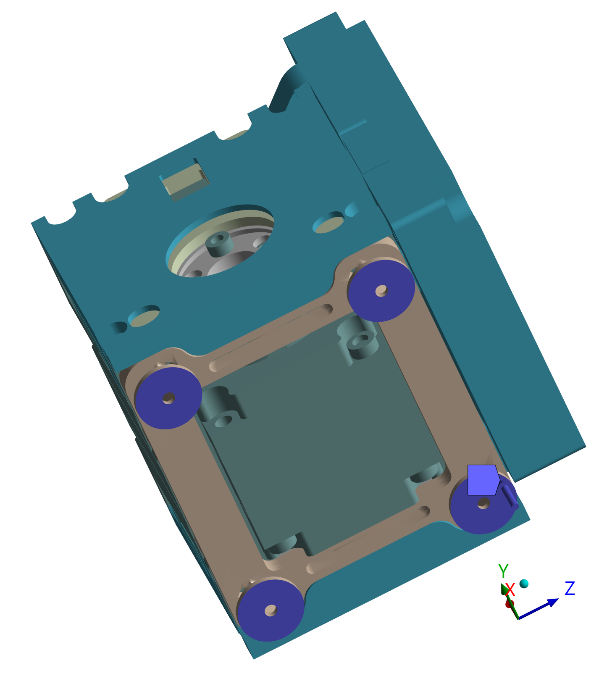}
    \caption{ }
        \label{fig:11b}
        \end{subfigure}
            \begin{subfigure}{0.32\textwidth}
    \includegraphics[width=\textwidth]{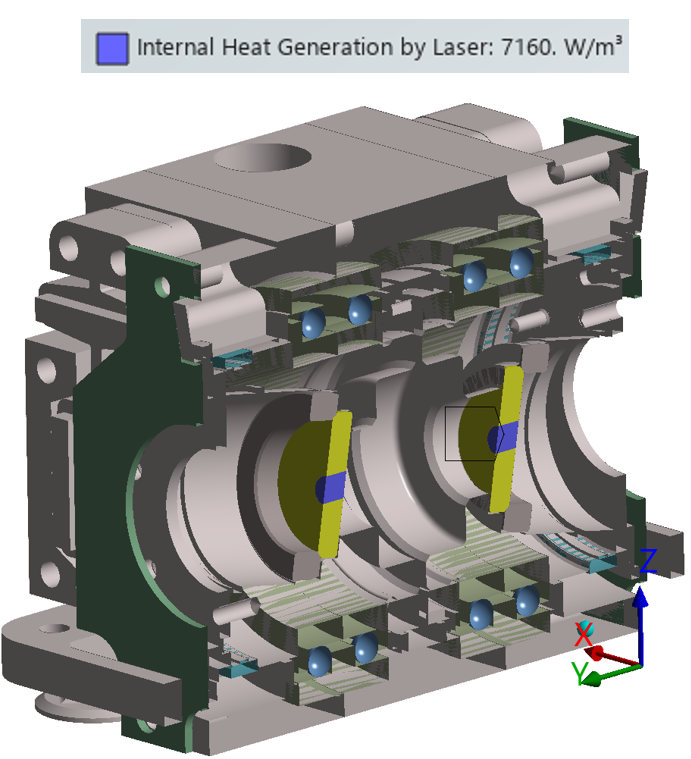}
    \caption{ }
        \label{fig:11c}
        \end{subfigure}
            \begin{subfigure}{0.32\textwidth}
    \includegraphics[width=\textwidth]{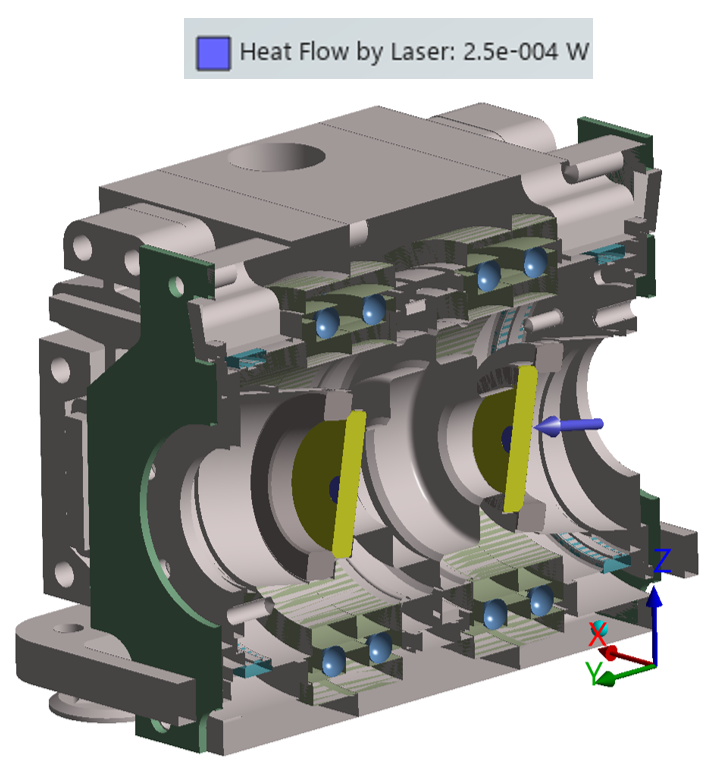}
    \caption{ }
        \label{fig:11d}
        
        \end{subfigure}
                    \begin{subfigure}{0.32\textwidth}
    \includegraphics[width=\textwidth]{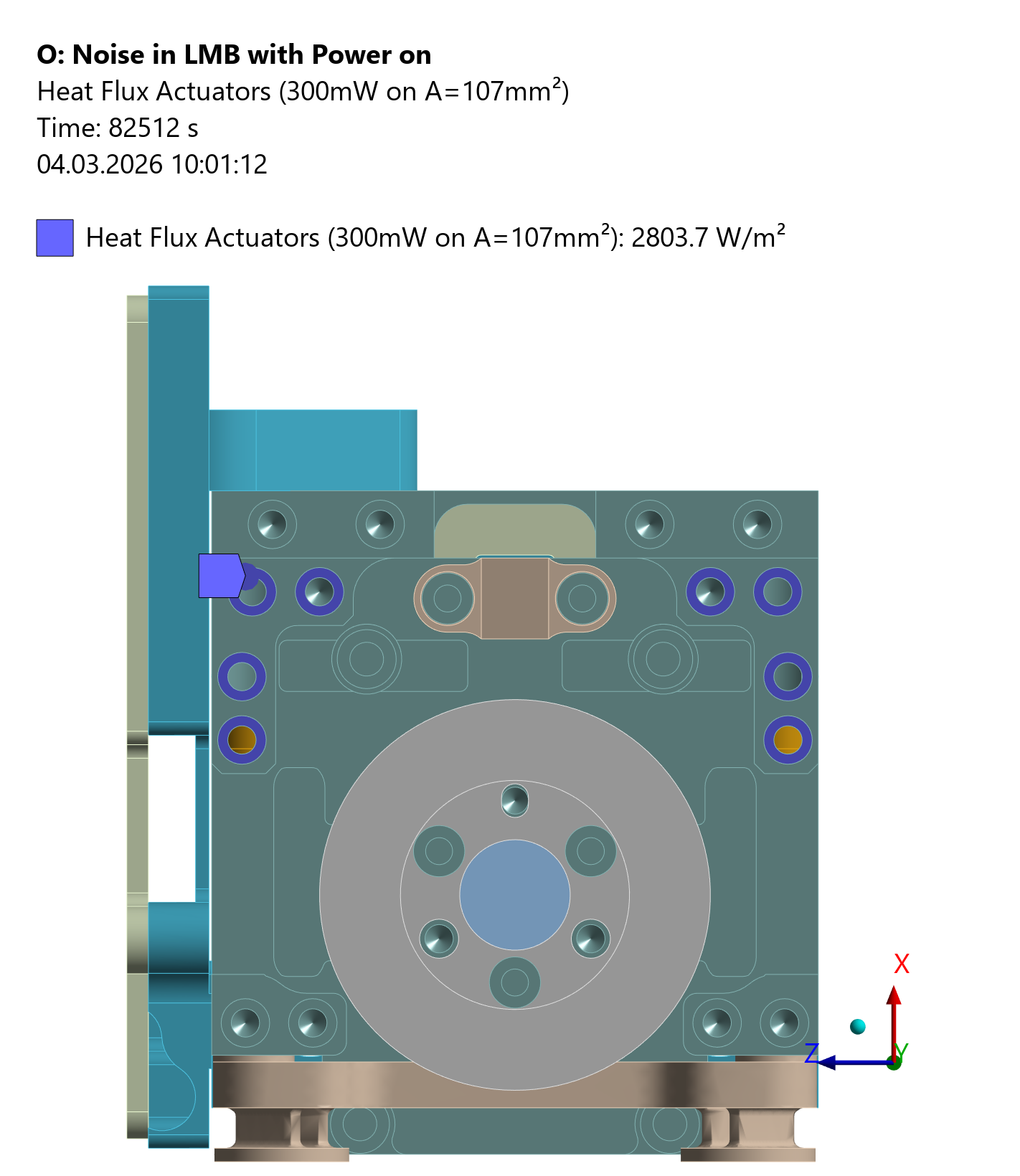}
    \caption{ }
        \label{fig:11e}
        
        \end{subfigure}
                    \begin{subfigure}{0.32\textwidth}
    \includegraphics[width=\textwidth]{11e.png}
    \caption{ }
        \label{fig:11f}
        
        \end{subfigure}
       
        \caption{a) Radiative coupling to ambient radiation bath, b) conductive coupling interface to optical bench and heat load over optical bench as per specification, c) laser heating of the optical plate bulk material, d) laser heating of the coatings applied to the optical plates, e) conductive interface to dissipative piezo actuators, f) heat load injected due to dissipation of the proximity electronics. }
        \label{fig:11}
\end{figure}

\begin{figure}[hbt!]
     \centering
       \begin{subfigure}{0.32\textwidth}
    \includegraphics[width=\textwidth]{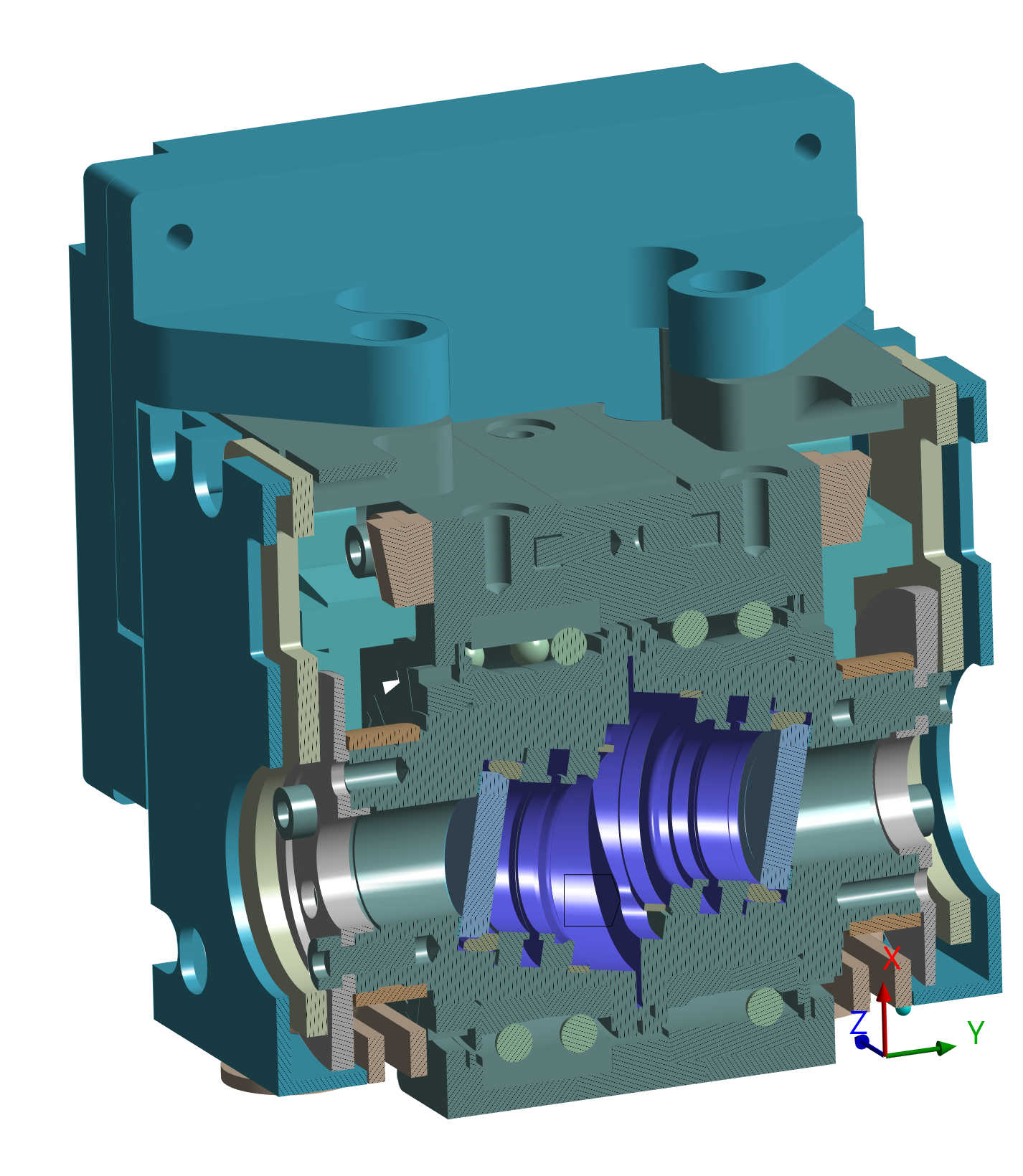}
    \caption{ }
        \label{fig:12a}
    \end{subfigure}
    \begin{subfigure}{0.32\textwidth}
    \includegraphics[width=\textwidth]{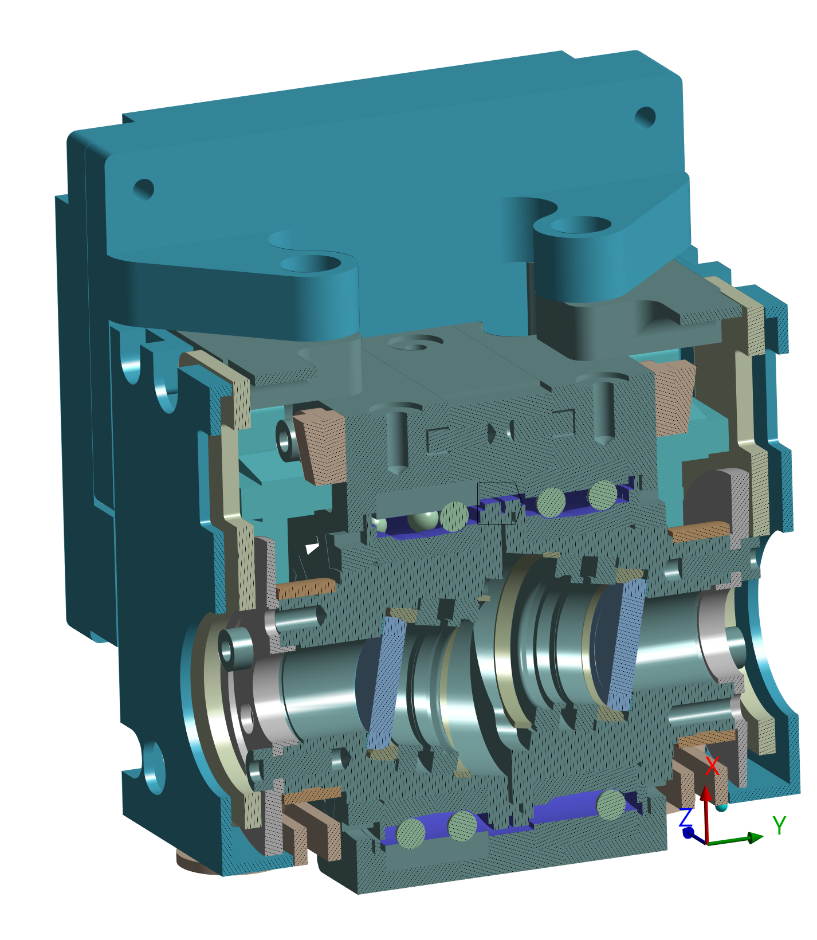}
    \caption{ }
        \label{fig:12b}
        \end{subfigure}
            \begin{subfigure}{0.32\textwidth}
    \includegraphics[width=\textwidth]{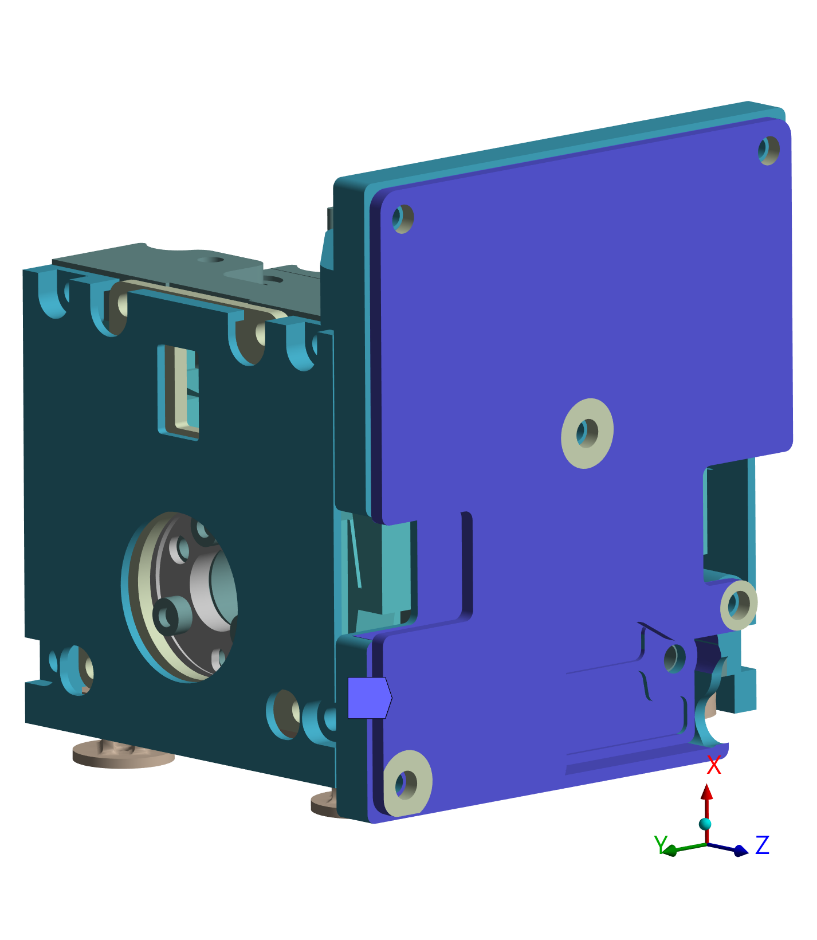}
    \caption{ }
        \label{fig:12c}
        \end{subfigure}
            \begin{subfigure}{0.32\textwidth}
    \includegraphics[width=\textwidth]{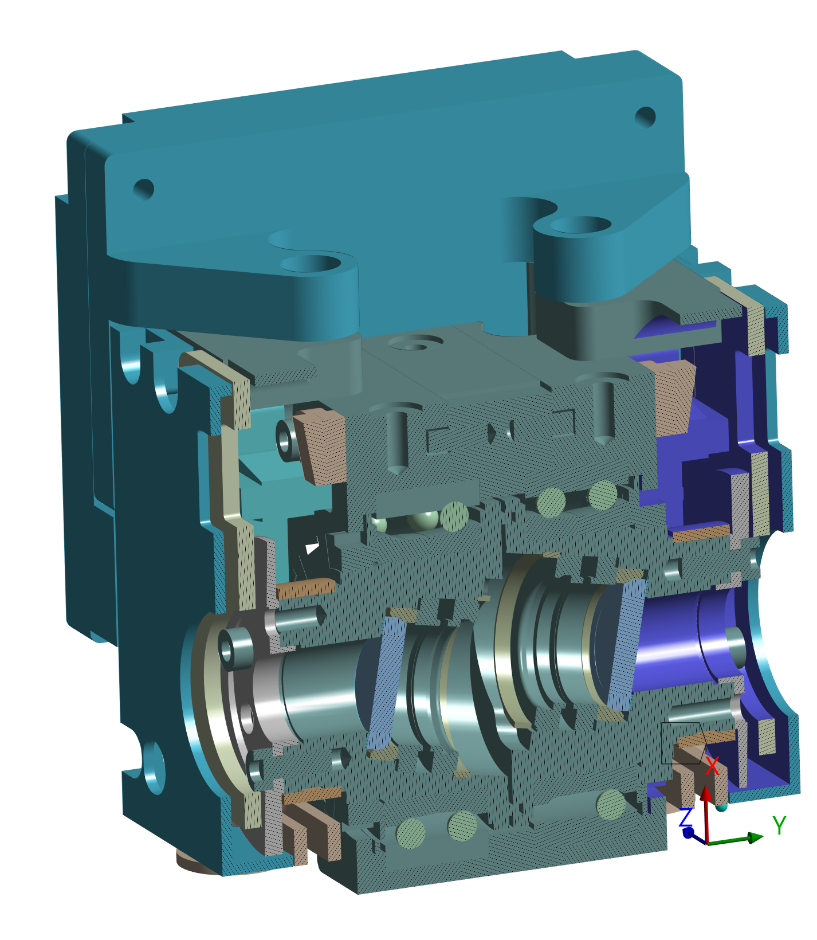}
    \caption{ }
        \label{fig:12d}
        
        \end{subfigure}
                    \begin{subfigure}{0.32\textwidth}
    \includegraphics[width=\textwidth]{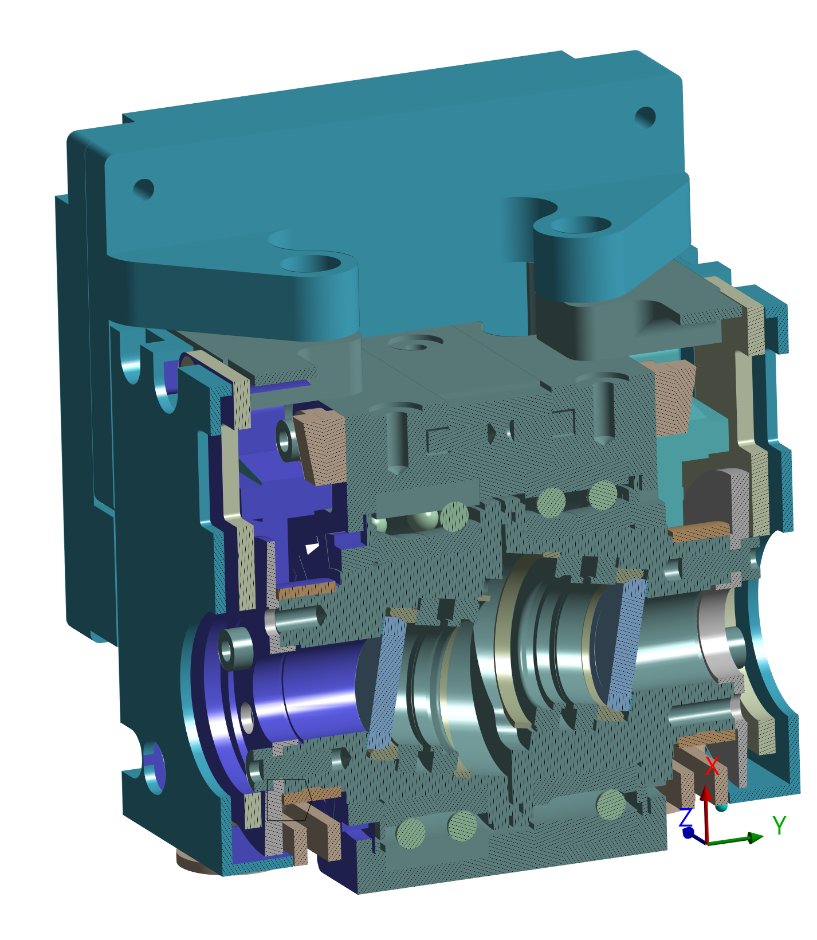}
    \caption{ }
        \label{fig:12e}
        
        \end{subfigure}
      
        \caption{Radiative coupling of the internals via surface-to-surface radiation: a) Enclosure 1: Optics and central inner housing (Titan e = 0.21, Suprasil e = 0.8) b) ball-bearing internals (AISI 440C e = 0.21), c) PCB to prox. elect. housing, titanium to PCB material (emissivity values are confidential), Shaft and front face to eddy current sensor coil PCB (angular encoder, values available upon request).}
        \label{fig:12}
\end{figure}

The thermal analysis requires setting up the load cases and boundary conditions. In Fig.\ref{fig:11}, the boundary conditions considered are shown:  Radiative coupling to ambient (titanium emissivity of $0.2$ and ambient radiation bath temperature of \SI{20}{\celsius} with a (scaled) sine variation of \SI{1}{K} @ \SI{0.1}{\milli\hertz}) and its implementation (surfaces highlighted in blue couple) is shown in a), the heat flow imposed at the interface of pedestal pads to optical bench is shown in b), the bulk heating of the optical plate by the high-powered TX laser beam is shown in c), the laser heating of the coating is implemented as surface heat load based on coating absorption values from the literature d), the bolting interfaces over which heat is injected by conductive coupling during actuation of the piezo actuators is shown in e) and the power dissipation by the front end electronics and the area over which heat will be injected is shown in f).
\begin{table}[hbt!]
\centering
\begin{tabular}{|l|l|l|lll|}
\hline
\rowcolor[HTML]{3E9BB4} 
{\color[HTML]{222222} \textbf{Boundary condition}}                        & {\color[HTML]{222222} \textbf{Type}} & {\color[HTML]{222222} \textbf{Offset (Unit)}} & \multicolumn{1}{l|}{\cellcolor[HTML]{3E9BB4}{\color[HTML]{222222} \textbf{Amplitude (Unit)}}} & \multicolumn{1}{l|}{\cellcolor[HTML]{3E9BB4}{\color[HTML]{222222} \textbf{Waveform}}} & {\color[HTML]{222222} \textbf{frequency}} \\ \hline
\rowcolor[HTML]{FFFFFF} 
\cellcolor[HTML]{D9D9D9}{\color[HTML]{222222} \textbf{Amb. radiation bath}} & {\color[HTML]{222222} Temperature}                & {\color[HTML]{222222} 20°C}                   & \multicolumn{1}{l|}{\cellcolor[HTML]{FFFFFF}{\color[HTML]{222222} 1K}}                        & \multicolumn{1}{l|}{\cellcolor[HTML]{FFFFFF}{\color[HTML]{222222} sine}}              & {\color[HTML]{222222} 0.1mHz}             \\ \hline
\rowcolor[HTML]{FFFFFF} 
\cellcolor[HTML]{D9D9D9}{\color[HTML]{222222} \textbf{Glue pads to OB}}        & {\color[HTML]{222222} Heat Flow}                  & {\color[HTML]{222222} 0W}                     & \multicolumn{1}{l|}{\cellcolor[HTML]{FFFFFF}{\color[HTML]{222222} 0.036W}}                    & \multicolumn{1}{l|}{\cellcolor[HTML]{FFFFFF}{\color[HTML]{222222} sine}}              & {\color[HTML]{222222} 0.1mHz}             \\ \hline
\rowcolor[HTML]{FFFFFF} 
\cellcolor[HTML]{D9D9D9}{\color[HTML]{222222} \textbf{Laser power}}            & {\color[HTML]{222222} Power}                      & {\color[HTML]{222222} 2.5W}                   & \multicolumn{1}{l|}{\cellcolor[HTML]{FFFFFF}{\color[HTML]{222222} 250µW}}                     & \multicolumn{1}{l|}{\cellcolor[HTML]{FFFFFF}{\color[HTML]{222222} sine}}              & {\color[HTML]{222222} 0.1mHz}             \\ \hline
\rowcolor[HTML]{FFFFFF} 
\cellcolor[HTML]{D9D9D9}{\color[HTML]{222222} \textbf{Prox. FEE power}}        & {\color[HTML]{222222} Power}                      & {\color[HTML]{222222} 0.2W}                   & \multicolumn{3}{l|}{\cellcolor[HTML]{FFFFFF}{\color[HTML]{222222} constant}}                                                                                                                                                      \\ \hline
\rowcolor[HTML]{FFFFFF} 
\cellcolor[HTML]{D9D9D9}{\color[HTML]{222222} \textbf{Piezo actuator power}}   & {\color[HTML]{222222} Power}                      & {\color[HTML]{222222} 0.3W}                   & \multicolumn{3}{l|}{\cellcolor[HTML]{FFFFFF}{\color[HTML]{222222} constant}}                                                                                                                                                      \\ \hline
\end{tabular}
\caption{Thermal analysis boundary conditions}
\label{tab:12}
\end{table} In Fig.\ref{fig:12}, the definition of five enclosures to facilitate radiative heat coupling via surface-to-surface radiation in ANSYS is shown; for details, refer to the figure. Please note that some material properties are only available upon request. In such cases, usage of typical values from the literature will yield results close enough to the values shown, such that results can be independently verified.
All bolted I/Fs titanium-titanium modelled by “fixed joints” in the structural analysis have been substituted by bonded contacts featuring a Thermal Contact Conductance value of $T_{CC}=\SI{500}{\watt\per(\square\meter\kelvin)}$, and contact conductances resulting from contact pairs modelled using Coulomb friction (optical plate to shaft via spring-loaded sequential form fits) are computed by ANSYS.
Thermal loads applied are summed up in Tab.\ref{tab:12}.
 
\begin{figure}[hbt!]
     \centering
       \begin{subfigure}{0.45\textwidth}
    \includegraphics[width=\textwidth]{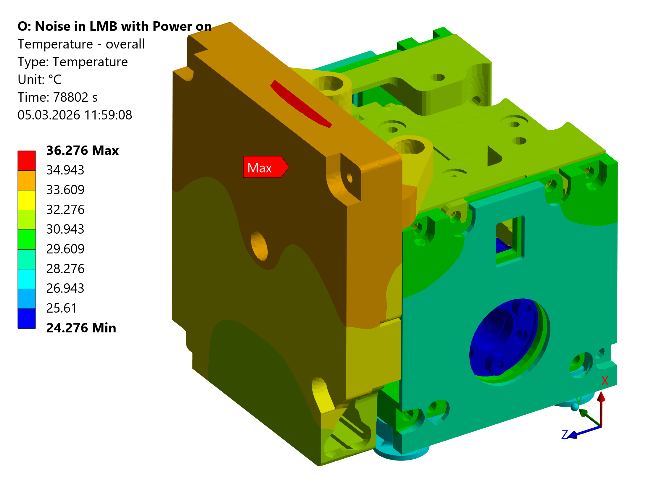}
    \caption{ }
        \label{fig:13a}
    \end{subfigure}
    \begin{subfigure}{0.45\textwidth}
    \includegraphics[width=\textwidth]{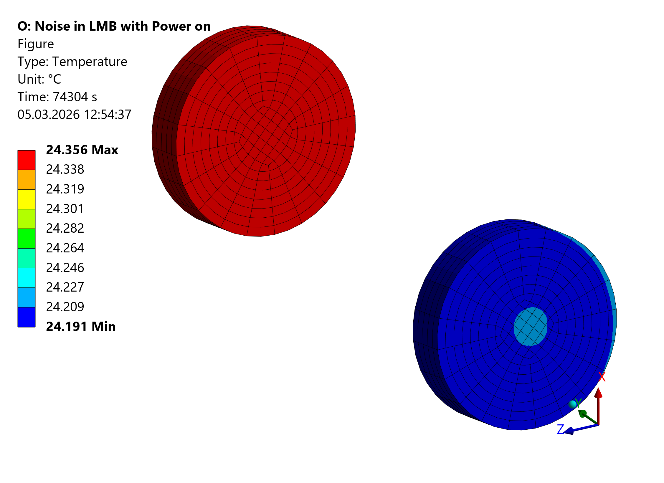}
    \caption{ }
        \label{fig:13b}
        \end{subfigure}
            \begin{subfigure}{0.80\textwidth}
    \includegraphics[width=\textwidth]{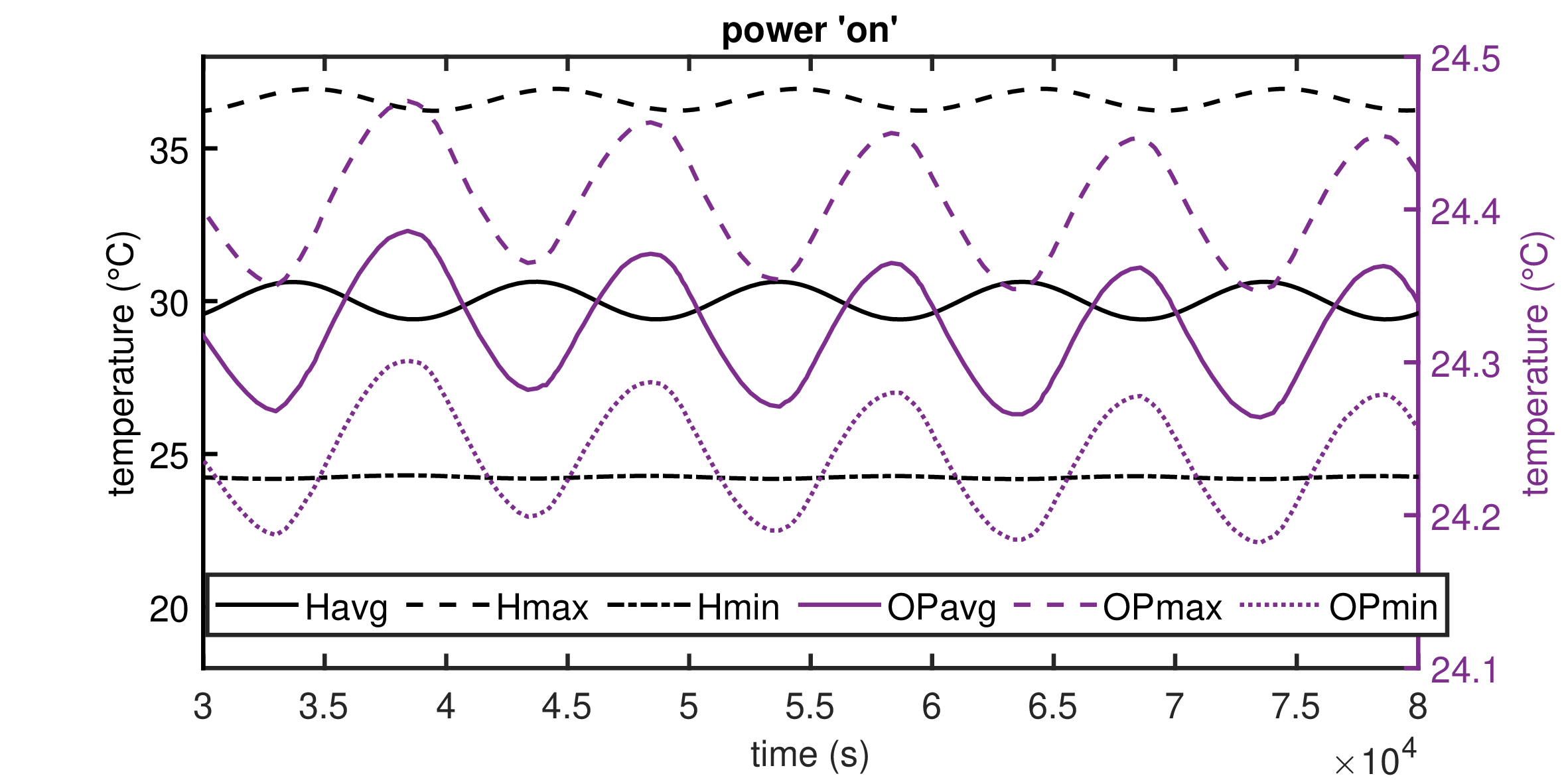}
    \caption{ }
        \label{fig:13c}
        \end{subfigure}
    
        \caption{Temperature fields and evolution over time. a+b) BAM with powered proximity electronics and actuators c)Temperature average, maximum, and minimum over time of housing (H) and optical plates (OP).}
        \label{fig:13}
\end{figure}

The resulting temperature distribution for the load case, where both piezo and proximity electronics boards are dissipating power, is shown in Fig.\ref{fig:13}. Relevant to the optics analysis is the rigid body motion of the plate with respect to its nominal position, stress and temperature fields, and their variation over time. 
Displacement, stress, and temperature fields can be imported to ZEMAX via the STAR module to compute the impact on path length and line-of-sight or pointing jitter. Alternatively, one can use the entries of the sensitivity matrix to transfer displacement variations to path length jitter, etc. Since only first-order effects are expected to contribute to jitter analysis, the two approaches yield the same result within numerical error margins. 

\begin{figure}[hbt!]
     \centering
       \begin{subfigure}{0.45\textwidth}
    \includegraphics[width=\textwidth]{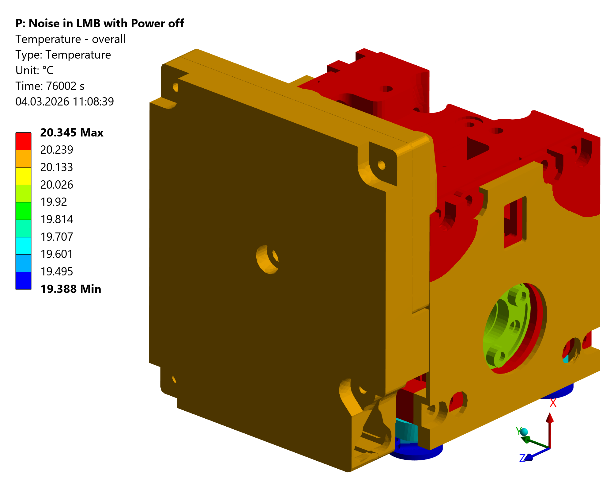}
    \caption{ }
        \label{fig:14a}
    \end{subfigure}
    \begin{subfigure}{0.45\textwidth}
    \includegraphics[width=\textwidth]{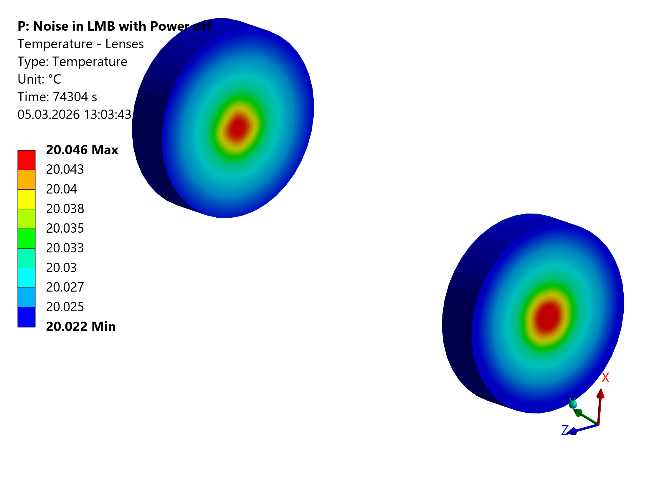}
    \caption{ }
        \label{fig:14b}
        \end{subfigure}
            \begin{subfigure}{0.80\textwidth}
    \includegraphics[width=\textwidth]{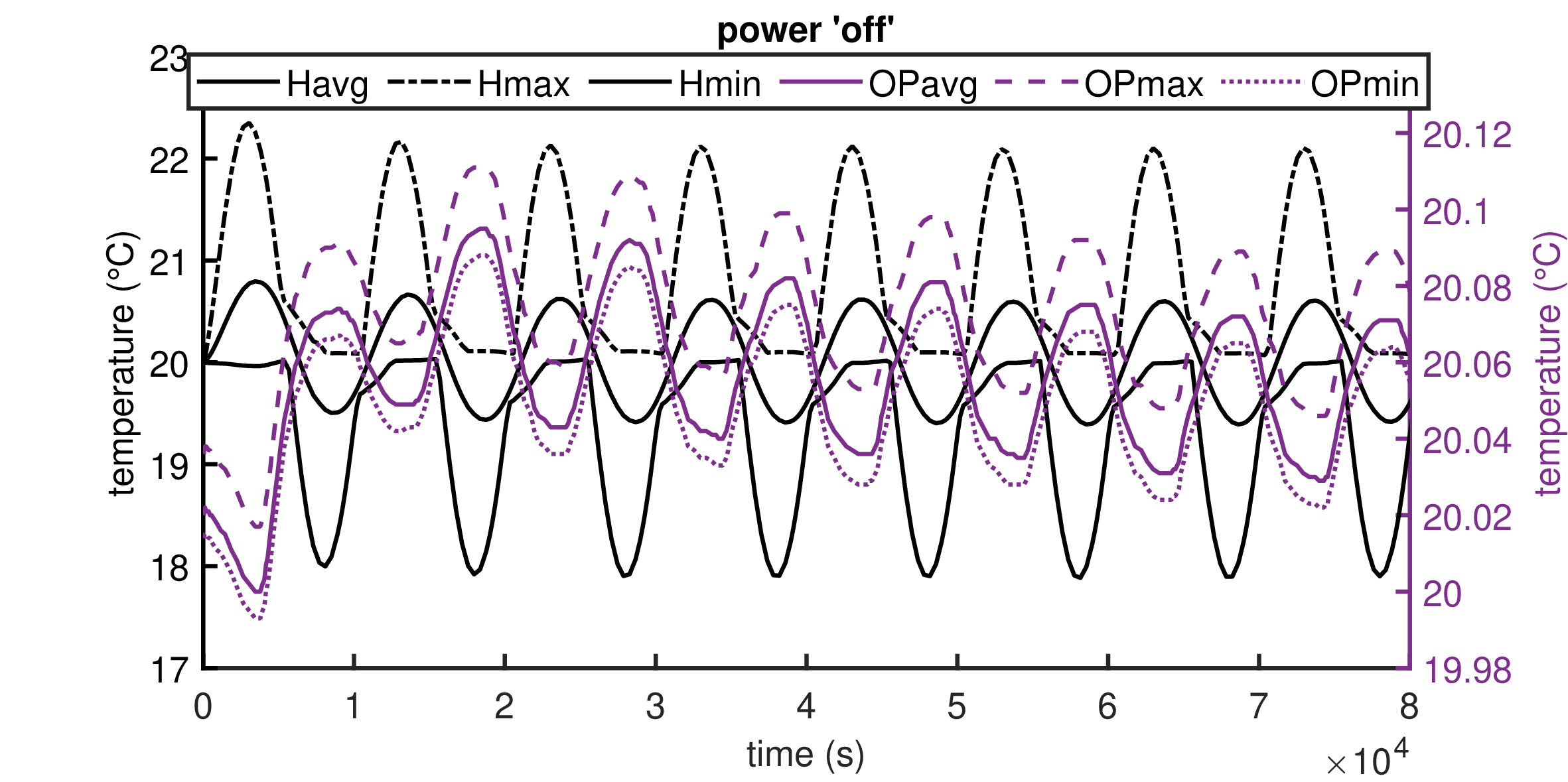}
    \caption{ }
        \label{fig:14c}
        \end{subfigure}

        \caption{Temperature fields and evolution over time. a+b) BAM and optical plates with powered-down proximity electronics and actuators c) Temperature average, maximum and minimum over time of housing (H) and optical plates (OP).}
        \label{fig:14}
\end{figure}

In Fig.\ref{fig:14}, the same scenario is shown, in case the power dissipation of the board and piezos is set to zero watts. As may be expected, the temperature gradients over the structure are much reduced, as is the temperature. Variations are similar, since the board and piezos are modelled via a static dissipation (high-frequency variations are filtered due to the thermal capacitance of the structure).  
\newpage
\section*{Actuator and sensor suite}
\begin{figure}[hbt!]
     \centering
       \begin{subfigure}{0.52\textwidth}
    \includegraphics[width=\textwidth]{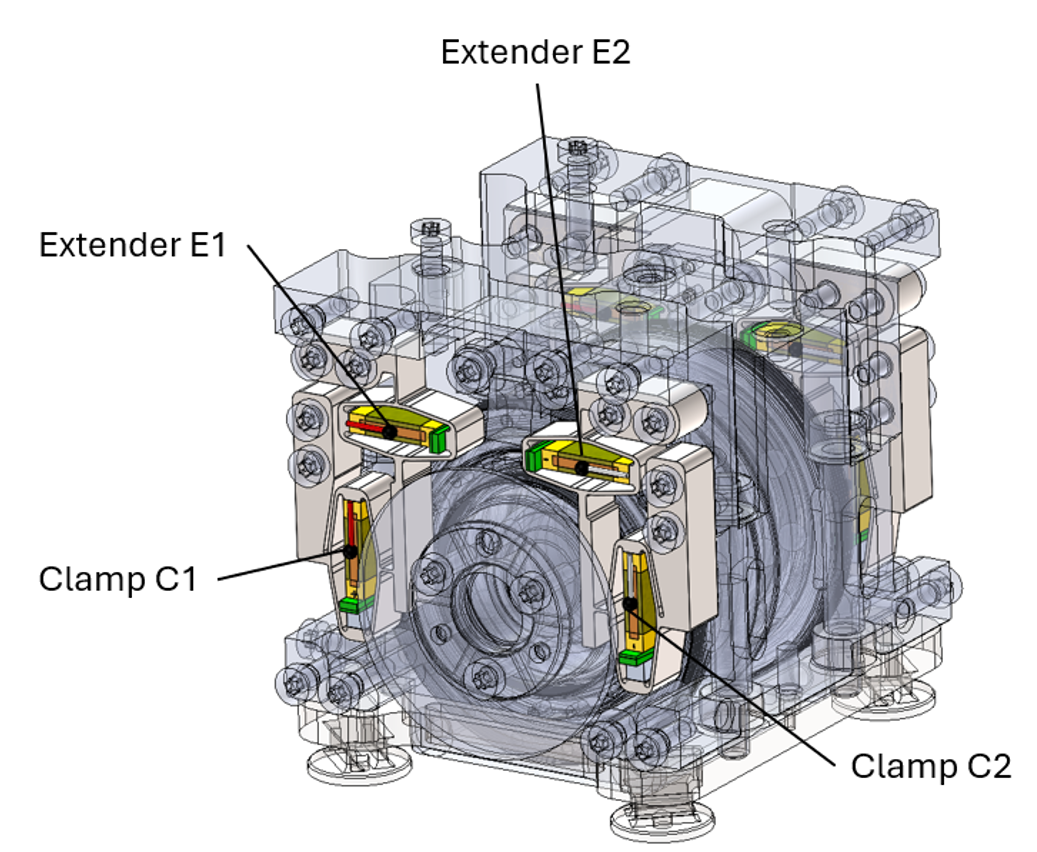}
    \caption{ }
        \label{fig:15a}
    \end{subfigure}
    \begin{subfigure}{0.40\textwidth}
    \includegraphics[width=\textwidth]{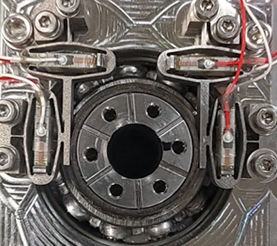}
    \caption{ }
        \label{fig:15b}
        \end{subfigure}
      
        \caption{Piezoelectric motorization: a) BAM-M EM design, b) Inch-worm drive breadboard}
        \label{fig:15}
\end{figure}

The optical plate elements are mounted in the BAM-M and can be independently actuated using two non-magnetic actuator groups each provided by Cedrat Technologies. The two actuator groups work in an inchworm configuration, with one actuator of a group acting as a clamp and the other one performing the stroke (extender). This configuration thus requires four amplified piezos per stage. Since the position needs to be maintained in off, the clamps are designed to be nominally closed and arranged such that CTE effects of the two groups cancel out the torque applied to the shaft via the running surface (s.Fig.\ref{fig:15}). 

The crux of the conversion between the individual piezoelectric actuators' deformations and rotational motion resides in selecting an appropriate drive signal sequence and waveforms, similar to bimorph drives (which, however, require more actuator groups).\cite{Hasselmann_2025} The trade-off performed highlights that the inchworm drive scheme is more suitable for the application than the inertial drive, mainly for the following reasons (also see Ref.\cite{1}):
\begin{itemize}
    \item Particle generation is minimized, as it does not rely on slippage between interfaces in contact. This reduces the wear of the mechanism and prevents, as much as possible, the contamination of the optical elements.
    \item An inch-worm drive generates fewer micro-vibrations due to the reduced accelerations required and lower drive frequencies.
    \item Inertial drive requires higher drive frequencies and more instantaneous current to quickly charge and discharge the piezoelectric actuators. This may increase the complexity of the electronic design compared with the inchworm drive for displacing small inertias and also adds challenges regarding EMC emission.
   
\end{itemize}
Several breadboards (BBM) and simulators were built to verify the behavior of the rotary motion (see Figure \ref{fig:15b}) using four piezoelectric ceramics with a rectangular shape (2x5x\SI{10}{\milli\meter^3}) per stage, compliant with the stringent envelope allocated within the BAM-M design. Piezoelectric ceramics are preloaded in a customized titanium stroke-amplifying module (based on APA® from Cedrat Technologies) to improve their resilience to mechanical environments and increase the usable mechanical stroke. The clamps are pretensioned on the friction crown (running surface) connected to the shaft, so the extender mechanical motion is converted into rotation of the shaft.
One of the crucial sizing exercises of the mechanism is the piezoelectric clamp budget, defined as the allowable opening/preloading range to guarantee the functionality of the mechanism. This budget is driven by two opposing functions:

\begin{itemize}
    \item The clamps shall be able to release contact in order to reset the position of the piezoelectric extender as per the inchworm driving principle presented above.
    \item The clamps shall apply a minimum preload onto the friction crown to transmit the motorization torque, in compliance with the ECSS motorization margin.
\end{itemize}
The limited stroke of the clamps, constrained by the allowable volume, must be optimally distributed among the multiple contributors presented in the Table \ref{tab:13} below. While the majority of these contributors are given by definition - from the boundary conditions of the mission (thermal contributors, ...), per sizing rules (motorization margin) or as a consequence of effects intrinsic to the piezoelectric actuators (aging, creep, ...) the geometrical error budget results in a stringent design requirement (\SI{13}{\micro\meter}) to guarantee a positive margin.

\begin{table}[hbt!]
\centering
\begin{tabular}{|>{\columncolor[HTML]{C0C0C0}} l|l|l|}
\hline
\cellcolor[HTML]{3E9BB4}\textbf{Contributor}                                                                                            & \cellcolor[HTML]{3E9BB4}\textbf{Contributor \%} & \cellcolor[HTML]{3E9BB4}\textbf{Comment} \\ \hline
\textbf{Clamp actuator nominal stroke}                                                                                                  & 100\%                                           &                                          \\ \hline
\textbf{Actuator stroke variation (linear sum)}                                                                                         & 8.6\%                                           &                                          \\ \hline
\textbf{Power electronics supply voltage accuracy}                                                                                      & 3.6\%                                           &                                          \\ \hline
\textbf{Geometrical error } & 18.6\%                                          & Budget is detailed below.                \\ \hline
\textbf{Radial displacement due to bearing compliance}                                                                                  & 1.8\%                                           &                                          \\ \hline
\textbf{AIT (RSS Sum)}                                                                                                                  & 4.7\%                                           &                                          \\ \hline
\textbf{Thermal environment (linear sum)}                                                                                               & 37.0\%                                          &                                          \\ \hline
\textbf{Mechanical environment (settling)}                                                                                              & 3.7\%                                           &                                          \\ \hline
\textbf{Wear}                                                                                                                           & 1.2\%                                           &                                          \\ \hline
\textbf{Motorization (linear sum)}                                                                                                      & 18.8\%                                          &                                          \\ \hline
\textbf{Targeted clearance}                                                                                                             & 2.0\%                                           & Margin remaining                         \\ \hline
\end{tabular}
\caption{Clamp budget contributors}
\label{tab:13}
\end{table}
The contributor table highlights the clamp settling sensitivity to temperature (largest contributor), mainly due to the CTE difference between titanium and the piezoelectric ceramic. This is amplified by the titanium structure, and only partially counterbalanced with the implementation of a passive thermal compensation wedge in series with the piezoelectric ceramic. This strategy reduces the actuator CTE from approximately \SI{100}{ppm\per\celsius} to \SI{40}{ppm\per\celsius}, at the price of a negligible mechanical stroke loss.
Every contributor must be mastered during the integration process to properly control the clamp budget allocation. The final verification will demonstrate the achievement of the motorization margins in vacuum over the full thermal range. 
Vacuum might affect the friction properties of the interface between the clamp actuator and the friction crown, but previous heritages with these materials indicate that the friction coefficient should remain compatible with the design limits.

\begin{figure}[hbt!]
    \centering
    \includegraphics[width=0.99\linewidth]{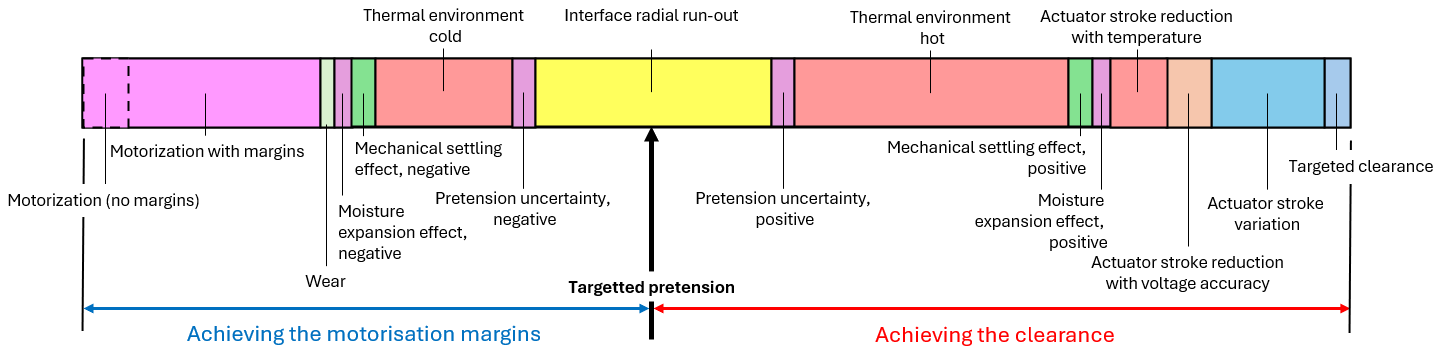}
    \caption{Clamp budget allocation, sorted by motorization needs/clearance}
    \label{fig:16}
\end{figure}

All radial misalignments between the axis of rotation of the bearing outer ring and the geometrical center of the friction crown emerge in a total radial run-out (eccentricity), corresponding to the geometrical error allowable by the clamp in the above-mentioned budget. The geometrical error is a budget composed of the following five contributors:
\begin{enumerate}
    \item radial clearance due to loose fit conditions between bearing outer ring and the housing;
    \item bearing intrinsic radial run-out due to internal coaxiality error of the two bearing rings (inner ring and outer ring);
    \item radial clearance due to loose fit conditions between bearing inner ring and the shaft bearing seat;
    \item coaxiality error between the rotational axes of the Friction Crown and the bearing seat of the shaft;
    \item cylindricity error of the friction crown.
\end{enumerate}
\begin{figure}[hbt!]
    \centering
    \includegraphics[width=0.99\linewidth]{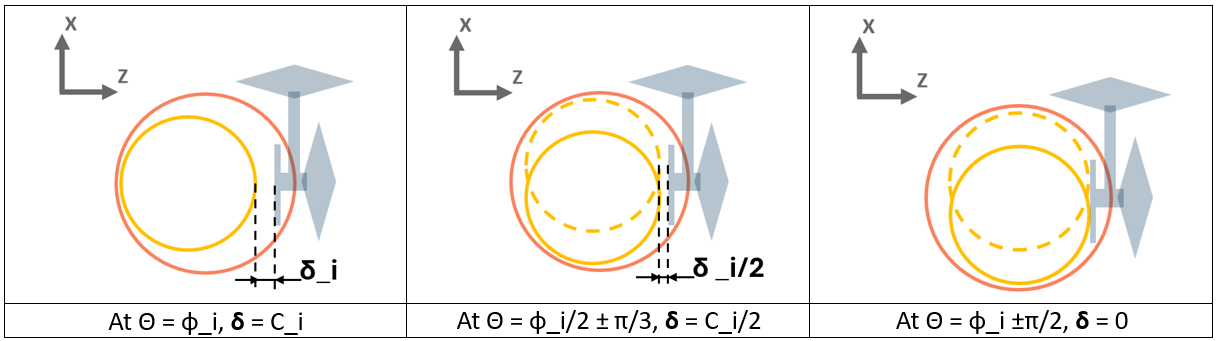}
    \caption{Illustration of sinusoidal error contribution to the radial clearance. $\Theta$ indicates the angle of roation about the y-axis pointing along the out-of-plane vector.}
    \label{fig:16b}
\end{figure}
To minimize the impact of these contributors, the following design solutions have been implemented:
\begin{itemize}
    \item the housing is tailored and manufactured to the measured outer ring of the bearing to reduce the radial clearance between the 2 parts;
    \item bearing intrinsic radial eccentricity: not optimized yet with the bearing manufacturer;
    \item the bearing inner ring is mounted on a slightly press-fit compliant part to cope with thermoelastic effects. The press fit allows having no radial eccentricity but can preload radially the bearing, resulting in an increase of the friction torque not acceptable according to the motorization margin analysis and bearing analysis. Hence, the compliant bearing seat part;
    \item the coaxiality of the friction crown and the compliant bearing seat as well as the cylindricity of the friction crown are optimized by grinding both parts once integrated on the shaft in a one-pass grinding manufacturing step.
\end{itemize}

Contributors 1 to 4 presented above will generate eccentricity, which is a sinusoidal error to the radial clearance and can be expressed as:

\[ \vec{\delta}_i = c_i \left[\cos(\theta+\varphi_i)\,\vec{z} + \sin(\theta+\varphi_i)\,\vec{x}\right] \]

Where $c_i$ is the maximum error due to manufacturing tolerances and $\varphi_i$ is the position of this maximum error randomly distributed over 360° after integration of the mechanism. This is also illustrated in figure~\ref{fig:16b}.

Contributor 5 generates a linear error to the radial clearance: not an eccentricity but a local height difference between Friction Crown and Piezoclamp due to cylindricity error.
For a given integration of the BAM, all these contributors are summed up together and the overall radial clearance can be computed as follow:
\[ \delta_{\text{radial run out,tot}}(\theta) = c_1\cos(\theta+\varphi_1) + c_2\cos(\theta+\varphi_2) + c_3\cos(\theta+\varphi_3) + c_4\cos(\theta+\varphi_4) + c_5 \]

\begin{table}[hbt!]
\centering
\resizebox{\textwidth}{!}{
\begin{tabular}{|>{\columncolor[HTML]{C0C0C0}}c|l|c|c|c|}
\hline
\cellcolor[HTML]{3E9BB4}\textbf{Name} & \cellcolor[HTML]{3E9BB4}\textbf{Description} & \cellcolor[HTML]{3E9BB4}\textbf{Constant / Parameter} & \cellcolor[HTML]{3E9BB4}\textbf{Distribution Law} & \cellcolor[HTML]{3E9BB4}\textbf{Value}\\ 
\hline C1 & Nominal clearance for mounting bearing outer ring with loose fit conditions + manufacturing tolerances & Parameter & Normal law & \makecell[c]{$\mu = \SI{6.2}{\micro\meter}$ \\ $\sigma =\SI{0.7}{\micro\meter}$} \\
\hline C2 & \SI{3}{\micro\meter} based on supplier catalogue, to be consolidated from EM rings measurement & Constant & N/A & \SI{3}{\micro\meter} \\
\hline C3 & Nominal clearance for mounting bearing inner ring with press fit conditions + manufacturing tolerances & Parameter & Normal law & \makecell[c]{$\mu = \SI{-3}{\micro\meter} $\\ $\sigma =\SI{1.33}{\micro\meter}$} \\
\hline C4 & \SI{5}{\micro\meter} manufacturing tolerances of coaxiality between Shaft and Friction Crown & Parameter & Normal law & \makecell[c]{$\mu = \SI{0}{\micro\meter}$ \\ $\sigma =\SI{0.833}{\micro\meter}$} \\
\hline C5 & \SI{5}{\micro\meter} manufacturing tolerances for cylindricity of Friction Crown & Parameter & Normal law & \makecell[c]{$\mu = \SI{0}{\micro\meter}$ \\ $\sigma =\SI{0.833}{\micro\meter}$} \\ 
\hline $\phi_1$ & Max wobble angular position for Bearing OR/Housing & Parameter & Random uniform & $[0;360[\si{\degree}$ \\
\hline $\phi_2$ & Max wobble angular position for bearing intrinsic wobble & Parameter & Random uniform & $[0;360[\si{\degree}$ \\
\hline $\phi_3$ & Max wobble angular position for Bearing IR/Shaft after mounting & Parameter & Random uniform & $[0;360[\si{\degree}$ \\ 
\hline $\phi_4$ & Max wobble angular position for FC/Bearing IR seat coaxiality error & Parameter & Random uniform & $[0;360[\si{\degree}$ \\ 
\hline
\end{tabular}}
\caption{Parameters and distributions used in the radial runout MC Analysis}
\label{tab:16}
\end{table}

\begin{figure}[hbt!]
    \centering
    \includegraphics[width=0.99\linewidth]{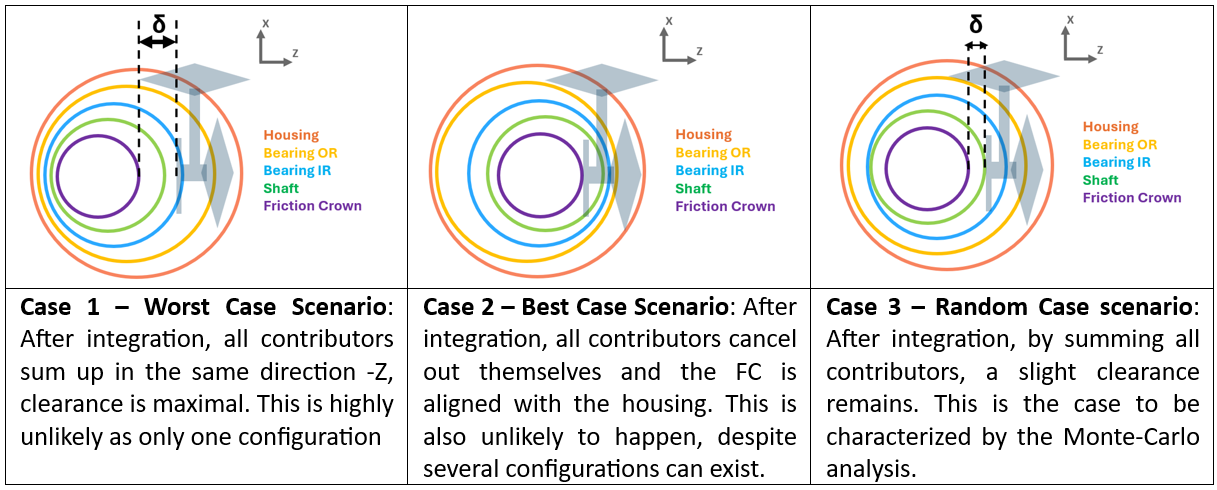}
    \caption{Illustration of different summation scenarii of errors of each contributor.}
    \label{fig:16c}
\end{figure}

The figure~\ref{fig:16c} highlights how the five contributors sum up altogether.

\begin{wrapfigure}[19]{r}{0.5\textwidth}\vspace{-3mm}
  \begin{center}
    \includegraphics[width=0.95\linewidth]{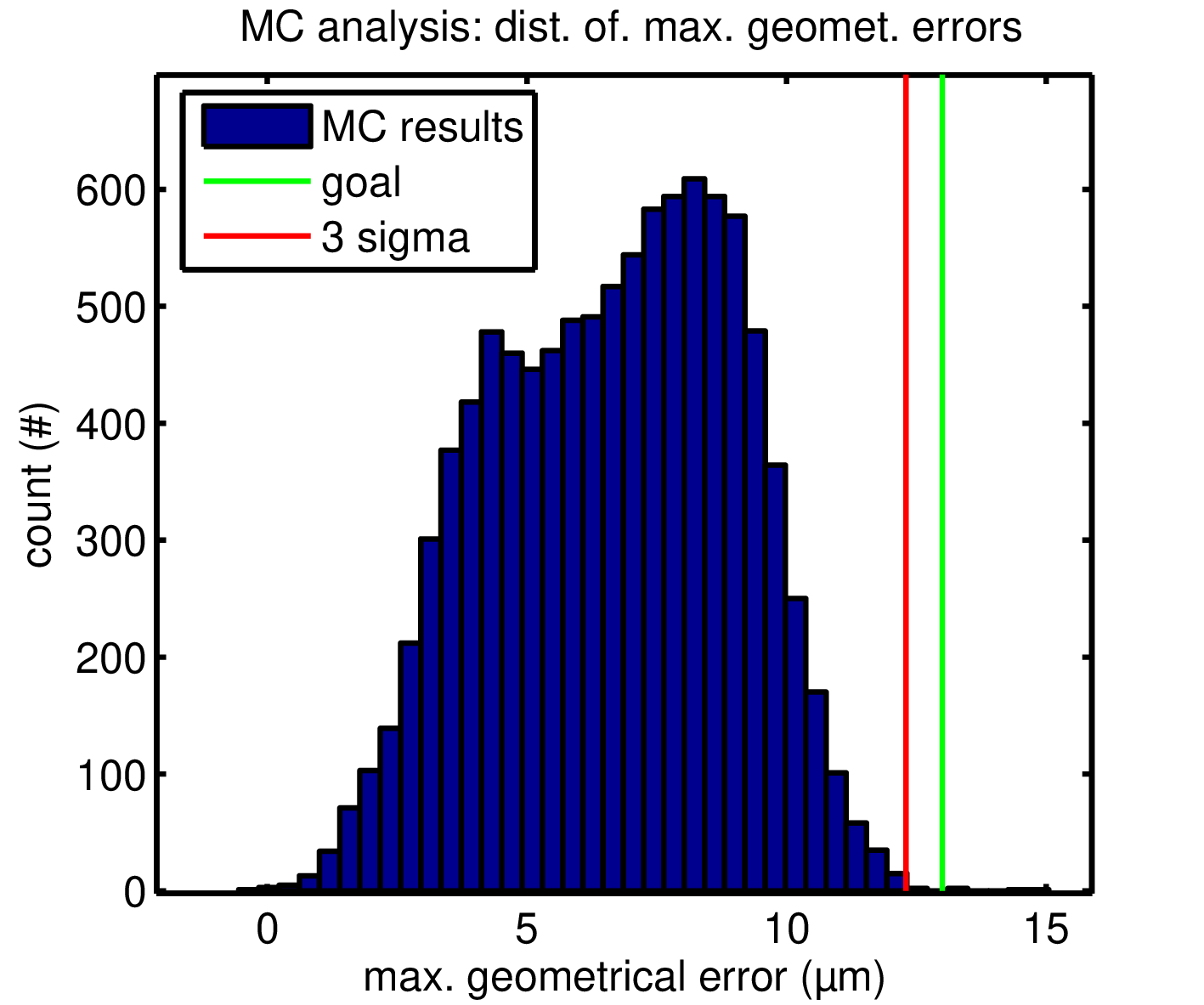}
  \end{center}
  \caption{Results of the MC analysis performed. Details see text.}
   \label{fig:placeholder}
\end{wrapfigure}

As these contributors do not sum linearly because the maximum eccentricity is randomly distributed for the components, the total value depends on the relative angles of components during the integration, which are either random or subject to tolerances. To probe the system response and estimate the likelihood of obtaining a compliant assembly, a Monte Carlo analysis has been performed. Its objectives are to assess the 99th percentile of the total radial run-out and validate the design compliance with the \SI{13}{\micro\meter} geometrical error limit.
The distribution law of the parameters of the Monte-Carlo Analysis and the results are given hereinafter respectively in Tab.~\ref{tab:16} and Fig.\ref{fig:placeholder}.

The results of the Monte-Carlo Analysis show that in 99.8\% of the cases – meaning here the integration of the BAM assembly – the maximum radial run-out is not higher than \SI{12.3}{\micro\meter}, meeting the stringent geometrical error requirement of \SI{13}{\micro\meter} thanks to the design solutions presented, hence allowing the actuators to rotate the shaft in the worst-case conditions of the clamp budget presented above.

\begin{figure}[hbt!]
     \centering
       \begin{subfigure}{0.49\textwidth}
    \includegraphics[width=\textwidth]{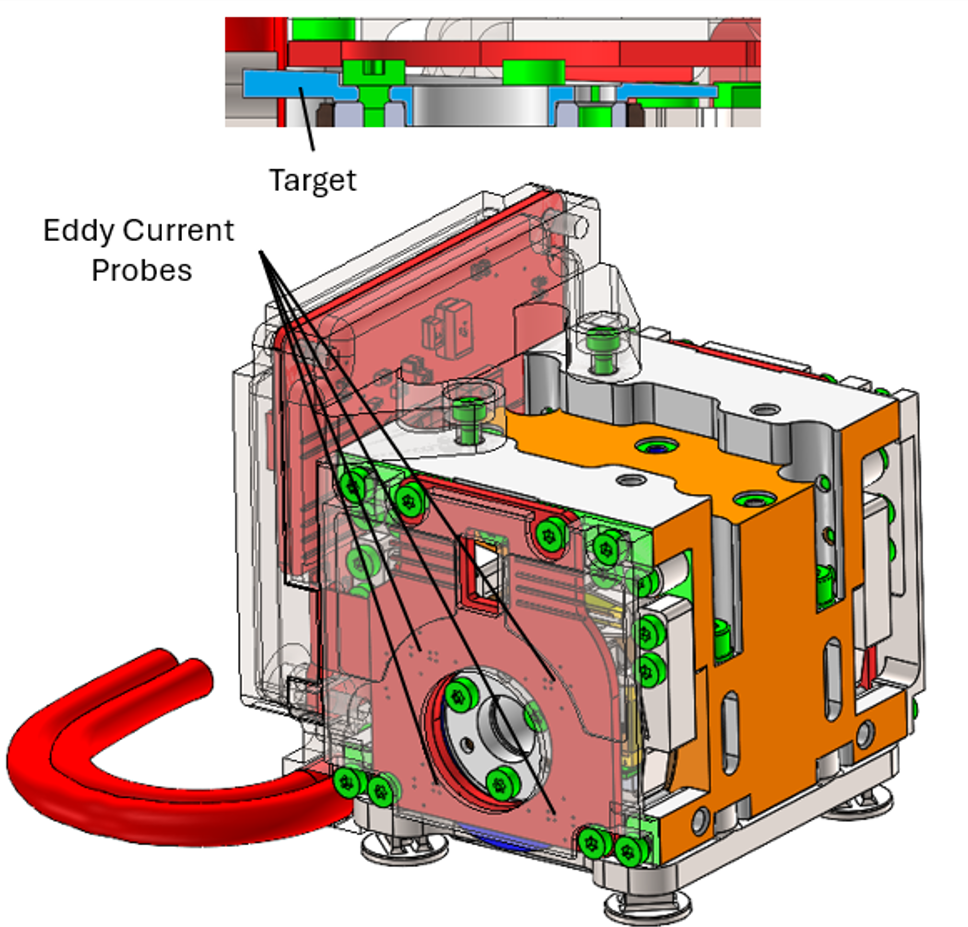}
    \caption{ }
        \label{fig:17a}
    \end{subfigure}
    \begin{subfigure}{0.49\textwidth}
    \includegraphics[width=\textwidth]{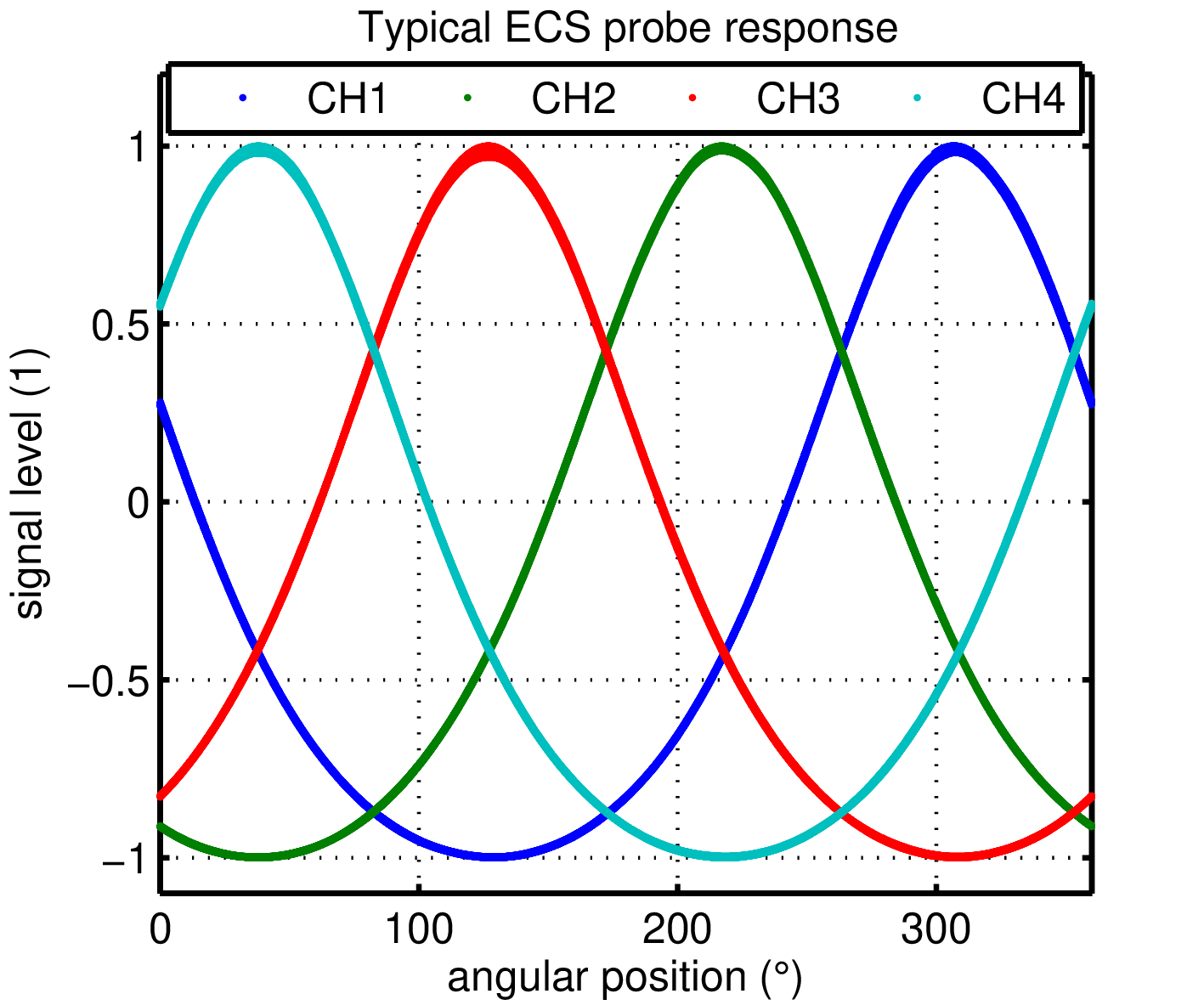}
    \caption{ }
        \label{fig:17b}
        \end{subfigure}
      
        \caption{ECS implementation a) BAM-M EM design b) Typical ECS probe signal variation from the BAM-M simulator, featuring a significant nonlinearity visible in the form of departure from base trigonometric functions.}
        \label{fig:17}
\end{figure}
    The angular positions of the shafts are monitored with Eddy Current Sensors (ECS)), provided by Cedrat Technologies, using a custom layout implemented inside a printed circuit board (Fig\ref{fig:17}a). The printed circuit board is folded onto the BAM-M structure to optimize the volume allocated to the proximity conditioning electronics components. Conditioning the signal as close as possible to the probes successfully negates the error induced by the parasitic inductance, capacitance, and resistance of the harness wires. This considerably improves the design developed during the former technical development activity, where the conditioner was located after dozens of centimeters of wiring.\cite{2}
Each folded panel contains four probes and faces a tilted conductive target rigidly connected to the shaft. Each probe senses the distance to the target that is modulated with the periodicity of the shaft revolution, and a dedicated calibration allows retrieval of the angular position (Fig\ref{fig:17}b). The on-ground calibration of the probe signals to the shaft angular position is typically performed either using a reference angular encoder or an autocollimator, but usage of the matrix detector part of the optical ground support equipment (OGSE) for beam displacement measurements is also viable.

Another challenge presents itself in the form of settling and aging effects, which change the response of the probes, and thus applying the ground calibration is not sufficient to ensure the requested performance levels by itself. 

To compensate as much as possible for the introduction of these errors, two strategies are implemented, negating only the zero and first error orders:
\begin{itemize}
    \item A differential measurement (probes are paired two by two).
    \item A self-calibration procedure, consisting of rotating the shaft over 360° and renormalizing the distances to the target image measured by the probes by detecting minimums, maximums, and computing offsets.
\end{itemize}

The device warm-up time impacts on the calibration parameters still remain to be verified by testing on upcoming engineering models (EM).
The main performances measured on the BAM-M breadboards and simulators, in ambient laboratory conditions, are compiled in the following Tab.\ref{tab:14}.
\begin{table}[hbt!]
\centering
\begin{tabular}{|
>{\columncolor[HTML]{C0C0C0}}l |l|l|}
\hline
\cellcolor[HTML]{3E9BB4}\textbf{Performance} & \cellcolor[HTML]{3E9BB4}\textbf{Value (unit)} & \cellcolor[HTML]{3E9BB4}\textbf{Model} 
\\ \hline
\textbf{Motor avg. holding torque at rest} & 75-80 mNm  & BAM-M Simulator                        
\\ \hline
\textbf{Motor angular speed @T} & \makecell[l]{0.1°/s @ 0.5Hz inch-worm drive \\ 2°/s @ 10Hz inch-worm drive} & BAM-M Simulator
\\ \hline
\textbf{Motor mechanical angular resolution @T}  & \makecell[l]{\textless{} 0.035°\\ \textless{} 0.005° (averaged)} &  BAM-M Simulator                                 
\\ \hline
\textbf{Motor max. voltage / current} & 150 V / 25 mA per piezo & BAM-M Simulator 
\\ \hline
\textbf{Motor RMS power consumption} & \makecell[l]{\textless{} 10 mW per piezo @0.1°/s \\ \textless{} 100 mW per piezo @2°/s} &  BAM-M Simulator
\\ \hline
\textbf{Sensor accuracy} & \textless{} 0.1° & ECS BB
\\ \hline
\textbf{Sensor resolution} & \textless{} 0.01° rms over {[}0, 32{]} Hz bandwidth & ECS BB, BAM SIM
\\ \hline
\textbf{Sensor max. voltage / current} & 4.3 V / 45 mA & BAM-M Simulator
\\ \hline
\textbf{Sensor RMS power consumption} & \textless{} 200 mW & BAM-M Simulator
\\ \hline
\end{tabular}
\caption{Performance measurement in ambient laboratory conditions on BBM.}
\label{tab:14}
\end{table}

\section*{Pre-development results and lessons learnt}
One of the objectives of the pre-development was to instantiate a test setup to characterise and verify the BAM beam alignment capabilities and test the calibration method conceived to be able to accurately acquire a targeted beam position based on an on-ground measurement. The breadboard featured one full BAM with two rotational stages, where each stage could be independently actuated by CTEC piezo actuators and monitored using Eddy Current Sensors (ECS). The stages were driven in an open-loop configuration, so neither absolute stage positioning nor repeatable relative movements and homing were available. This is due to the large variation in step size over one revolution and variations from revolution to revolution. The BAM was mounted on a tip-tilt stage with a laser beam entering the approximate center of the clear aperture and a Hawkeye 64 MP matrix sensor (with autofocus lens and IR filter removed) used for centroiding on the other side further along the propagation direction of the incident laser beam. The readout and centroiding were both performed by a Raspberry Pi5. 

The test campaign consisted of system alignment, calibration, characterisation of each stage, and characterisation of the whole mechanism. 

In the first step, the components of the setup had to be aligned as closely as possible to eliminate any sources of error stemming from imperfect alignment.
This was done by centering the matrix detector using the centroiding function already implemented for measurement of lateral beam displacements introduced by the BAM and then tilting the detector such that the beam is backreflected in itself. Since an ND filter is positioned behind the laser, backreflections are not causing damage to the laser or notable instabilities.
Next, the BAM centering and tip-tilt are aligned by first rotating the stages so that the resulting beam displacement is minimized, and when removing the BAM and recording the position of the beam without presence of the BAM. Introducing the BAM and adjusting tip-tilt such that the beam is not deflected by more than the diameter of the CIA marks the successful angular alignment of the BAM. 

The ECS calibration was performed with a mirror temporarily glued in front of each stage and an autocollimator that recorded the angle data as the stage rotated. This was then compared with the ECS data to generate a calibration file that could be applied to raw ECS data to yield accurate angle measurements. The residual angular error after calibration can be seen below in Figure \ref{fig:18}.

\begin{figure}[hbt!]
     \centering
    \includegraphics[width=0.8\textwidth]{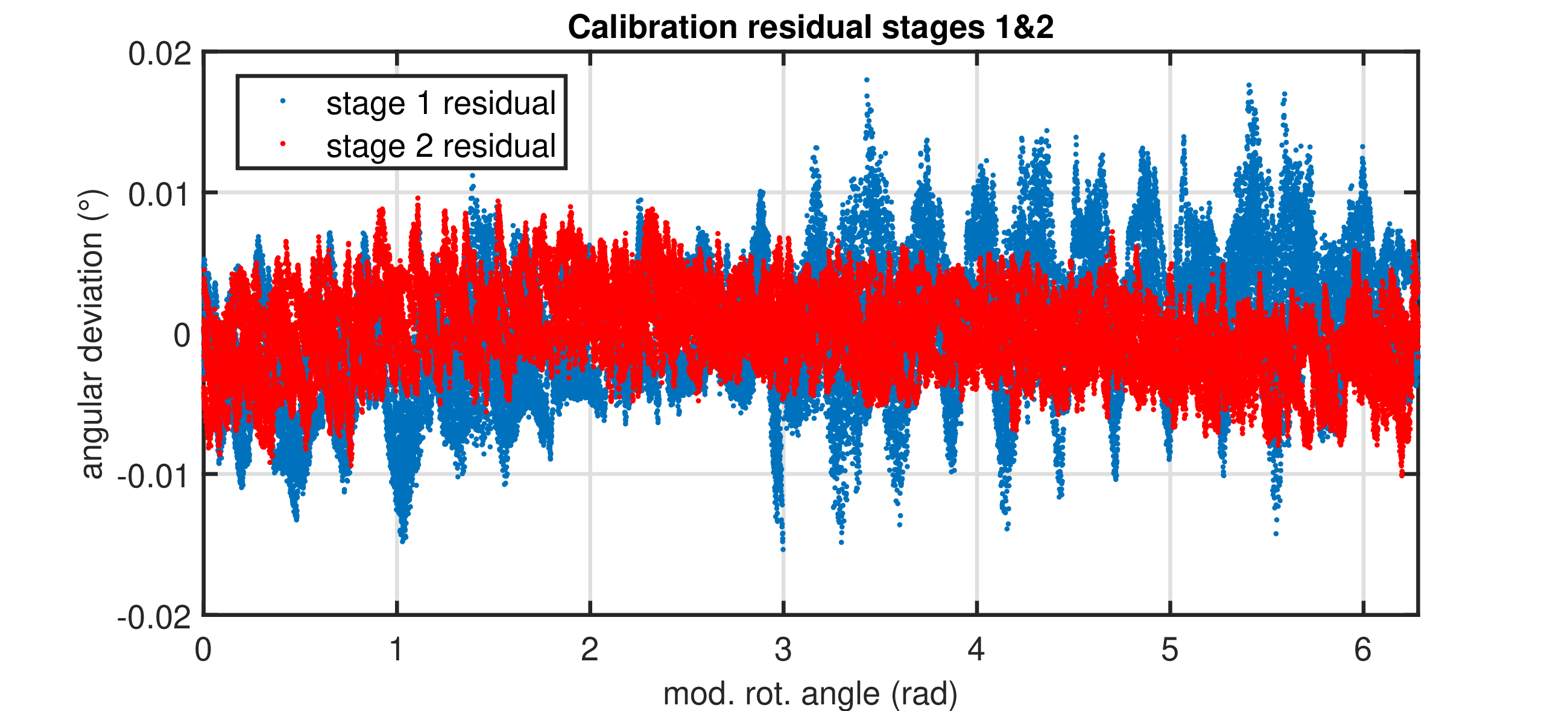}
        \caption{BAM stage angular error after calibration.}
        \label{fig:18}
\end{figure}

After this, each stage was rotated on its own, and centroids were collected at regular intervals. This gave empirical measurements for the shift introduced by the individual stages, as outlined in the calibration section: $r_1 = (55.29\pm 0.77) \si{\micro\meter},\ r_2 = (57.84\pm 0.76) \si{\micro\meter}$.
Then, full rotations of stage 1 were performed, and after that, stage 2 was moved by 90° to collect a data set that encompasses the whole range of the mechanism. This gives a range of $r_{max} = (113.13\pm 1.53)\si{\micro\meter}$.

Finally, if both stages are rotated in a known sequence, the ECS data can be fed into a simulation that calculates the expected centroid position using the model presented earlier (Equations \ref{sim_equ_1} and \ref{sim_equ_2}). Because the absolute position of the individual stages cannot be known with this setup, an offset angle for each stage is fitted using the least-squares fit method to find the best approximate configuration. This can then be compared to the collected centroids, and the error between the two is calculated. This data can be seen in Figure \ref{fig:19}:
\begin{figure}[hbt!]
     \centering
       \begin{subfigure}{0.45\textwidth}
    \includegraphics[width=\textwidth]{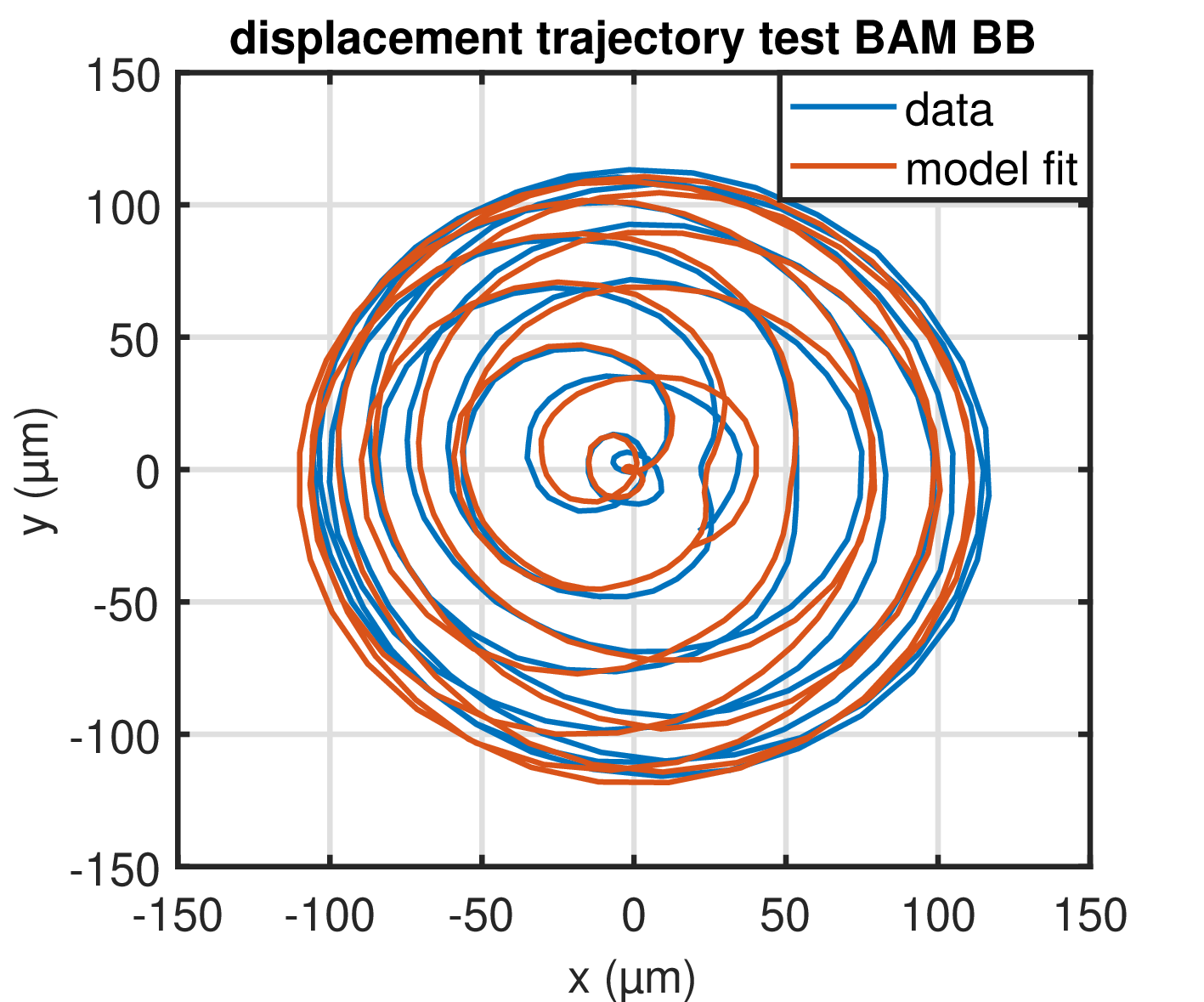}
    \caption{ }
        \label{fig:KBF_sim_a}
    \end{subfigure}
    \begin{subfigure}{0.45\textwidth}
    \includegraphics[width=\textwidth]{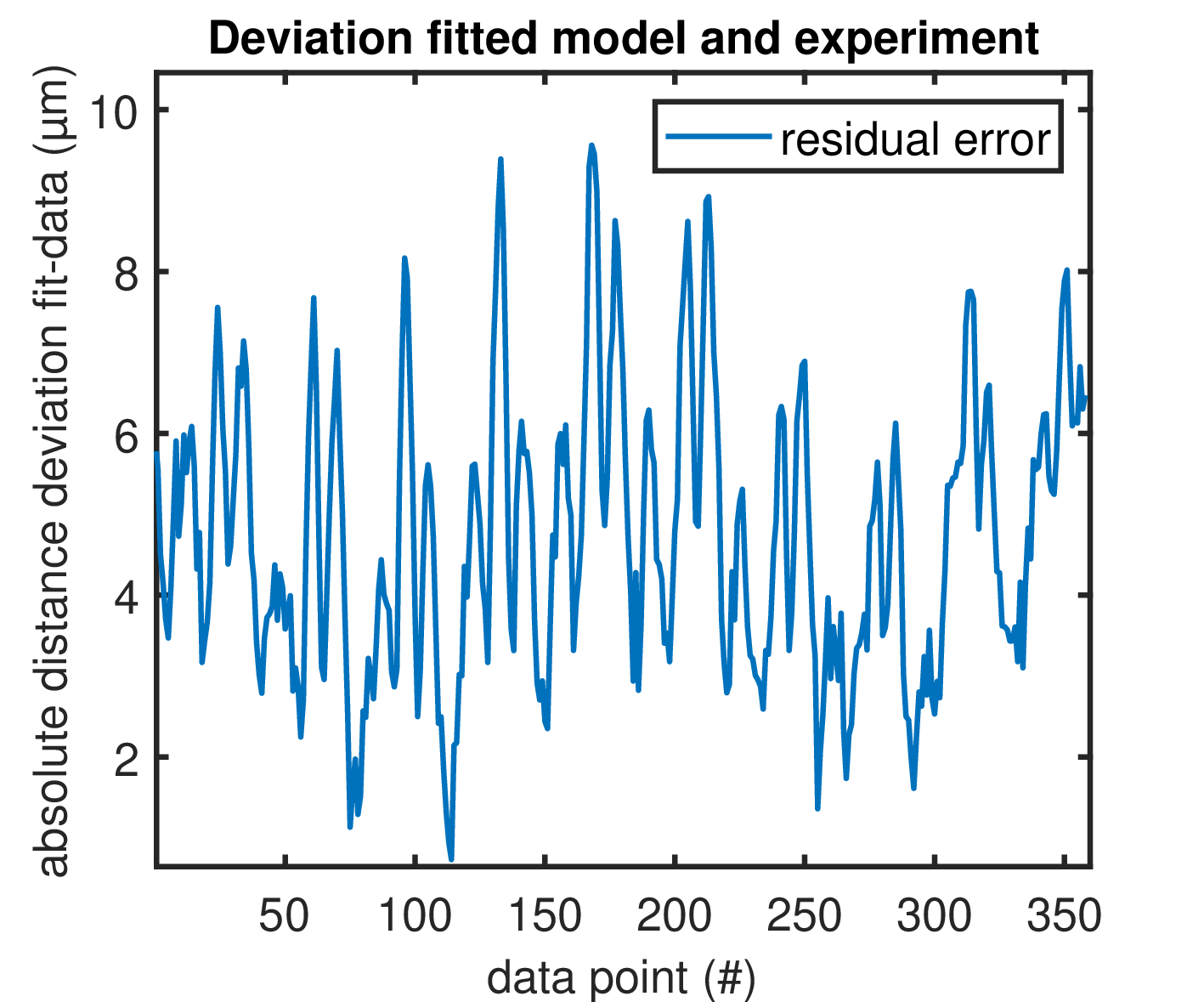}
    \caption{ }
        \label{fig:KBF_sim_b}
        \end{subfigure}
        \caption{a) Simulation output overlaid with measured centroids. b) Absolute error/difference between the two.}
        \label{fig:19}
\end{figure}

The main lessons learned are:
\begin{itemize}
    \item Because the pre-tensioning concept and actuator design were not compatible, it was only possible to use the inertia driving mode of the piezo actuators. In this mode, the movements of the stages were significantly non-linear and non-repeatable. Future designs need to be able to work in walking mode and have a closed-loop control system implemented to be able to accurately move to a described position.
    \item The ECS readouts were highly sensitive to movement of the harness, which meant that any change or adjustment in test setup configuration required a new calibration of the sensors. Proximity electronics will be required to maintain a consistent calibration. In order to achieve the high-quality calibration necessary, the close to full range of the Autocollimator should be used, as this reduces the impact of bearing wobble on the measurements. 
    \item To investigate potential sources of error, cleanliness of the optical plates as well as stray and reflected light entering the Autocollimator were eliminated separately, with measurements taken before and after implementing measures to rule out those effects. For the presented results, the stated effects do not explain the residual periodic non-linearity error present, such that the root cause could not yet be determined. A BAM simulator featuring commercial stages and encoders will be built to rule out that there is a flaw in the calibration (non-linearity of the measurement setup that is compensated in addition to ECS nonlinearities, thus resulting in an overcompensation). 
\end{itemize}

\section*{OGSE design and validation}
The BAM OGSE characterizes the lateral beam displacement introduced by the BAM and thereby provides the final verification of its functional performance and beam displacement accuracy. For this, the OGSE has to measure the lateral position of the beam over a range of greater than \SI{240}{\micro\meter} in any direction, with a single-measurement noise below \SI{100}{\nano\meter} peak-to-valley per axis, resolving the smallest BAM step. The allowable knowledge error, meaning the largest deviation between a measured beam position and the position predicted by the calibration of the BAM, needs to be below \SI{1}{\micro\meter}, see Tab.\ref{tab:5}. As no commercial instrument meets these requirements, a custom OGSE was developed. Its concept, characterization procedure, and the results of the ambient test campaign are briefly detailed here and described in full detail in Ref. \cite{Sander2026Thesis}.
Out of seven candidate technologies, imaging-based centroiding and the 2D optical knife-edge sensor can meet the requirements without an unnecessarily complex setup. After simulations, using components for both, both exceed the noise requirement by more than an order of magnitude, but only in the camera image disturbances such as dust on the detector can be detected and corrected. Centroiding as a measurement method was therefore selected, where the beam is imaged onto a camera, and its position is recovered in every frame by a noise-weighted two-dimensional Gaussian fit.
\begin{figure}[hbt!]
    \centering
    \includegraphics[width=0.9\linewidth]{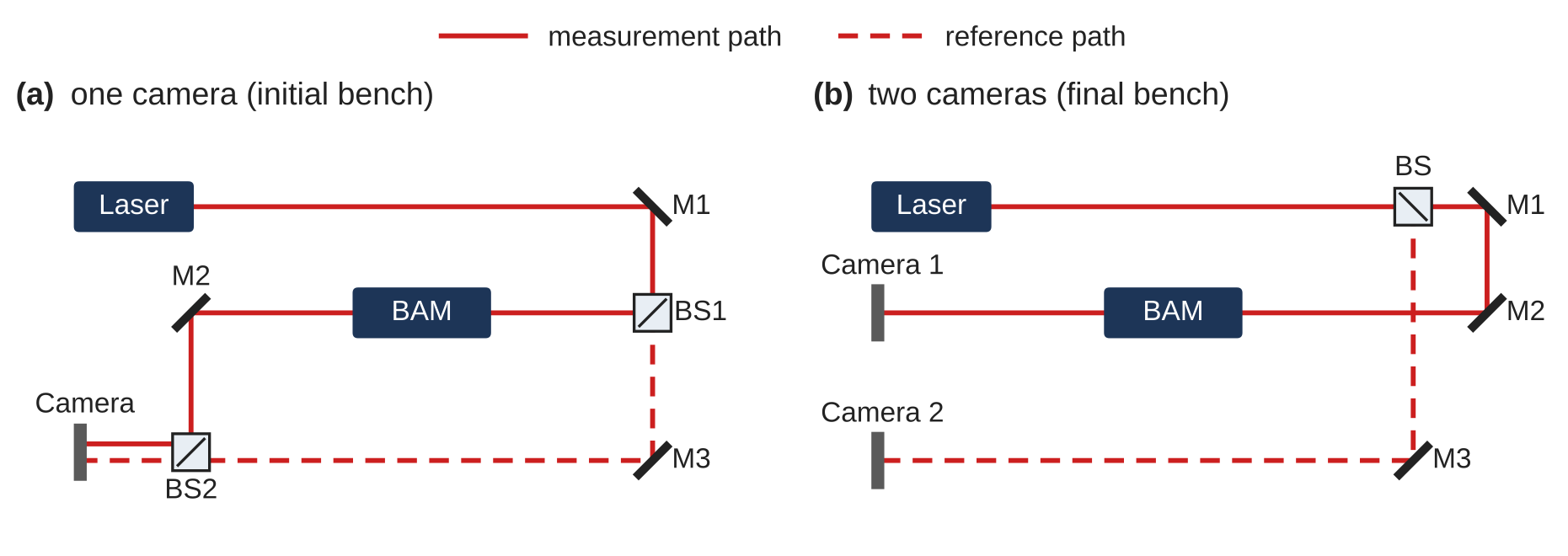}
    \caption{Layouts of the OGSE test bench: (a) the initial configuration with the measurement and reference path recombined onto one camera, and (b) the final configuration with one camera per path. The measurement path passes the BAM, the reference path bypasses it, and both have the same length from the first beam splitter to the camera.}
    \label{fig:20}
\end{figure}
The test bench, shown in \autoref{fig:20}, splits the collimated beam of a fiber-coupled laser diode into a measurement path through the BAM and a reference path, bypassing the BAM, such that disturbances common to both paths are removed by subtracting the two positions frame by frame. The initial configuration recombined both paths onto one camera, but stray light from the measurement path interfered with the reference spot, so each beam is imaged on its own camera. Additionally, the protective glass cover of the cameras was removed by a specialized company, as it formed an etalon, biasing the centroid depending on the beam position. As no BAM hardware was available, a BAM simulator was built from two piezo-driven rotation stages, each carrying a plane-parallel plate of the BAM breadboard model at the nominal tilt of \ang{10} and thickness of \SI{1}{\milli\meter}, yielding a range of roughly \SI{112.5}{\micro\meter} with respect to the location of beam propagation axis of the incident laser beam. 
\begin{figure}[hbt!]
    \centering
    \includegraphics[width=0.9\linewidth]{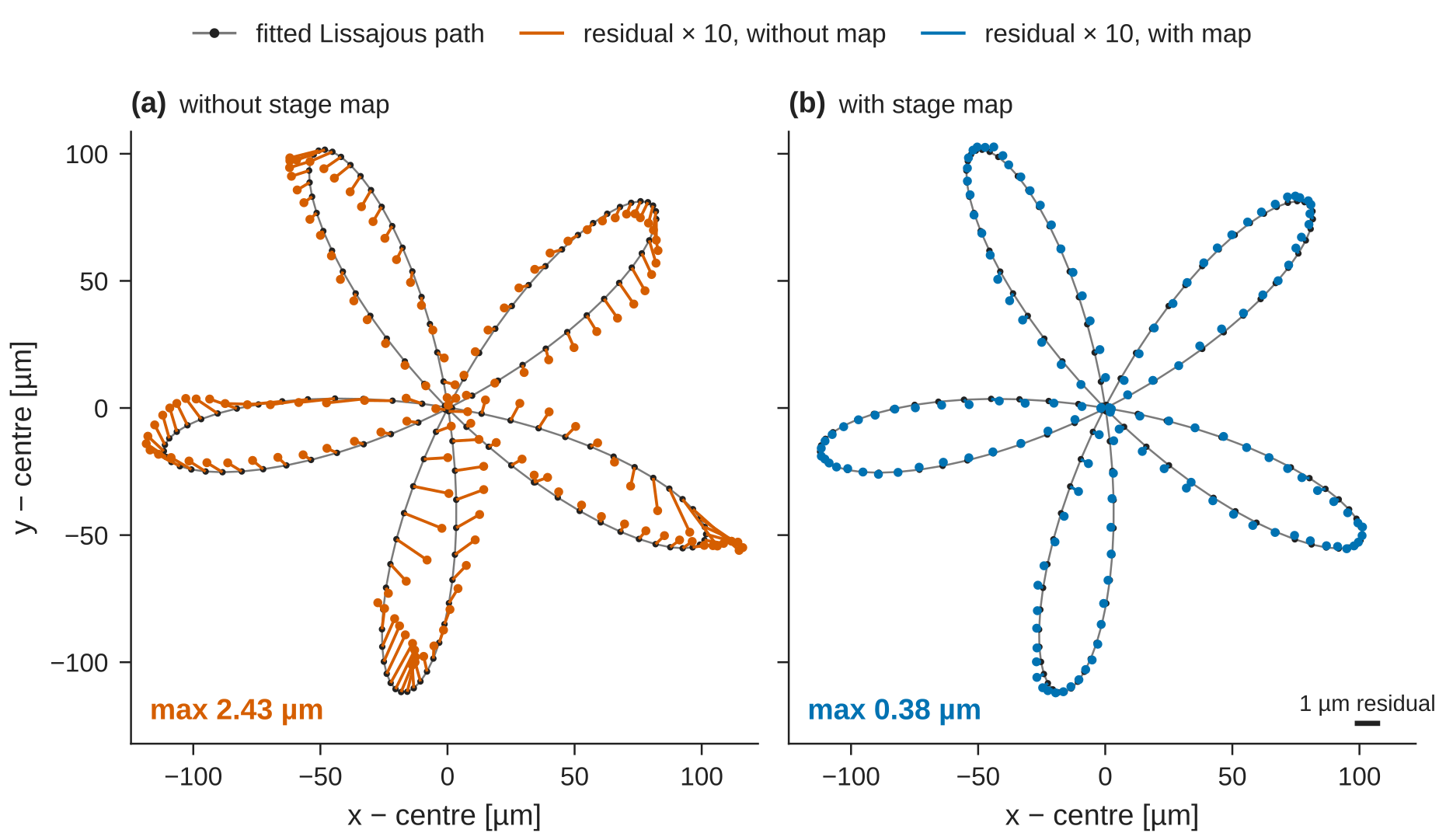}
    \caption{Fitted epicycloid-type curve of a typical characterization scan of the BAM simulator, with the residual between the measured and the fitted beam position at every commanded position magnified ten times, (a) without and (b) with the stage maps.}
    \label{fig:21}
\end{figure}
The characterization recovers the parameters of the beam displacement model of \autoref{sim_equ_1} and \autoref{sim_equ_2} from a scan of the beam position. Written in terms of $r_i\cos\Delta\varphi_i$ and $r_i\sin\Delta\varphi_i$, the model is linear in its six parameters $r_1, r_2, \Delta\varphi_1, \Delta\varphi_2, d_y, d_z$ and is fitted by the linear least-squares method, along with a linear drift of the bench, to a epicycloid-type beam displacement pattern in which two stages rotate at unequal rates. Inverting the planar two-link kinematics model of the mechanism gives the stage angles for any desired beam position in a Cartesian coordinate frame, allowing the OGSE to drive the BAM to commanded positions. The angle-dependent part of $\Delta\varphi$, together with the wobble of the rotation axes, is not captured by the six parameters and dominates the residual of the fit of the available BAM simulator. On the simulator, these stage errors move the beam by up to \SI{2.65}{\micro\meter}. They are measured one stage at a time, turning each stage over three full turns with the other at a fixed position and recording the distance of the beam from the fitted circle. The resulting stage maps are subtracted from every measured position before the fit and inside the inversion.

On the test bench, the OGSE meets all three measurement requirements. The range is verified by test up to \SI{113}{\micro\meter} reach of the simulator and by design beyond it. The single-measurement noise, recorded over 53.5 hours on a static beam, has a median of \SI{13}{\nano\meter} peak-to-valley in both axes and never exceeds 100 nm.
\begin{figure}[hbt!]
    \centering
    \includegraphics[width=0.95\linewidth]{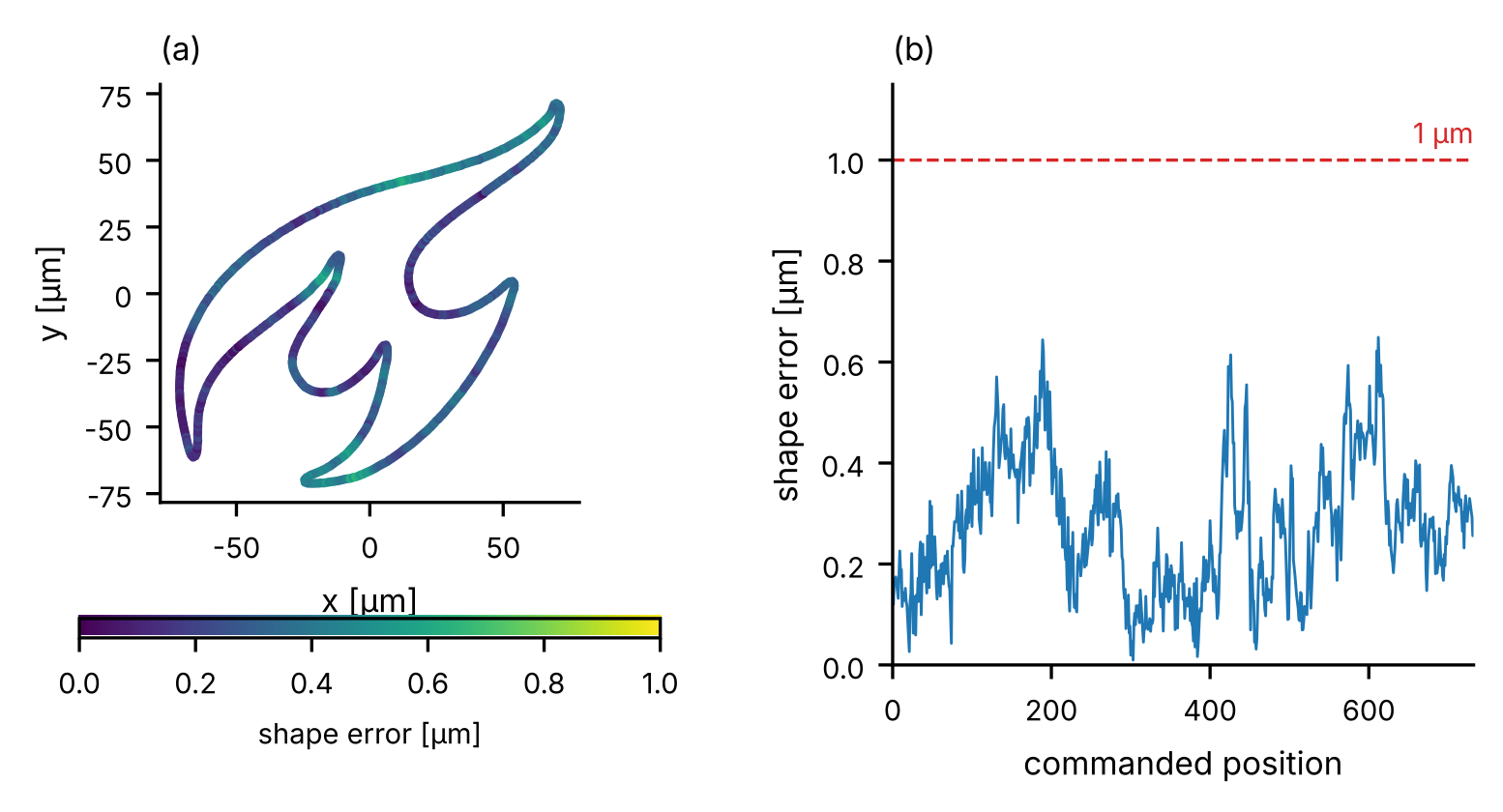}
    \caption{End-to-end test: a flame drawn by the BAM simulator under the command of the OGSE, with the stage maps. (a) The measured beam positions after removing the rigid offset, coloured by their distance to the commanded position, and (b) this shape error along the 732 positions of the drawing against the \SI{1}{\micro\meter} knowledge error.}
    \label{fig:22}
\end{figure}
Over the same time, the beam drifts by \SI{5}{\micro\meter}, mostly due to thermal settling over the first ten hours, which the reference path halves. The knowledge error was verified in 28 characterization scans repeated over 60 hours. Without the stage maps, the 
residual reaches \SI{2.47}{\micro\meter} in the worst run, more than twice the requirement, and repeats from run to run (\autoref{fig:21}a). With the stage maps, the same runs give \SI{0.38}{\micro\meter} typically and \SI{0.61}{\micro\meter} at worst. Finally, as an end-to-end test of the OGSE processing chain, the simulator is commanded along figures, as can be seen in \autoref{fig:22}, where the beam reaches the commanded position within \SI{0.65}{\micro\meter} over 732 positions with the stage maps, against \SI{1.78}{\micro\meter} without them.

The ambient campaign therefore verifies the detection concept and the characterization procedure with margin, on a simulator whose stage errors exceed those expected of the flight mechanism. The measures identified on the bench (the reference path, cameras without cover glass, a common trigger of both cameras and a thermal settling of several hours before a characterization) are carried out for the vacuum-compatible OGSE as well.
\newpage
\section*{Conclusion} 
The analyses performed for the BAM subsystem show that the design satisfies all allocated optical, thermal, and structural performance requirements. Both the pathlength jitter and beam pointing stability remain within their respective error budgets. The dominant contributors to the residual performance limitations were identified as range-sizing tolerances, residual optical wedge errors, and bearing wobble, indicating that manufacturing and assembly precision are key factors in achieving the required performance.

Particular attention was given to beam positioning accuracy and static beam off-pointing, as these parameters were found to be among the most critical aspects of the design. The analyses indicate that the associated requirements can be met, although only with limited margin, highlighting the need for careful control during manufacturing, alignment, and integration.

Thermal assessments show that first-order temperature-dependent effects are the primary source of thermally induced pathlength noise. In contrast, higher-order thermoelastic distortions and nonlinear temperature effects contribute only marginally and do not represent design-driving factors for the current configuration.

The structural verification considered all relevant load cases, including QSL, random vibration environments, and the expected temperature range experienced during launch. Positive margins of safety were obtained for all components and interfaces. Furthermore, the imposed 25 g sine vibration loads are fully enveloped by the more severe 56 g quasi-static load case, demonstrating sufficient structural robustness.

Overall, the combined optical, thermal, and structural analyses confirm that the BAM mechanism group is capable of meeting its functional performance requirements, while maintaining adequate robustness against the anticipated launch and operational thermal environments. No structural damage or performance degradation is expected under the specified mission conditions.

\paragraph*{Data Availability Statement}
Data can be made available upon request if deemed justified; please get in touch with the corresponding author.
\newpage
\bibliography{BIB}

@article{amaro-seoane_laser_2017,
	title = {Laser Interferometer Space Antenna},
	journal = {{arXiv}:1702.00786 [astro-ph]},
	author = {Danzmann, Karsten and {L3 proposal team}},
	urldate = {2021-02-13},
	year = {2017},
	eprinttype = {arxiv},
}

@article{koehlenbeck_study_2023,
	title = {A study on motion reduction for suspended platforms used in gravitational wave detectors},
	
	doi = {10.1038/s41598-023-29418-x},

	journal = {Scientific Reports},
	
	author = {Koehlenbeck, Sina M. and Mow-Lowry, Conor M. and Bergmann, Gerald and Kirchoff, Robin and Koch, Philip and Kühn, Gerrit and Lehmann, Johannes and Oppermann, Patrick and Wöhler, Janis and Wu, David S.},
	
	year = {2023},
	
}

@article{FTR_1998,
	title = {{P}re-{P}hase {A} {R}eport},
    journal = {{LISA} {C}onsortium {Archive}},
	author = {Danzmann, Karsten and {LISA study team}},
	year = {1998},
}

@article{wanner_methods_2012,
	title = {Methods for simulating the readout of lengths and angles in laser interferometers with Gaussian beams},
	doi = {10.1016/j.optcom.2012.07.123},
	journal = {Optics Communications},
	author = {Wanner, Gudrun and Heinzel, Gerhard and Kochkina, Evgenia and Mahrdt, Christoph and Sheard, Benjamin S. and Schuster, Sönke and Danzmann, Karsten},
	urldate = {2021-02-14},
	year = {2012},
	
}

@article{chwalla_design_2016,
	title = {Design and construction of an optical test bed for {LISA} imaging systems and tilt-to-length coupling},
	doi = {10.1088/0264-9381/33/24/245015},
	journal = {Classical and Quantum Gravity},
	author = {Chwalla, M. and Danzmann, K. and Barranco, G. Fernández and Fitzsimons, E. and Gerberding, O. and Heinzel, G. and Killow, C. J. and Lieser, M. and Perreur-Lloyd, M. and Robertson, D. I. and Schuster, S. and Schwarze, T. S. and Tröbs, M. and Ward, H. and Zwetz, M.},
	year = {2016},
}

@misc{ujlt,
	title = {{LISA} {FTR} Report No. {LI}-{RP}-{DS}-009},
	author = {Johann, Ulrich and {LISA study team}},
}

@article{chwalla_optical_2020,
	title = {Optical Suppression of Tilt-to-Length Coupling in the {LISA} Long-Arm Interferometer},
	doi = {10.1103/PhysRevApplied.14.014030},
	journal = {Physical Review Applied},
	author = {Chwalla, M. and Danzmann, Karsten and Dovale Álvarez, Miguel and Esteban Delgado, Juan Jose and Fernández Barranco, Germán and Fitzsimons, E. and Gerberding, Oliver and Heinzel, G. and Killow, C.J. and Lieser, M. and Perreur-Lloyd, Michael and Robertson, David and Rohr, J.M. and Schuster, Sönke and Schwarze, Thomas and Tröbs, Michael and Wanner, Gudrun and Ward, Hywel},
	year={2020},
}

@misc{ewan_fitzsimmons_lisa-ukob-inst-tn-004_nodate,
	title = {{LISA}-{UKOB}-{INST}-{TN}-004},
	author = {Ewan, Fitzsimmons},
}

@article{hasselmann_siderostat_2025,
	title = {Siderostat pointing: validation of an advanced line-of-sight pointing concept beyond {LISA}},
	volume = {42},
	issn = {0264-9381},
	doi = {10.1088/1361-6382/ade046},
	
	number = {12},
	journal = {Classical and Quantum Gravity},
	shortjournal = {Class. Quantum Grav.},
	author = {Hasselmann, Nils Frederik and Kunicka, Beata and Papendorf, Dirk and Kögel, Harald and Johann, Ulrich and Weise, Dennis and Sell, Alexander},
	urldate = {2025-09-26},
	year = {2025},

}

@INPROCEEDINGS{opicalbench,
       author = {{Brzozowski}, William and {Robertson}, David and {Fitzsimons}, Ewan and {Ward}, Henry and {Keogh}, Jennifer and {Taylor}, Alasdair and {Milanova}, Maria and {Perreur-Lloyd}, Michael and {Ali}, Zeshan and {Earle}, Andrew and {Clarkson}, Daniel and {Sharman}, Robyn and {Wells}, Martyn and {Parr-Burman}, Phil},
        title = "{The LISA optical bench: an overview and engineering challenges}",
    booktitle = {Space Telescopes and Instrumentation 2022: Optical, Infrared, and Millimeter Wave},
         year = 2022,
       editor = {{Coyle}, Laura E. and {Matsuura}, Shuji and {Perrin}, Marshall D.},
       series = {Society of Photo-Optical Instrumentation Engineers (SPIE) Conference Series},
       volume = {12180},
        month = aug,
          eid = {121800O},
        pages = {121800O},
          doi = {10.1117/12.2627465},
       adsurl = {https://ui.adsabs.harvard.edu/abs/2022SPIE12180E..0OB}
}

@phdthesis{hasselmann_validation_2025,
    author = {Hasselmann, Nils Frederik},
    title = { {V}alidation of novel pointing concepts for {LISA}},
    doi = {10.15488/18641},
    school = {{G}ottfried {W}ilhelm {L}eibniz {U}niversity},
    year = {2025} 
}

@article{Lu:96,
author = {Shih-Yau Lu and Russell A. Chipman},
journal = {J. Opt. Soc. Am. A},
number = {5},
pages = {1106--1113},
publisher = {Optica Publishing Group},
title = {Interpretation of Mueller matrices based on polar decomposition},
volume = {13},
month = {May},
year = {1996},
doi = {10.1364/JOSAA.13.001106},
}

@inproceedings{1,
	title = "Inertial \& Inchworm piezoelectric motors: Design and Motorization selection key aspects",
	booktitle = "ACTUATOR 2024",
	author = "Bencheikh, Nabil and Bourgeot, Nicolas and Pages, Alexandre and Aigouy, Gerald and Rebufa, Jocelyn and Betsch, Etienne and Claeyssen, Frank",
	isbn = "978-3-8007-6391-7",
	volume = "110",
	pages = "4",
	publisher = "VDE VERLAG GMBH; ",
	year = "2024",
}

@INPROCEEDINGS{2,
  author={REBUFA, Jocelyn and GAUTHIER, Jolan and BOURGEOT, Nicolas and GIERCZAK, Alexis and COTE, Clement and STADLER, Olivia and BARILLOT, Francois},
  booktitle={ACTUATOR 2026; ACTUATOR 2026}, 
  title={High-resolution Rotating Piezo Motors for LISA Laser Interferometer Space Antenna}, 
  year={2026},
  volume={},
  number={},
  pages={67-72},

  }

@article{Hasselmann_2025,
doi = {10.1088/1748-0221/20/06/P06037},
year = {2025},
month = {jun},
publisher = {IOP Publishing},
volume = {20},
number = {06},
pages = {P06037},
author = {Hasselmann, Nils Frederik and Nicloux, Maxime and Sell, Alexander},
title = {Elimination of periodic nonlinearities of actuators with internal periodic processes},
journal = {Journal of Instrumentation},
}

@mastersthesis{Sander2026Thesis,
  author = {Sander, Tim},
  title  = {A lateral sub-micron beam displacement measurement setup for functional validation and calibration of the LISA BAM},
  school = {Delft University of Technology},
  type   = {Master's thesis},
  year   = {2026},
  note   = {in preparation}
}

@article{hasselmann_infield_2026,
	title = {{I}n-{F}ield {P}ointing: validation of an advanced line-of-sight pointing concept beyond {LISA}},
	volume = {under review},
	journal = {Classical and Quantum Gravity},
	shortjournal = {Class. Quantum Grav.},
	author = {Hasselmann, Nils Frederik and Johann, Ulrich and Weise, Dennis and Sell, Alexander},
	urldate = {2025-09-26},
	year = {2026},

}

@article{Qiu_2025,
doi = {10.1088/1361-6382/adbed2},
year = {2025},
month = {mar},
publisher = {IOP Publishing},
volume = {42},
number = {7},
pages = {075009},
author = {Qiu, Peng and Lin, Xiang and Liang, Yurong and Yan, Hao and Miao, Haixing and Zhou, Zebing},
title = {Experiment demonstration of tilt-to-length coupling suppression by beam-alignment-mechanism},
journal = {Classical and Quantum Gravity}
}
\newpage
\section*{Supplementary material}
\subsection*{Straylight model parameters}
The CAD model is imported to FRED for straylight and ghost analysis. Optical plate thickness and diameter are as in the optical model. Optical coating performance assumed to be polarization-independent, but the worst-case value is used at the beginning of life.   
\begin{table}[hbt!]
\centering
\begin{tabular}{|l|ll|l|}
\hline
\rowcolor[HTML]{D9D9D9} 
{\color[HTML]{222222} \textbf{Photodiode distance to exit aperture}} & \multicolumn{1}{l|}{\cellcolor[HTML]{D9D9D9}{\color[HTML]{222222} \textbf{300-500}}} & mm   & Test cases: 1: 300 mm, 2: 500 mm \\ \hline
\textbf{Photodiode diameter}                                         & \multicolumn{1}{l|}{2.252}                                                           & mm   & To neglect the beam compression  \\ \hline
\rowcolor[HTML]{D9D9D9} 
\textbf{Source Tx \& Rx radius}                                      & \multicolumn{1}{l|}{\cellcolor[HTML]{D9D9D9}1.125}                                   & mm   &                                  \\ \hline
\rowcolor[HTML]{FFFFFF} 
\textbf{Source Tx \& Rx emitting surface shape}                      & \multicolumn{2}{l|}{\cellcolor[HTML]{FFFFFF}circle}                                         &                                  \\ \hline
\rowcolor[HTML]{D9D9D9} 
\textbf{Source Tx power}                                             & \multicolumn{1}{l|}{\cellcolor[HTML]{D9D9D9}2.5}                                     & W    &                                  \\ \hline
\rowcolor[HTML]{FFFFFF} 
\textbf{Source Rx power}                                             & \multicolumn{1}{l|}{\cellcolor[HTML]{FFFFFF}5.00E-11}                                & W    &                                  \\ \hline
\rowcolor[HTML]{D9D9D9} 
\textbf{Wavelength Tx \& Rx}                                         & \multicolumn{1}{l|}{\cellcolor[HTML]{D9D9D9}1.064}                                   & µm   &                                  \\ \hline
\textbf{Roughness RMS}                                               & \multicolumn{1}{l|}{0.5}                                                             & nm   &                                  \\ \hline
\rowcolor[HTML]{D9D9D9} 
\textbf{Roughness correlation length}                                & \multicolumn{1}{l|}{\cellcolor[HTML]{D9D9D9}10}                                      & µm   &                                  \\ \hline
\textbf{Roughness Harvey $b_0$ parameter}                               & \multicolumn{1}{l|}{2.45E-04}                                                        & 1/sr & = max BSDF for 0°                \\ \hline
\rowcolor[HTML]{D9D9D9} 
\textbf{TIS roughness}                                               & \multicolumn{1}{l|}{\cellcolor[HTML]{D9D9D9}1.80E-06}                                &      & for 0° incidence                 \\ \hline
\textbf{Contamination PAC}                                           & \multicolumn{1}{l|}{100}                                                             & ppm  &                                  \\ \hline
\rowcolor[HTML]{D9D9D9} 
\textbf{Contamination Mie slope}                                     & \multicolumn{1}{l|}{\cellcolor[HTML]{D9D9D9}0.926}                                   &      & cleaned surfaces                 \\ \hline
\textbf{TIS contamination}                                           & \multicolumn{1}{l|}{2.07E-04}                                                        &      & for 0° incidence                 \\ \hline
\rowcolor[HTML]{D9D9D9} 
\textbf{Plate's refractive index}                                    & \multicolumn{1}{l|}{\cellcolor[HTML]{D9D9D9}1.44963}                                 &      &                                  \\ \hline
\rowcolor[HTML]{FFFFFF} 
\textbf{Plate's coating's reflectivity}                              & \multicolumn{1}{l|}{\cellcolor[HTML]{FFFFFF}0.001}                                   &      & = 0.1\%                          \\ \hline
\rowcolor[HTML]{D9D9D9} 
\textbf{Black paint's reflectivity}                                  & \multicolumn{1}{l|}{\cellcolor[HTML]{D9D9D9}0.2}                                     &      & = 20\%                           \\ \hline
\textbf{Black paint’s scattering model}                              & \multicolumn{2}{l|}{Flat Black Paint}                                                       &                            \\ \hline
\end{tabular}
\caption{FRED model parameters used in analysis of the LISA BAM straylight and ghost performances.}
\label{tab:15}
\end{table}
\newpage

\subsection*{Material properties for structural-thermal analysis}
Below, the relevant parameters assigned to the materials for structural and thermal analysis are detailed. Emissivities are provided in the main text body as well as contact conductances.

\begin{table}[hbt!]
\centering
\begin{tabular}{|l|l|l|lll|}
\hline
\rowcolor[HTML]{3E9BB4} 
{\color[HTML]{222222} \textbf{Boundary cond. type}}                        & {\color[HTML]{222222} \textbf{Quantity affected}} & {\color[HTML]{222222} \textbf{Offset (Unit)}} & \multicolumn{1}{l|}{\cellcolor[HTML]{3E9BB4}{\color[HTML]{222222} \textbf{Amplitude (Unit)}}} & \multicolumn{1}{l|}{\cellcolor[HTML]{3E9BB4}{\color[HTML]{222222} \textbf{Waveform}}} & {\color[HTML]{222222} \textbf{Frequency}} \\ \hline
\rowcolor[HTML]{FFFFFF} 
\cellcolor[HTML]{D9D9D9}{\color[HTML]{222222} \textbf{Ambient radiation bath}} & {\color[HTML]{222222} Temperature}                & {\color[HTML]{222222} 20°C}                   & \multicolumn{1}{l|}{\cellcolor[HTML]{FFFFFF}{\color[HTML]{222222} 1K}}                        & \multicolumn{1}{l|}{\cellcolor[HTML]{FFFFFF}{\color[HTML]{222222} sine}}              & {\color[HTML]{222222} 0.1mHz}             \\ \hline
\rowcolor[HTML]{FFFFFF} 
\cellcolor[HTML]{D9D9D9}{\color[HTML]{222222} \textbf{Glue pads to OB}}        & {\color[HTML]{222222} Heat Flow}                  & {\color[HTML]{222222} 0W}                     & \multicolumn{1}{l|}{\cellcolor[HTML]{FFFFFF}{\color[HTML]{222222} 0.036W}}                    & \multicolumn{1}{l|}{\cellcolor[HTML]{FFFFFF}{\color[HTML]{222222} sine}}              & {\color[HTML]{222222} 0.1mHz}             \\ \hline
\rowcolor[HTML]{FFFFFF} 
\cellcolor[HTML]{D9D9D9}{\color[HTML]{222222} \textbf{Laser power}}            & {\color[HTML]{222222} Power}                      & {\color[HTML]{222222} 2.5W}                   & \multicolumn{1}{l|}{\cellcolor[HTML]{FFFFFF}{\color[HTML]{222222} 250µW}}                     & \multicolumn{1}{l|}{\cellcolor[HTML]{FFFFFF}{\color[HTML]{222222} sine}}              & {\color[HTML]{222222} 0.1mHz}             \\ \hline
\rowcolor[HTML]{FFFFFF} 
\cellcolor[HTML]{D9D9D9}{\color[HTML]{222222} \textbf{Prox. FEE power}}        & {\color[HTML]{222222} Power}                      & {\color[HTML]{222222} 0.2W}                   & \multicolumn{3}{l|}{\cellcolor[HTML]{FFFFFF}{\color[HTML]{222222} constant}}                                                                                                                                                      \\ \hline
\rowcolor[HTML]{FFFFFF} 
\cellcolor[HTML]{D9D9D9}{\color[HTML]{222222} \textbf{Piezo actuator power}}   & {\color[HTML]{222222} Power}                      & {\color[HTML]{222222} 0.3W}                   & \multicolumn{3}{l|}{\cellcolor[HTML]{FFFFFF}{\color[HTML]{222222} constant}}                                                                                                                                                      \\ \hline
\end{tabular}
\end{table}

\begin{table}[hbt!]
\centering
\begin{tabular}{|
>{\columncolor[HTML]{D9D9D9}}l |
>{\columncolor[HTML]{FFFFFF}}c |
>{\columncolor[HTML]{FFFFFF}}c |}
\hline
\cellcolor[HTML]{3E9BB4}{\color[HTML]{000000} \textbf{Material}} & \cellcolor[HTML]{3E9BB4}{\color[HTML]{000000} \textbf{\begin{tabular}[c]{@{}c@{}}Conductivity\\ {(}\si{\watt\per(\meter\kelvin)}{)}\end{tabular}}} & \cellcolor[HTML]{3E9BB4}{\color[HTML]{000000} \textbf{\begin{tabular}[c]{@{}c@{}}Specific Heat\\ {(}\si{\joule\per(\kilo\gram\kelvin)}{)}\end{tabular}}} \\ \hline
\textbf{1.4301}                                                  & 14.9                                                                                                                         & 471                                                                                                                            \\ \hline
\textbf{1.4944.6}                                                & 15                                                                                                                           & 494.7                                                                                                                          \\ \hline
\textbf{3.7165}                                                  & 7                                                                                                                            & 514.2                                                                                                                          \\ \hline
\textbf{Alacrite 554}                                            & 14                                                                                                                           & 420                                                                                                                            \\ \hline
\textbf{Kapton}                                                  & 0.12                                                                                                                         & 1420                                                                                                                           \\ \hline
\textbf{RSA-6061 T6}                                             & 170                                                                                                                          & 896                                                                                                                            \\ \hline
\textbf{Si3N4}                                                   & 30                                                                                                                           & 32.97                                                                                                                          \\ \hline
\textbf{Suprasil 311}                                            & 1.38                                                                                                                         & 720                                                                                                                           \\ \hline
\textbf{Fluorosint 207 PTFE}                                     & 0.3                                                                                                                          & 1000                                                                                                                           \\ \hline
\textbf{Ketron 1000 PEEK AE}                                     & 0.25                                                                                                                         & 1300                                                                                                                           \\ \hline
\end{tabular}
\caption{Material parameters used in thermal analysis. Emissivities are stated in the main text body.}

\end{table}

\begin{table}[hbt!]
\centering
\begin{tabular}{|
>{\columncolor[HTML]{D9D9D9}}l |
>{\columncolor[HTML]{FFFFFF}}r |
>{\columncolor[HTML]{FFFFFF}}r |
>{\columncolor[HTML]{FFFFFF}}r |
>{\columncolor[HTML]{FFFFFF}}r |
>{\columncolor[HTML]{FFFFFF}}r |
>{\columncolor[HTML]{FFFFFF}}r |}
\hline
\cellcolor[HTML]{3E9BB4}{\color[HTML]{000000} \textbf{Material}} & \multicolumn{1}{c|}{\cellcolor[HTML]{3E9BB4}{\color[HTML]{000000} \textbf{E {(}GPa{)}}}} & \multicolumn{1}{c|}{\cellcolor[HTML]{3E9BB4}{\color[HTML]{000000} \textbf{v {(}1{)}}}} & \multicolumn{1}{c|}{\cellcolor[HTML]{3E9BB4}{\color[HTML]{000000} \textbf{\begin{tabular}[c]{@{}c@{}}Density\\ {(}kg/m³{)}\end{tabular}}}} & \multicolumn{1}{c|}{\cellcolor[HTML]{3E9BB4}{\color[HTML]{000000} \textbf{CTE {(}ppm/K{)}}}} & \multicolumn{1}{c|}{\cellcolor[HTML]{3E9BB4}{\color[HTML]{000000} \textbf{Yield strength {(}MPa{)}}}} & \multicolumn{1}{c|}{\cellcolor[HTML]{3E9BB4}{\color[HTML]{000000} \textbf{Ult. strength {(}MPa{)}}}} \\ \hline
{\color[HTML]{222222} \textbf{1.4301}}                           & {\color[HTML]{222222} 195}                                                               & {\color[HTML]{222222} 0.27}                                                            & {\color[HTML]{222222} 7954}                                                                                                                & {\color[HTML]{222222} 15.5}                                                                  & {\color[HTML]{222222} 252.1}                                                                          & {\color[HTML]{222222} 562.3}                                                                             \\ \hline
{\color[HTML]{222222} \textbf{1.4944.6}}                         & {\color[HTML]{222222} 201}                                                               & {\color[HTML]{222222} 0.31}                                                            & {\color[HTML]{222222} 7950}                                                                                                                & {\color[HTML]{222222} 12.9}                                                                  & {\color[HTML]{222222} 950}                                                                            & {\color[HTML]{222222} 1100}                                                                              \\ \hline
{\color[HTML]{222222} \textbf{3.7165}}                           & {\color[HTML]{222222} 113.9}                                                             & {\color[HTML]{222222} 0.34}                                                            & {\color[HTML]{222222} 4429}                                                                                                                & {\color[HTML]{222222} 8.6}                                                                   & {\color[HTML]{222222} 845.7}                                                                          & {\color[HTML]{222222} 918}                                                                               \\ \hline
{\color[HTML]{222222} \textbf{Alacrite 554}}                     & {\color[HTML]{222222} 220}                                                               & {\color[HTML]{222222} 0.30}                                                            & {\color[HTML]{222222} 8400}                                                                                                                & {\color[HTML]{222222} 13.0}                                                                  & {\color[HTML]{222222} 1100}                                                                           & {\color[HTML]{222222} 1500}                                                                              \\ \hline
{\color[HTML]{222222} \textbf{Kapton}}                           & {\color[HTML]{222222} 2.49}                                                              & {\color[HTML]{222222} 0.40}                                                            & {\color[HTML]{222222} 1379}                                                                                                                & {\color[HTML]{222222} 48.5}                                                                  & {\color[HTML]{222222} 87.88}                                                                          & {\color[HTML]{222222} 92.43}                                                                             \\ \hline
{\color[HTML]{222222} \textbf{RSA-6061 T6}}                      & {\color[HTML]{222222} 69}                                                                & {\color[HTML]{222222} 0.33}                                                            & {\color[HTML]{222222} 2700}                                                                                                                & {\color[HTML]{222222} 23.0}                                                                  & {\color[HTML]{222222} 275}                                                                            & {\color[HTML]{222222} 310}                                                                               \\ \hline
{\color[HTML]{222222} \textbf{Si3N4}}                            & {\color[HTML]{222222} 313.5}                                                             & {\color[HTML]{222222} 0.25}                                                            & {\color[HTML]{222222} 3195}                                                                                                                & {\color[HTML]{222222} 3.9}                                                                   & {\color[HTML]{222222} 500}                                                                            & {\color[HTML]{222222} 500}                                                                               \\ \hline
{\color[HTML]{222222} \textbf{Suprasil 311}}                     & {\color[HTML]{222222} 71.69}                                                             & {\color[HTML]{222222} 0.15}                                                            & {\color[HTML]{222222} 2195}                                                                                                                & {\color[HTML]{222222} 0.0}                                                                   & {\color[HTML]{222222} 15.98}                                                                          & {\color[HTML]{222222} 15.98}                                                                             \\ \hline
{\color[HTML]{222222} \textbf{Fluorosint 207}}              & {\color[HTML]{222222} 1.45}                                                              & {\color[HTML]{222222} 0.46}                                                            & {\color[HTML]{222222} 2300}                                                                                                                & {\color[HTML]{222222} 85.0}                                                                  & {\color[HTML]{222222} 31}                                                                             & {\color[HTML]{222222} 41}                                                                                \\ \hline
{\color[HTML]{222222} \textbf{Ketron 1000}}              & {\color[HTML]{222222} 4.30}                                                              & {\color[HTML]{222222} 0.41}                                                            & {\color[HTML]{222222} 1310}                                                                                                                & {\color[HTML]{222222} 55.0}                                                                  & {\color[HTML]{222222} 115}                                                                            & {\color[HTML]{222222} 170}                                                                               \\ \hline
\end{tabular}
\caption{Structural model material parameters assigned.}
\end{table}
\newpage
\subsection*{Random load levels after primary notching}\label{ntoch}
The random accelerations applied to limit loads to the quasi-static limit are detailed below for each of the three axis excited.
\begin{table}[hbt!]
\centering
\begin{tabular}{ccccccc}
\cline{1-2} \cline{5-5} \cline{7-7}
\rowcolor[HTML]{3E9BB4} 
\multicolumn{2}{|c|}{\cellcolor[HTML]{3E9BB4}{\color[HTML]{343434} \textbf{Random-X (notched)}}}                                                                                 & \multicolumn{1}{l}{\cellcolor[HTML]{FFFFFF}{\color[HTML]{343434} }} & \multicolumn{1}{l|}{\cellcolor[HTML]{FFFFFF}{\color[HTML]{343434} }} & \multicolumn{1}{c|}{\cellcolor[HTML]{3E9BB4}{\color[HTML]{343434} \textbf{Slope}}} & \multicolumn{1}{l|}{\cellcolor[HTML]{FFFFFF}{\color[HTML]{343434} }} & \multicolumn{1}{c|}{\cellcolor[HTML]{3E9BB4}{\color[HTML]{343434} \textbf{Acceleration}}} \\ \hline
\rowcolor[HTML]{FFFFFF} 
\multicolumn{1}{|c|}{\cellcolor[HTML]{D9D9D9}\textbf{frequency (Hz)}}                                 & \multicolumn{1}{c|}{\cellcolor[HTML]{FFFFFF}\textbf{PSD $(\si{\g^2\per\hertz})$}}             & \multicolumn{1}{c|}{\cellcolor[HTML]{FFFFFF}\textbf{dB}}            & \multicolumn{1}{c|}{\cellcolor[HTML]{FFFFFF}\textbf{OCT}}            & \multicolumn{1}{c|}{\cellcolor[HTML]{FFFFFF}\textbf{dB/OCT}}                       & \multicolumn{1}{c|}{\cellcolor[HTML]{FFFFFF}\textbf{AREA}}           & \multicolumn{1}{c|}{\cellcolor[HTML]{FFFFFF}\textbf{$\si{\g}_{RMS}$}}                                \\ \hline
\rowcolor[HTML]{FFFFFF} 
\multicolumn{1}{|c|}{\cellcolor[HTML]{D9D9D9}\textbf{20}}                                        & \multicolumn{1}{c|}{\cellcolor[HTML]{FFFFFF}0.0282}                           & \multicolumn{1}{c|}{\cellcolor[HTML]{FFFFFF}*}                      & \multicolumn{1}{c|}{\cellcolor[HTML]{FFFFFF}*}                       & \multicolumn{1}{c|}{\cellcolor[HTML]{FFFFFF}*}                                     & \multicolumn{1}{c|}{\cellcolor[HTML]{FFFFFF}*}                       & \multicolumn{1}{c|}{\cellcolor[HTML]{FFFFFF}*}                                            \\ \hline
\rowcolor[HTML]{FFFFFF} 
\multicolumn{1}{|c|}{\cellcolor[HTML]{D9D9D9}\textbf{100}}                                       & \multicolumn{1}{c|}{\cellcolor[HTML]{FFFFFF}0.1400}                           & \multicolumn{1}{c|}{\cellcolor[HTML]{FFFFFF}6.96}                   & \multicolumn{1}{c|}{\cellcolor[HTML]{FFFFFF}2.32}                    & \multicolumn{1}{c|}{\cellcolor[HTML]{FFFFFF}3.00}                                  & \multicolumn{1}{c|}{\cellcolor[HTML]{FFFFFF}6.73}                    & \multicolumn{1}{c|}{\cellcolor[HTML]{FFFFFF}2.59}                                         \\ \hline
\rowcolor[HTML]{FFFFFF} 
\multicolumn{1}{|c|}{\cellcolor[HTML]{D9D9D9}\textbf{500}}                                       & \multicolumn{1}{c|}{\cellcolor[HTML]{FFFFFF}0.1400}                           & \multicolumn{1}{c|}{\cellcolor[HTML]{FFFFFF}0.00}                   & \multicolumn{1}{c|}{\cellcolor[HTML]{FFFFFF}2.32}                    & \multicolumn{1}{c|}{\cellcolor[HTML]{FFFFFF}0.00}                                  & \multicolumn{1}{c|}{\cellcolor[HTML]{FFFFFF}62.73}                   & \multicolumn{1}{c|}{\cellcolor[HTML]{FFFFFF}7.92}                                         \\ \hline
\rowcolor[HTML]{FFFFFF} 
\multicolumn{1}{|c|}{\cellcolor[HTML]{D9D9D9}\textbf{1810}}                                      & \multicolumn{1}{c|}{\cellcolor[HTML]{FFFFFF}0.0046}                           & \multicolumn{1}{c|}{\cellcolor[HTML]{FFFFFF}-14.83}                 & \multicolumn{1}{c|}{\cellcolor[HTML]{FFFFFF}1.86}                    & \multicolumn{1}{c|}{\cellcolor[HTML]{FFFFFF}-7.99}                                 & \multicolumn{1}{c|}{\cellcolor[HTML]{FFFFFF}100.00}                  & \multicolumn{1}{c|}{\cellcolor[HTML]{FFFFFF}10.00}                                        \\ \hline
\rowcolor[HTML]{FFFFFF} 
\multicolumn{1}{|c|}{\cellcolor[HTML]{D9D9D9}\textbf{1850}}                                      & \multicolumn{1}{c|}{\cellcolor[HTML]{FFFFFF}0.0008}                           & \multicolumn{1}{c|}{\cellcolor[HTML]{FFFFFF}-7.43}                  & \multicolumn{1}{c|}{\cellcolor[HTML]{FFFFFF}0.03}                    & \multicolumn{1}{c|}{\cellcolor[HTML]{FFFFFF}-235.76}                               & \multicolumn{1}{c|}{\cellcolor[HTML]{FFFFFF}100.09}                  & \multicolumn{1}{c|}{\cellcolor[HTML]{FFFFFF}10.00}                                        \\ \hline
\rowcolor[HTML]{FFFFFF} 
\multicolumn{1}{|c|}{\cellcolor[HTML]{D9D9D9}\textbf{1890}}                                      & \multicolumn{1}{c|}{\cellcolor[HTML]{FFFFFF}0.0008}                           & \multicolumn{1}{c|}{\cellcolor[HTML]{FFFFFF}0.00}                   & \multicolumn{1}{c|}{\cellcolor[HTML]{FFFFFF}0.03}                    & \multicolumn{1}{c|}{\cellcolor[HTML]{FFFFFF}0.00}                                  & \multicolumn{1}{c|}{\cellcolor[HTML]{FFFFFF}100.12}                  & \multicolumn{1}{c|}{\cellcolor[HTML]{FFFFFF}10.01}                                        \\ \hline
\rowcolor[HTML]{FFFFFF} 
\multicolumn{1}{|c|}{\cellcolor[HTML]{D9D9D9}\textbf{1920}}                                      & \multicolumn{1}{c|}{\cellcolor[HTML]{FFFFFF}0.0040}                           & \multicolumn{1}{c|}{\cellcolor[HTML]{FFFFFF}6.83}                   & \multicolumn{1}{c|}{\cellcolor[HTML]{FFFFFF}0.02}                    & \multicolumn{1}{c|}{\cellcolor[HTML]{FFFFFF}300.53}                                & \multicolumn{1}{c|}{\cellcolor[HTML]{FFFFFF}100.18}                  & \multicolumn{1}{c|}{\cellcolor[HTML]{FFFFFF}10.01}                                        \\ \hline
\rowcolor[HTML]{FFFFFF} 
\multicolumn{1}{|c|}{\cellcolor[HTML]{D9D9D9}\textbf{2000}}                                      & \multicolumn{1}{c|}{\cellcolor[HTML]{FFFFFF}0.0035}                           & \multicolumn{1}{c|}{\cellcolor[HTML]{FFFFFF}-0.58}                  & \multicolumn{1}{c|}{\cellcolor[HTML]{FFFFFF}0.06}                    & \multicolumn{1}{c|}{\cellcolor[HTML]{FFFFFF}-9.85}                                 & \multicolumn{1}{c|}{\cellcolor[HTML]{FFFFFF}100.48}                  & \multicolumn{1}{c|}{\cellcolor[HTML]{FFFFFF}10.02}                                        \\ \hline
\multicolumn{1}{l}{}                                                                             & \multicolumn{1}{l}{}                                                          & \multicolumn{1}{l}{}                                                & \multicolumn{1}{l}{}                                                 & \multicolumn{1}{l}{}                                                               & \multicolumn{1}{l}{}                                                 & \multicolumn{1}{l}{}                                                                      \\ \cline{1-2} \cline{5-5} \cline{7-7} 
\rowcolor[HTML]{3E9BB4} 
\multicolumn{1}{|c|}{\cellcolor[HTML]{3E9BB4}{\color[HTML]{000000} \textbf{Random-Y (notched)}}} & \multicolumn{1}{c|}{\cellcolor[HTML]{3E9BB4}{\color[HTML]{000000} \textbf{}}} & \multicolumn{1}{l}{\cellcolor[HTML]{FFFFFF}{\color[HTML]{000000} }} & \multicolumn{1}{l|}{\cellcolor[HTML]{FFFFFF}{\color[HTML]{000000} }} & \multicolumn{1}{c|}{\cellcolor[HTML]{3E9BB4}{\color[HTML]{000000} \textbf{Slope}}} & \multicolumn{1}{l|}{\cellcolor[HTML]{FFFFFF}{\color[HTML]{000000} }} & \multicolumn{1}{c|}{\cellcolor[HTML]{3E9BB4}{\color[HTML]{000000} \textbf{Acceleration}}} \\ \hline
\rowcolor[HTML]{FFFFFF} 
\multicolumn{1}{|c|}{\cellcolor[HTML]{D9D9D9}\textbf{frequency (Hz)}}                                 & \multicolumn{1}{c|}{\cellcolor[HTML]{FFFFFF}\textbf{PSD $(\si{\g^2\per\hertz})$}}             & \multicolumn{1}{c|}{\cellcolor[HTML]{FFFFFF}\textbf{dB}}            & \multicolumn{1}{c|}{\cellcolor[HTML]{FFFFFF}\textbf{OCT}}            & \multicolumn{1}{c|}{\cellcolor[HTML]{FFFFFF}\textbf{dB/OCT}}                       & \multicolumn{1}{c|}{\cellcolor[HTML]{FFFFFF}\textbf{AREA}}           & \multicolumn{1}{c|}{\cellcolor[HTML]{FFFFFF}\textbf{$\si{\g}_{RMS}$}}                                \\ \hline
\rowcolor[HTML]{FFFFFF} 
\multicolumn{1}{|c|}{\cellcolor[HTML]{D9D9D9}\textbf{20}}                                        & \multicolumn{1}{c|}{\cellcolor[HTML]{FFFFFF}0.0282}                           & \multicolumn{1}{c|}{\cellcolor[HTML]{FFFFFF}*}                      & \multicolumn{1}{c|}{\cellcolor[HTML]{FFFFFF}*}                       & \multicolumn{1}{c|}{\cellcolor[HTML]{FFFFFF}*}                                     & \multicolumn{1}{c|}{\cellcolor[HTML]{FFFFFF}*}                       & \multicolumn{1}{c|}{\cellcolor[HTML]{FFFFFF}*}                                            \\ \hline
\rowcolor[HTML]{FFFFFF} 
\multicolumn{1}{|c|}{\cellcolor[HTML]{D9D9D9}\textbf{100}}                                       & \multicolumn{1}{c|}{\cellcolor[HTML]{FFFFFF}0.1400}                           & \multicolumn{1}{c|}{\cellcolor[HTML]{FFFFFF}6.96}                   & \multicolumn{1}{c|}{\cellcolor[HTML]{FFFFFF}2.32}                    & \multicolumn{1}{c|}{\cellcolor[HTML]{FFFFFF}3.00}                                  & \multicolumn{1}{c|}{\cellcolor[HTML]{FFFFFF}6.73}                    & \multicolumn{1}{c|}{\cellcolor[HTML]{FFFFFF}2.59}                                         \\ \hline
\rowcolor[HTML]{FFFFFF} 
\multicolumn{1}{|c|}{\cellcolor[HTML]{D9D9D9}\textbf{500}}                                       & \multicolumn{1}{c|}{\cellcolor[HTML]{FFFFFF}0.1400}                           & \multicolumn{1}{c|}{\cellcolor[HTML]{FFFFFF}0.00}                   & \multicolumn{1}{c|}{\cellcolor[HTML]{FFFFFF}2.32}                    & \multicolumn{1}{c|}{\cellcolor[HTML]{FFFFFF}0.00}                                  & \multicolumn{1}{c|}{\cellcolor[HTML]{FFFFFF}62.73}                   & \multicolumn{1}{c|}{\cellcolor[HTML]{FFFFFF}7.92}                                         \\ \hline
\rowcolor[HTML]{FFFFFF} 
\multicolumn{1}{|c|}{\cellcolor[HTML]{D9D9D9}\textbf{975}}                                       & \multicolumn{1}{c|}{\cellcolor[HTML]{FFFFFF}0.0240}                           & \multicolumn{1}{c|}{\cellcolor[HTML]{FFFFFF}-7.66}                  & \multicolumn{1}{c|}{\cellcolor[HTML]{FFFFFF}0.96}                    & \multicolumn{1}{c|}{\cellcolor[HTML]{FFFFFF}-7.95}                                 & \multicolumn{1}{c|}{\cellcolor[HTML]{FFFFFF}91.13}                   & \multicolumn{1}{c|}{\cellcolor[HTML]{FFFFFF}9.55}                                         \\ \hline
\rowcolor[HTML]{FFFFFF} 
\multicolumn{1}{|c|}{\cellcolor[HTML]{D9D9D9}\textbf{990}}                                       & \multicolumn{1}{c|}{\cellcolor[HTML]{FFFFFF}0.0050}                           & \multicolumn{1}{c|}{\cellcolor[HTML]{FFFFFF}-6.81}                  & \multicolumn{1}{c|}{\cellcolor[HTML]{FFFFFF}0.02}                    & \multicolumn{1}{c|}{\cellcolor[HTML]{FFFFFF}-309.29}                               & \multicolumn{1}{c|}{\cellcolor[HTML]{FFFFFF}91.32}                   & \multicolumn{1}{c|}{\cellcolor[HTML]{FFFFFF}9.56}                                         \\ \hline
\rowcolor[HTML]{FFFFFF} 
\multicolumn{1}{|c|}{\cellcolor[HTML]{D9D9D9}\textbf{1005}}                                      & \multicolumn{1}{c|}{\cellcolor[HTML]{FFFFFF}0.0050}                           & \multicolumn{1}{c|}{\cellcolor[HTML]{FFFFFF}0.00}                   & \multicolumn{1}{c|}{\cellcolor[HTML]{FFFFFF}0.02}                    & \multicolumn{1}{c|}{\cellcolor[HTML]{FFFFFF}0.00}                                  & \multicolumn{1}{c|}{\cellcolor[HTML]{FFFFFF}91.39}                   & \multicolumn{1}{c|}{\cellcolor[HTML]{FFFFFF}9.56}                                         \\ \hline
\rowcolor[HTML]{FFFFFF} 
\multicolumn{1}{|c|}{\cellcolor[HTML]{D9D9D9}\textbf{1020}}                                      & \multicolumn{1}{c|}{\cellcolor[HTML]{FFFFFF}0.0210}                           & \multicolumn{1}{c|}{\cellcolor[HTML]{FFFFFF}6.23}                   & \multicolumn{1}{c|}{\cellcolor[HTML]{FFFFFF}0.02}                    & \multicolumn{1}{c|}{\cellcolor[HTML]{FFFFFF}291.60}                                & \multicolumn{1}{c|}{\cellcolor[HTML]{FFFFFF}91.56}                   & \multicolumn{1}{c|}{\cellcolor[HTML]{FFFFFF}9.57}                                         \\ \hline
\rowcolor[HTML]{FFFFFF} 
\multicolumn{1}{|c|}{\cellcolor[HTML]{D9D9D9}\textbf{2000}}                                      & \multicolumn{1}{c|}{\cellcolor[HTML]{FFFFFF}0.0035}                           & \multicolumn{1}{c|}{\cellcolor[HTML]{FFFFFF}-7.78}                  & \multicolumn{1}{c|}{\cellcolor[HTML]{FFFFFF}0.97}                    & \multicolumn{1}{c|}{\cellcolor[HTML]{FFFFFF}-8.01}                                 & \multicolumn{1}{c|}{\cellcolor[HTML]{FFFFFF}100.24}                  & \multicolumn{1}{c|}{\cellcolor[HTML]{FFFFFF}10.01}                                        \\ \hline
\multicolumn{1}{l}{}                                                                             & \multicolumn{1}{l}{}                                                          & \multicolumn{1}{l}{}                                                & \multicolumn{1}{l}{}                                                 & \multicolumn{1}{l}{}                                                               & \multicolumn{1}{l}{}                                                 & \multicolumn{1}{l}{}                                                                      \\ \cline{1-2} \cline{5-7} 
\rowcolor[HTML]{3E9BB4} 
\multicolumn{1}{|c|}{\cellcolor[HTML]{3E9BB4}{\color[HTML]{000000} \textbf{Random-Z (notched)}}} & \multicolumn{1}{c|}{\cellcolor[HTML]{3E9BB4}{\color[HTML]{000000} \textbf{}}} & \multicolumn{1}{l}{\cellcolor[HTML]{FFFFFF}{\color[HTML]{000000} }} & \multicolumn{1}{l|}{\cellcolor[HTML]{FFFFFF}{\color[HTML]{000000} }} & \multicolumn{1}{c|}{\cellcolor[HTML]{3E9BB4}{\color[HTML]{000000} \textbf{Slope}}} & \multicolumn{1}{l|}{\cellcolor[HTML]{FFFFFF}{\color[HTML]{000000} }} & \multicolumn{1}{c|}{\cellcolor[HTML]{3E9BB4}{\color[HTML]{000000} \textbf{Acceleration}}} \\ \hline
\rowcolor[HTML]{FFFFFF} 
\multicolumn{1}{|c|}{\cellcolor[HTML]{D9D9D9}\textbf{frequency (Hz)}}                                 & \multicolumn{1}{c|}{\cellcolor[HTML]{FFFFFF}\textbf{PSD $(\si{\g^2\per\hertz})$}}             & \multicolumn{1}{c|}{\cellcolor[HTML]{FFFFFF}\textbf{dB}}            & \multicolumn{1}{c|}{\cellcolor[HTML]{FFFFFF}\textbf{OCT}}            & \multicolumn{1}{c|}{\cellcolor[HTML]{FFFFFF}\textbf{dB/OCT}}                       & \multicolumn{1}{c|}{\cellcolor[HTML]{FFFFFF}\textbf{AREA}}           & \multicolumn{1}{c|}{\cellcolor[HTML]{FFFFFF}\textbf{$\si{\g}_{RMS}$}}                                \\ \hline
\rowcolor[HTML]{FFFFFF} 
\multicolumn{1}{|c|}{\cellcolor[HTML]{D9D9D9}\textbf{20}}                                        & \multicolumn{1}{c|}{\cellcolor[HTML]{FFFFFF}0.0282}                           & \multicolumn{1}{c|}{\cellcolor[HTML]{FFFFFF}*}                      & \multicolumn{1}{c|}{\cellcolor[HTML]{FFFFFF}*}                       & \multicolumn{1}{c|}{\cellcolor[HTML]{FFFFFF}*}                                     & \multicolumn{1}{c|}{\cellcolor[HTML]{FFFFFF}*}                       & \multicolumn{1}{c|}{\cellcolor[HTML]{FFFFFF}*}                                            \\ \hline
\rowcolor[HTML]{FFFFFF} 
\multicolumn{1}{|c|}{\cellcolor[HTML]{D9D9D9}\textbf{100}}                                       & \multicolumn{1}{c|}{\cellcolor[HTML]{FFFFFF}0.1400}                           & \multicolumn{1}{c|}{\cellcolor[HTML]{FFFFFF}6.96}                   & \multicolumn{1}{c|}{\cellcolor[HTML]{FFFFFF}2.32}                    & \multicolumn{1}{c|}{\cellcolor[HTML]{FFFFFF}3.00}                                  & \multicolumn{1}{c|}{\cellcolor[HTML]{FFFFFF}6.73}                    & \multicolumn{1}{c|}{\cellcolor[HTML]{FFFFFF}2.59}                                         \\ \hline
\rowcolor[HTML]{FFFFFF} 
\multicolumn{1}{|c|}{\cellcolor[HTML]{D9D9D9}\textbf{500}}                                       & \multicolumn{1}{c|}{\cellcolor[HTML]{FFFFFF}0.1400}                           & \multicolumn{1}{c|}{\cellcolor[HTML]{FFFFFF}0.00}                   & \multicolumn{1}{c|}{\cellcolor[HTML]{FFFFFF}2.32}                    & \multicolumn{1}{c|}{\cellcolor[HTML]{FFFFFF}0.00}                                  & \multicolumn{1}{c|}{\cellcolor[HTML]{FFFFFF}62.73}                   & \multicolumn{1}{c|}{\cellcolor[HTML]{FFFFFF}7.92}                                         \\ \hline
\rowcolor[HTML]{FFFFFF} 
\multicolumn{1}{|c|}{\cellcolor[HTML]{D9D9D9}\textbf{750}}                                       & \multicolumn{1}{c|}{\cellcolor[HTML]{FFFFFF}0.0476}                           & \multicolumn{1}{c|}{\cellcolor[HTML]{FFFFFF}-4.69}                  & \multicolumn{1}{c|}{\cellcolor[HTML]{FFFFFF}0.58}                    & \multicolumn{1}{c|}{\cellcolor[HTML]{FFFFFF}-8.01}                                 & \multicolumn{1}{c|}{\cellcolor[HTML]{FFFFFF}83.39}                   & \multicolumn{1}{c|}{\cellcolor[HTML]{FFFFFF}9.13}                                         \\ \hline
\rowcolor[HTML]{FFFFFF} 
\multicolumn{1}{|c|}{\cellcolor[HTML]{D9D9D9}\textbf{810}}                                       & \multicolumn{1}{c|}{\cellcolor[HTML]{FFFFFF}0.0015}                           & \multicolumn{1}{c|}{\cellcolor[HTML]{FFFFFF}-15.02}                 & \multicolumn{1}{c|}{\cellcolor[HTML]{FFFFFF}0.11}                    & \multicolumn{1}{c|}{\cellcolor[HTML]{FFFFFF}-135.23}                               & \multicolumn{1}{c|}{\cellcolor[HTML]{FFFFFF}84.17}                   & \multicolumn{1}{c|}{\cellcolor[HTML]{FFFFFF}9.17}                                         \\ \hline
\rowcolor[HTML]{FFFFFF} 
\multicolumn{1}{|c|}{\cellcolor[HTML]{D9D9D9}\textbf{820}}                                       & \multicolumn{1}{c|}{\cellcolor[HTML]{FFFFFF}0.0015}                           & \multicolumn{1}{c|}{\cellcolor[HTML]{FFFFFF}0.00}                   & \multicolumn{1}{c|}{\cellcolor[HTML]{FFFFFF}0.02}                    & \multicolumn{1}{c|}{\cellcolor[HTML]{FFFFFF}0.00}                                  & \multicolumn{1}{c|}{\cellcolor[HTML]{FFFFFF}84.19}                   & \multicolumn{1}{c|}{\cellcolor[HTML]{FFFFFF}9.18}                                         \\ \hline
\rowcolor[HTML]{FFFFFF} 
\multicolumn{1}{|c|}{\cellcolor[HTML]{D9D9D9}\textbf{860}}                                       & \multicolumn{1}{c|}{\cellcolor[HTML]{FFFFFF}0.0330}                           & \multicolumn{1}{c|}{\cellcolor[HTML]{FFFFFF}13.42}                  & \multicolumn{1}{c|}{\cellcolor[HTML]{FFFFFF}0.07}                    & \multicolumn{1}{c|}{\cellcolor[HTML]{FFFFFF}195.37}                                & \multicolumn{1}{c|}{\cellcolor[HTML]{FFFFFF}84.60}                   & \multicolumn{1}{c|}{\cellcolor[HTML]{FFFFFF}9.20}                                         \\ \hline
\rowcolor[HTML]{FFFFFF} 
\multicolumn{1}{|c|}{\cellcolor[HTML]{D9D9D9}\textbf{2000}}                                      & \multicolumn{1}{c|}{\cellcolor[HTML]{FFFFFF}0.0035}                           & \multicolumn{1}{c|}{\cellcolor[HTML]{FFFFFF}-9.74}                  & \multicolumn{1}{c|}{\cellcolor[HTML]{FFFFFF}1.22}                    & \multicolumn{1}{c|}{\cellcolor[HTML]{FFFFFF}-8.00}                                 & \multicolumn{1}{c|}{\cellcolor[HTML]{FFFFFF}97.49}                   & \multicolumn{1}{c|}{\cellcolor[HTML]{FFFFFF}9.87}                                         \\ \hline
\end{tabular}
\caption{Notched random vibrtion load levels. For primary notching philosophy, please refer to the main text.}
\label{notched}
\end{table}

\end{document}